\documentclass[twocolumn,aps,prd,floatfix,preprintnumbers,a4paper,nofootinbib,superscriptaddress]{revtex4-2}
\usepackage{graphicx}
\usepackage{placeins}
\usepackage{amssymb}
\usepackage{amsmath}
\usepackage[dvipsnames]{xcolor}
\usepackage{colortbl}
\definecolor{newgauge}{HTML}{F3FFF2}
\usepackage{verbatim}
\usepackage{rotating}
\usepackage{bm}
\usepackage{amsfonts}
\usepackage{dcolumn}
\usepackage{longtable}
\usepackage[caption=false]{subfig}
\usepackage{soul}
\usepackage{mathrsfs}
\usepackage{enumitem}
\usepackage{tabularx}
\usepackage{wasysym}
\usepackage[english]{babel}
\newtheorem{definition}{Definition}[section]
\usepackage{natbib}
\usepackage[colorlinks]{hyperref}
\definecolor{teal}{rgb}{0, 0.48, 0.52}
\definecolor{green}{rgb}{0.03,0.70,0.03}
\definecolor{LinkColor}{rgb}{0, 0, 0.75}
\definecolor{CiteColor}{rgb}{0.75, 0, 0}
\definecolor{UrlColor}{rgb}{0, 0, 0.75}
\definecolor{LinkTeal}{rgb}{0,0.516,0.559}%
\hypersetup{linkcolor=LinkTeal}
\hypersetup{citecolor=LinkTeal}
\hypersetup{urlcolor=LinkTeal}
\begin{document} 
%

\newenvironment{aside}
    {\begin{addmargin}[1em]{2em}
\begin{center} \noindent\rule{0.65\paperwidth}{0.4pt} \end{center}
    }
    {
    \begin{center} \noindent\rule{0.65\paperwidth}{0.4pt} \end{center}
\end{addmargin}
    }

\newcommand\xquote[1]{``#1"}
\newcommand\psinr[2]{$\psi_{{#1}{#2}}^{NR}$}
\newcommand\red[1]{{\color[rgb]{0.75,0.0,0.0} #1}}
\newcommand\redoff[1]{#1}
\newcommand\greenoff[1]{#1}
\newcommand\bred[1]{{\color[rgb]{0.75,0.0,0.0} \textbf{#1}}}
\newcommand\green[1]{{\color[rgb]{0.0,0.60,0.08} #1}}
\newcommand\blue[1]{{\color[rgb]{0,0.20,0.65} #1}}
\newcommand\cyan[1]{{\color[HTML]{00c3ff} #1}}
\newcommand\bluey[1]{{\color[rgb]{0.11,0.20,0.4} #1}}
\newcommand\gray[1]{{\color[rgb]{0.7,0.70,0.7} #1}}
\newcommand\grey[1]{{\color[rgb]{0.7,0.70,0.7} #1}}
\newcommand\white[1]{{\color[rgb]{1,1,1} #1}}
\newcommand\darkgray[1]{{\color[rgb]{0.3,0.30,0.3} #1}}
\newcommand\orange[1]{{\color[rgb]{.86,0.24,0.08} #1}}
\newcommand\purple[1]{{\color[rgb]{0.45,0.10,0.45} #1}}
\newcommand\note[1]{\colorbox[rgb]{0.85,0.94,1}{\textcolor{black}{\textsc{\textsf{#1}}}}}

\newcommand*{\figfactor}{0.495}
\newcommand{\nn}{\nonumber}
\newcommand{\spin}{s}
\def\m#1{{\hat{#1}}} 
\def\ma#1{{\hat{#1}_{\bm{a}}}} 
\newcommand{\var}[1]{\mathcal{{#1}}}
\newcommand{\mlam}{{\bm{\lambda}}}
\newcommand{\lam}{{\lambda}}
\newcommand{\mLam}{{\bm{\Lambda}}}
\newcommand{\bigo}[1]{{\cal O}({#1})}
\newcommand{\braket}[2]{ {\langle {#1} \, | \, {#2} \rangle} }
\newcommand{\bra}[1]{ \langle {#1} |  }
\newcommand{\ket}[1]{ | {#1} \rangle }
\newcommand{\ketbra}[2]{ \ket{#1}\bra{#2} }
\newcommand{\tx}[1]{\text{#1}}
\def\T{\dagger}

\definecolor{lightblue}{rgb}{.82,.88,0.95}
\definecolor{lightred}{rgb}{0.95,.86,0.86}
\definecolor{yellow}{rgb}{0.95,0.95,0.86}
\definecolor{green}{rgb}{.90,1,0.95}
\definecolor{lightpurple}{rgb}{.95,0.85,0.95}

\def\prd{Phys.Rev.D}
\def\gt{Georgia Tech}
\def\tk{{Teukolsky}}
\def\mpl{multipole}
\def\ee{Einstein's equations}
\def\toolkit#1{NRDA--Toolkit{#1}}
\def\wf#1{waveform#1}
\def\gr#1{General Relativity#1
  (GR#1)\gdef\gr{GR}}
\def\gwa#1{Gravitational Wave Astrophysics#1}
\def\gwf#1{gravitational waveform#1}
\def\gwa#1{\gw{} astronomy#1}
\def\grad#1{gravitational radiation#1}
\def\nht#1{No-Hair Theorem#1}
\def\rm#1{\mathrm{#1}}
\def\BL{Boyer--Lindquist}
\def\Pfr{Parameterized field regularization}
\def\pfr#1{\textit{parameterized field regularization}#1
  (PFR#1)\gdef\pfr{PFR}}

\def\prt#1{Part~(\ref{#1})}
\def\Apx#1{Appendix~\ref{#1}}
\def\apx#1{Appendix~\ref{#1}}
\def\capx#1{Appx.~\ref{#1}}
\def\ch#1{Chapter~(\ref{#1})}
\def\cch#1{Chapter~\ref{#1}}
\newcommand{\chs}[2]{Chapters~(\ref{#1}-\ref{#2})}
\newcommand{\cchs}[2]{Chapters~\ref{#1}-\ref{#2}}
\def\Sec#1{Section~\ref{#1}}
\def\sec#1{Sec.~\ref{#1}}
\def\csec#1{Sec.~\ref{#1}}
\newcommand{\csecs}[2]{Secs.~\ref{#1}-\ref{#2}}
\def\tk#1{Teukolsky#1}
\newcommand{\secs}[2]{Secs.~\ref{#1}-\ref{#2}}
\newcommand{\secsa}[2]{Sec.~\ref{#1} and Sec.~\ref{#2}}
\def\Tbl#1{Table~(\ref{#1})}
\def\tbl#1{Table~\ref{#1}}
\def\ctbl#1{Table~\ref{#1}}
\def\Fig#1{Figure~\ref{#1}}
\def\fig#1{Fig.~\ref{#1}}
\def\cfig#1{Fig.~\ref{#1}}
\newcommand{\figs}[2]{Figs.~\ref{#1} and \ref{#2}}
\newcommand{\Figs}[2]{Figures~\ref{#1} and \ref{#2}}
\newcommand{\Figsa}[2]{Figures~(\ref{#1}) and (\ref{#2})}
\def\Eqn#1{Equation~(\ref{#1})}
\def\eqn#1{Eq.~(\ref{#1})}
\def\thm#1{Theorem~(\ref{#1})}
\def\cthm#1{Theorem~\ref{#1}}
\def\Thm#1{Theorem~(\ref{#1})}
\def\defn#1{Definition~\ref{#1}}
\def\cdefn#1{Definition~\ref{#1}}
\def\Defn#1{Definition~(\ref{#1})}
\def\ceqn#1{Eq.~(\ref{#1})}
\newcommand{\Eqns}[2]{Equations~(\ref{#1}-\ref{#2})}
\newcommand{\Eqnsa}[2]{Equations~(\ref{#1}) and (\ref{#2})}
\newcommand{\eqns}[2]{Eqs.~(\ref{#1})--(\ref{#2})}
\newcommand{\eqnsa}[2]{Eqs.~(\ref{#1}) and (\ref{#2})}
\newcommand{\ceqns}[2]{Eqs.~(\ref{#1})--(\ref{#2})}
\newcommand{\ceqnsa}[2]{Eqs.~(\ref{#1}) and (\ref{#2})}

\def\tridiag#1{tridiagonal#1}
\def\ply#1{{polynomial#1}}
\def\plys{{polynomials}}
\def\orthog{orthogonality}
\def\da#1{data analysis#1}
\def\sw{spin weighted}
\def\swsh{spin weighted spherical harmonic}
\def\lal#1{LIGO Analysis Library#1
  (LAL#1)\gdef\lal{LAL}}
\def\nrda#1{\nr{} Data Analysis#1
  (NRDA#1)\gdef\nrda{NRDA}}
\def\tt#1{\textit{transverse--traceless}#1
  (TT#1)\gdef\tt{TT}}
\def\et#1{Einstein Telescope#1
  (ET#1)\gdef\et{ET}}
\def\ce#1{Cosmic Explorer#1
  (CE#1)\gdef\ce{CE}}
\def\ego#1{European Gravitational Observatory#1
  (EGO#1)\gdef\ego{EGO}}
\def\lisa#1{Laser Interferometer Space Antenna#1
  (LISA#1)\gdef\lisa{LISA}}
\def\ligo#1{Laser Interferometer Gravitational Wave Observatory#1
  (LIGO#1)\gdef\ligo{LIGO}}
\def\igwn#1{International Gravitational Wave Network#1
  (IGWN)\gdef\igwn{IGWN}}
\def\lvk#1{LIGO-Virgo-Kagra collaboration#1
  (LVK)\gdef\lvk{LVK}}
\def\lv#1{#1
(LIGO-Virgo#1)\gdef\lv{LV}}
\def\virgo#1{Virgo#1}
\def\aligo#1{Advanced LIGO#1
  (Adv. LIGO#1)\gdef\aligo{Adv. LIGO}}
\def\snr#1{signal to noise ratio#1
  (SNR#1)\gdef\snr{SNR}}
\def\psd#1{power spectral density#1
  (PSD#1)\gdef\psd{PSD}}
\def\rom#1{reduced order model#1
  (ROM#1)\gdef\rom{ROM}}
\def\gatech#1{Georgia Institute of Technology#1
  (GaTech#1)\gdef\gatech{GaTech}}
\def\ffi#1{Fixed-Frequency Integration#1
  (FFI#1)\gdef\ffi{FFI}}
\def\sxs#1{Simulating Extreme Spacetimes#1
  (SXS#1)\gdef\sxs{SXS}}
\def\bam#1{Bifunctional Adaptive Mesh#1
  (BAM#1)\gdef\bam{BAM}}
\def\adm#1{Arnowitt-Deser-Misner
	(ADM#1)\gdef\adm{ADM}}
\def\frmse#1{Fractional Root-Mean Square Error
	(FRMSE)\gdef\frmse{FRMSE}}

\def\bh#1{black hole#1
 (BH#1)\gdef\bh{BH}}
\def\bbh#1{binary black hole#1
 (BBH#1)\gdef\bbh{BBH}}
\def\bhb#1{\bh{} binary#1}

\def\qnm#1{Quasinormal Mode#1
(QNM#1)\gdef\qnm{QNM}}
\def\Qnm#1{Quasinormal Mode#1}
\def\Qnms{Quasinormal Modes}
\def\ghp#1{Geroch--Held--Penrose#1 (GHP#1)\gdef\ghp{GHP}}
\def\eob#1{Effective One Body#1
  (EOB#1)\gdef\eob{EOB}}
\def\sws#1{spheroidal harmonics of spin weight -2#1}
\def\swy#1{spherical harmonics of spin weight -2#1}
\def\gw#1{gravitational wave#1}
\def\gwa#1{gravitational wave astronomy#1}
\def\pn#1{Post-Newtonian#1
 (PN#1)\gdef\pn{PN}}
\def\pnl#1{post-Newtonian-like#1
  (PN-like#1)\gdef\pnl{PN-like}}
\def\NR{{\text{NR}}}
\def\nr{Numerical Relativity
 (NR)\gdef\nr{NR}}
\def\pt{\bh{} perturbation theory}
\def\GOLS#1{\textit{greedy ordinary least-squares}#1}
\def\rd{ringdown}
\def\imr{inspiral-merger-ringdown}
\def\cbc#1{compact object coalescence#1}
\def\bbc#1{\bbh{} coalescence#1}
\def\pc#1{principle component#1}
\def\pca#1{principle component analysis#1
  (PCA#1)\gdef\pca{PCA}}
\def\svd#1{Singular Value Decomposition#1
  (SVD#1)\gdef\svd{SVD}}
\def\gs#1{Gram-Schmidt#1}
\newcommand{\y}[2]{ {_{#1}}Y_{#2} }
\def\sylm{ \y{s}{\ell m } }
\def\mo{\mathcal{D}}
\def\adjmo{{\mathcal{D}}^{\dagger}}
\def\yo{\mathcal{D}_Y}
\def\adjyo{{\mathcal{D}_Y}^{\hspace{-2pt}\dagger}}
\def\ro{\mathcal{D}_R}
\def\adjro{{\mathcal{D}_R}^{\hspace{-2pt}\dagger}}
\def\bo{\mathcal{D}_B}
\def\adjbo{{\mathcal{D}_B}^{\hspace{-2pt}\dagger}}
\def\so{\mathcal{D}_S}
\def\adjso{{\mathcal{D}_S}^{\hspace{-2pt}\dagger}}
\def\to{\mathcal{D}_T}
\def\adjto{{\mathcal{D}_T}^{\hspace{-2pt}\dagger}}
\def\adj#1{{#1}^{\dagger}}
\def\dadj#1{{#1}^{\ddag}}
\def\ethp{\eth}
\def\ethm{{\eth'}}
\def\A{{\L m}}
\def\a{{\alpha}}
\def\mcl{\mathcal{L}}
\def\mct{{\mathcal{T}}}
\def\mcv{{\mathcal{V}}}
\def\cmcv{{\mcv^*}}
\def\cmct{{\mct^*}}
\def\tmct{{\tilde{\mct}}}
\def\tmcv{{\tilde{\mcv}}}
\def\mclo{{\mathcal{L}_o}}
\def\mcto{{\mathcal{T}_o}}
\def\mcvo{{\mathcal{V}_o}}
\def\cmcvo{{{\mcv_o^*}}}
\def\cmcto{{{\mct_o^*}}}
\def\tmcto{{\tilde{\mct}_o}}
\def\tmcvo{{\tilde{\mcv}_o}}
\def\tmcl{\tilde{\mcl}}
\def\mcp{\mathcal{P}}
\def\mcq{\mathcal{Q}}
\def\amcl{\adj{\mcl}}
\def\cmcl{{\mcl^*}}
\def\sjk{{\sigma_{\lp\ell}}}
\def\mcD{\mathcal{D}}
\def\mcL{\mathcal{L}}
\def\mcT{\mathcal{T}}
\def\mcV{\mathcal{V}}
\def\mcP{\mathcal{P}}
\def\mcQ{\mathcal{Q}}
\def\Lo{ {\mathcal{K}} }
\def\I{{\mathbb{I}}}
\def\max{\mathrm{max}}

\def\gs{Gram-Schmidt}
\def\polys{polynomials}

\def\lMn{{{\ell \M n}}}
\def\lmn{{{\ell m n}}}
\def\lmin{{{\ell_\mathrm{min}}}}
\def\lpmn{{{\ell' m n}}}
\def\lpmnp{{{\ell' m n'}}}
\def\lm{{{\ell m}}}
\def\lpm{{{\ell' m}}}
\def\l{{{\ell}}}
\def\n{{\bar{n}}}
\def\lmbn{{{\ell m \n}}}
\def\lpmbn{{{\ell' m \n}}}
\def\lp{{{\ell'}}}
\def\pp{p}

\mathchardef\minus = "002D
\newcommand{\swY}[4][]{{}_{{}_{#2}}\!Y^{#1}_{#3}(#4)}
\newcommand{\swSH}[5][]{{}_{{}_{#2}}S^{#1}_{#3}(#4;#5)}
\newcommand{\swS}[5][]{{}_{{}_{#2}}S^{#1}_{#3}(#4;#5)}
\newcommand{\scA}[4][]{{}_{{}_{#2}}A^{#1}_{#3}(#4)}
\newcommand{\YSH}[3][]{\mathcal{A}^{#1}_{#2}(#3)}

\def\LMaster{ \mathcal{L}_{t r \theta \phi} }
\def\LMasterB{ \mathcal{L}_{t r u \phi} }
\def\rp{ r_{+} }
\def\rm{ r_{-} }

\def\rhs{right hand side}
\def\lhs{left hand side}
\def\te{\tk{'s} equation}

\def\L{\bar{\ell}}
\def\M{\bar{m}}
\def\LM{{\L\M}}
\def\Lop{\mathcal{L}_{\k}}

\newcommand{\brak}[2]{ \braket{#1}{#2} }
%
\newcommand*{\factor}{0.95} 
\newcommand*{\rscale}{1.3}

\newcommand{\hlgreen}[1]{\sethlcolor{green}\hl{#1}{\sethlcolor{yellow}}}
\newcommand{\hlyellow}[1]{\sethlcolor{yellow}\hl{#1}{\sethlcolor{yellow}}}
\newcommand{\hlblue}[1]{\sethlcolor{lightblue}\hl{#1}{\sethlcolor{yellow}}}
\newcommand{\hlred}[1]{\sethlcolor{lightred}\hl{#1}{\sethlcolor{yellow}}}
\newcommand{\hlpurple}[1]{\sethlcolor{lightpurple}\hl{#1}{\sethlcolor{yellow}}}

\newcommand{\qnms}{\qnm{s}}

\def\check#1{\red{#1}}
\def\new#1{\blue{#1}}
\def\changed#1{\underline{\textbf{\red{#1}}}}
\def\remove#1{\hlred{#1}}
\newcommand{\cw}{\tilde{\omega}}
\newcommand{\CW}{\tilde{\Omega}}
\newcommand{\CWr}{{\Omega}^{\mathrm{r}}}
\newcommand{\CWc}{{\Omega}^{\mathrm{c}}}
\newcommand{\SC}{\mathcal{K}}
\newcommand{\CC}{\mathcal{C}}
\newcommand{\SCr}{\mathcal{K}^{\mathrm{r}}}
\newcommand{\SCc}{\mathcal{K}^{\mathrm{c}}}
\newcommand{\lalapprox}{\texttt{MMRDNS}}
\def\jf{j_f}
\def\mf{M_f}
\newcommand{\LL}{\bar{l}}
\newcommand{\MM}{\bar{m}}
\def\gmvp#1{greedy-multivariate-polynomial#1
  (\texttt{GMVP}#1)\gdef\gmvp{\texttt{GMVP}}}
\def\gmvr#1{greedy-multivariate-rational#1
  (\texttt{GMVR}#1)\gdef\gmvr{\texttt{GMVR}}}

\def\PaperOne{\hyperlink{cite.London:202XP1}{Paper {I}}}
\def\PaperTwo{\hyperlink{cite.London:202XP2}{Paper {II}}}
\def\FigThreeA{Fig.~\hyperref[F3]{3a}}
\def\FigThreeB{Fig.~\hyperref[F3]{3b}}
\def\FigThreeC{Fig.~\hyperref[F3]{3c}}
\def\FigThreeD{Fig.~\hyperref[F3]{3d}}
\def\FigThreeE{Fig.~\hyperref[F3]{3e}}
\def\FigThreeF{Fig.~\hyperref[F3]{3f}}
\def\FigThreeG{Fig.~\hyperref[F3]{3g}}
\def\FigFourA{Fig.~\hyperref[F4]{4a}}
\def\FigFourB{Fig.~\hyperref[F4]{4b}}
\def\FigFourC{Fig.~\hyperref[F4]{4c}}
\def\ccHp#1{canonical confluent Heun polynomial#1}
\def\CcHp#1{Canonical confluent Heun polynomial#1}
\def\cHp#1{confluent Heun polynomial#1}
\def\CHp#1{Confluent Heun polynomial#1}
\def\cp#1{canonical polynomial#1}
\def\i{(\textit{i})}
\def\ii{(\textit{ii})}
\def\iii{(\textit{iii})}
\def\ci{\textit{i}}
\def\cii{\textit{ii}}
\def\ciii{\textit{iii}}
\def\monm#1{\langle\xi^{#1}\rangle}
\def\wrt{with respect to }
\def\pspm{{p_\star^\pm} }
\def\psp{{p_\star^+} }
\def\psm{{p_\star^-} }
\def\LcH{ \hat{L}{_{p}}^{(\tx{cH})} }
\def\CZero{{\tx{C}_0} }
\def\COne{{\tx{C}_1} }
\def\CTwo{{\tx{C}_2} }
\def\CThree{{\tx{C}_3} }
\def\CFour{{\tx{C}_4} }
\def\nnint{non-negative integer}

\def\bpar#1{\smallskip\smallskip\paragraph*{{#1}} }
\def\bparNoSkip#1{\paragraph*{\textbf{#1}}--~}
\def\iparNoSkip#1{\paragraph*{\textit{#1}}--~}
\def\ipar#1{\smallskip\smallskip\paragraph*{\textbf{\textit{#1}}}--~}
\def\tre{\tk{}'s radial equation}
\def\trp{the radial problem}
\providecommand{\mm}[1]{\textcolor{red}{[MM: #1]}} %
\newcommand{\KCL}{King's  College  London,  Strand,  London  WC2R  2LS,  United Kingdom}
\newcommand{\UIB}{Departament de Fisica, Universitat de les Illes Balears, IAC3, Carretera Valldemossa km 7.5, E-07122 Palma, Spain}
\newcommand{\NBI}{Center of Gravity, Niels Bohr Institute, Blegdamsvej 17 {2100}, {Copenhagen}, {Denmark}}
\newcommand{\UFABC}{Centro de Matem\'atica, Computa\c c\~ao e Cogni\c c\~ao, Universidade Federal do ABC (UFABC), 09210-170 Santo Andr\'e, S\~ao Paulo, Brazil}

\title{Parameterized field regularization for black hole quasinormal modes}

\author{Lionel London} \email{lionel.london@kcl.ac.uk} \affiliation{\KCL} 
\author{Marica Minucci} \email{marica.minucci@nbi.ku.dk} \affiliation{\NBI} 
\author{Melize Ferrus}          \affiliation{\KCL} 
\author{Michelle Foucoin}      \affiliation{\KCL} 
\author{Rodrigo Panosso-Macedo} \affiliation{\NBI} \affiliation{\UFABC}
\author{Alex Vano-Vinuales}     \affiliation{\UIB}

\begin{abstract}
The quasinormal modes (QNMs) of perturbed black holes are a key tool in gravitational wave observation and tests of general relativity.
However, in standard coordinates and tetrads, the QNM spatial functions diverge at the black hole event horizon and at infinity, thus presenting challenges for numerical and analytic relativity.
We introduce \textit{parameterized field regularization} (PFR), a boundary-condition-driven approach to gauge and tetrad fixing that removes these divergences.
Whether this is possible is decided by counting degrees of freedom, which defines strong and weak \textit{geometric regularity}.
For Kerr QNMs, PFR selects the Cauchy-fixing hyperboloidal coordinates.
Applied to thirteen black hole spacetimes, PFR finds five strongly and eight weakly geometrically regular cases, and yields the first regularizing gauges for Kerr--Taub--NUT and Kerr--Sen, and the first closed-form ones for Kerr--de~Sitter and Myers--Perry.
We expect PFR to be used to construct gauges for simulations and to decide, for new spacetimes and theories, whether a regularizing gauge exists.
We also expect that PFR will be relevant to QNM orthogonality in those settings.
PFR carries over to black holes beyond general relativity, including formulations in which the corrections enter as a source.
There it identifies when no single gauge regularizes every mode.
\end{abstract}
 \maketitle
\section{Introduction}
\label{s1}
\qnm{s} are the characteristic damped oscillations of perturbed \bh{s}~\cite{Kokkotas:1999bd,Berti:2009kk,Berti:2025hly}.
Their frequencies are fixed by the \bh{'s} mass and spin, which underlies the program of \bh{} spectroscopy with gravitational waves~\cite{Berti:2005ys,Giesler:2019uxc}.
Beyond the frequencies, the \qnm{} \emph{functions} play a growing role: in modeling the excitation of individual modes, in defining bilinear forms and orthogonality relations between modes~\cite{Leung:PhysRevA.49.3057,London:2023aeo,GHSS2023,Minucci:2026dgo,London:2026khd}, in studies of spectral stability~\cite{Jaramillo:2020tuu}, and in projecting individual modes, or families of modes with fixed mode numbers, out of numerical signals~\cite{London:2026khd,London:2020uva,London:2021P2}.
\par Each of these uses requires the \qnm{} functions to be well behaved.
In the standard formulation of linear \bh{} perturbation theory, they are not.
When written in \BL{} coordinates, the radial \qnm{} functions of the \tk{} equation~\cite{Teukolsky:1973ha} grow without bound at both the event horizon and spatial infinity~\cite{leaver85,Nollert:1992ifk}.
\par This divergence is not physical, for two reasons.
First, each \BL{} time slice runs from the bifurcation sphere out to spatial infinity.
Such slices therefore neither cross the future event horizon, $\mathcal{H}^+$, nor reach future null infinity, $\mathscr{I}^+$, and it is on these two surfaces that the \qnm{} boundary conditions are imposed~\cite{Schmidt:1993rcx,Zenginoglu:2011jz,Ansorg:2016ztf}.
Second, the Kinnersley tetrad, in which the \tk{} master functions are usually defined, is singular on $\mathcal{H}^+$~\cite{TeuPre74_3}.
Regularizing \qnm{} functions is therefore a problem of gauge fixing, in the sense of a choice of coordinates (infinitesimal diffeomorphisms of the background), and of tetrad fixing.
\par Two broad strategies appear in the literature.
The first is \textit{geometry-first}.
One constructs hyperboloidal slices that pass through $\mathcal{H}^+$ and terminate at $\mathscr{I}^+$, along with a compactified radial coordinate and a tetrad adapted to the conformal structure, and then studies the \qnm{} problem in these coordinates~\cite{Schmidt:1993rcx,Zenginoglu:2011jz,Ansorg:2016ztf,PanossoMacedo:2019npm,PanossoMacedo:2023qzp,Minucci:2024qrn,Gasperin2025}.
The second is \textit{equation-first}.
One works directly with the frequency-domain equations, and seeks transformations of the dependent and independent variables that build the boundary conditions into the solution.
Leaver's series solutions~\cite{leaver85,Leaver:1986JMP}, their confluent-Heun formulation~\cite{Cook:2014cta}, and the transformation of \tk{} and Press between the spin-weight $\pm s$ fields~\cite{TeuPre74_3} are of this type.
\par In the classical literature, these manipulations were not interpreted as changes of spacetime coordinates or tetrads.
The correspondence with the hyperboloidal framework was recognized only later~\cite{Schmidt:1993rcx,Ansorg:2016ztf,PanossoMacedo:2019npm,Minucci:2024qrn}.
\par In this paper, we develop the equation-first strategy into a systematic method for gauge and tetrad fixing, which we call \pfr{}.
\pfr{} introduces gauge and tetrad transformations whose parameters are tied one-to-one to the singular points of the field equation, and which act on the field equation as similarity transformations, such as the s-homotopic transformations of Heun-class equations~\cite{ronveaux1995heun}, which shift the local exponents linearly.
The parameters are then fixed by requiring that the singular exponents of the solution, which carry the boundary conditions, be independent of the mode numbers.
\par Shifting exponents in this way is classical~\cite{Riemann1857,whittaker_watson_1996,Slavyanov:2000}.
What \pfr{} adds is (\textit{a}) the restriction to shifts generated by changes of the time and azimuthal coordinates and by boosts of the tetrad, so that each has a spacetime interpretation, and (\textit{b}) the requirement that they remove all mode dependence at once.
\par Because these exponents are affine in the transformation parameters, whether this is possible reduces to a counting of degrees of freedom, which defines what we call \textit{geometric regularity}.
For a geometrically regular field, once the boundary conditions have fixed the singular exponents, the regularized field follows without an explicit construction of the gauge and tetrad.
It is analytic at the regular singular points and, at an irregular singular point, is defined by Leaver's series, which converges there only at the \qnm{} frequencies (at that point, the appropriate function class is that of Gevrey-regular functions~\cite{Gajic:2019qdd,Gajic:2024xrn}).
\pfr{} is thus not a source of new mode functions. 
Rather, it determines whether one gauge and tetrad, common to all modes, can make every mode function regular and, when they exist, identifies them.
\par
\begin{figure}[th]
    \begin{tabular}{c}
        \includegraphics[width=0.38\textwidth]{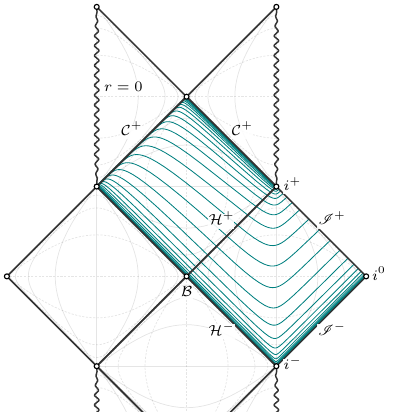}
    \end{tabular}
    \caption{Carter--Penrose diagram for the subextremal Kerr spacetime ($a/M=0.995$; symmetry-axis $(t,r)$ quotient).
    Teal curves are surfaces of constant $\tau$ (\ceqn{dtau}), which extend from the future event horizon $\mathcal{H}^+$ to future null infinity $\mathscr{I}^+$.
    The symbols $\mathcal{B}$, $\mathcal{H}^{\pm}$, $\mathcal{C}^{+}$, $\mathscr{I}^{\pm}$, $i^{\pm}$ and $i^0$ denote the bifurcation surface, the future and past event horizons, the inner (Cauchy) horizon, future and past null infinity, future and past timelike infinity, and spatial infinity, respectively.}
    \label{F:kerr}
\end{figure}

 Applied to Kerr \qnm{s}, \pfr{} selects a unique gauge and tetrad within its class.
The resulting coordinates coincide with the Cauchy-fixing hyperboloidal coordinates of Refs.~\cite{PanossoMacedo:2019npm,Minucci:2024qrn} (\fig{F:kerr}), while the tetrad is a tetrad of the physical metric.
It is the hyperboloidal tetrad of Ref.~\cite{Minucci:2024qrn} written for the physical metric, with the conformal factor placed entirely on $\bm{n}$ (\apx{App:hyp}).
\par Within the allowed class of transformations, \pfr{} thus recovers the hyperboloidal time and azimuthal functions from the boundary conditions, while the compactified radial coordinate remains a choice, and it makes the relation between the two strategies explicit.
Because \pfr{} is formulated for a general field equation with regular and irregular singular points, it also applies beyond Kerr.
\par We apply it to thirteen black hole spacetimes, which display both strong and weak geometric regularity.
Although we focus on \qnm{s}, the method applies to any linear field equation whose boundary conditions fix the local behavior of the solution at singular points, and it carries over to black holes beyond general relativity, where \qnm{} functions that are regular on the whole exterior are needed to compute the frequency shifts probed by ringdown tests of general relativity (\sec{s5}).
\par A shorter account of \pfr{} and of its main results is given in a companion Letter~\cite{London:2026nmz}, and the present paper gives the full derivations.
The main results are summarized in \sec{s:summary}, which also outlines the structure of the paper.

\subsection{Notation and conventions}
\label{s1b}
Abstract indices are Latin and coordinate indices Greek.
For example, $u^a$ denotes a vector, and $u^{\mu}$ and $u^{\tilde \mu}$ its components with respect to $x^\mu$ and $\tilde x^\mu$.
We use $x^\mu =(t,r,\theta,\phi)$ for \BL{}-type coordinates, whereas $\tilde x^\mu =(\tilde{t},r,\theta,\tilde{\phi})$ are the coordinates obtained via the \pfr{} procedure.
For Kerr, we also write them as $(\tau,r,\theta,\varphi)$.
The metric signature is $(-,+,+,+)$, and null tetrads $(\bm{\ell},\bm{n},\bm{m},\bm{m}^*)$ are normalized as $\bm{\ell}\cdot\bm{n}=-1$, $\bm{m}\cdot\bm{m}^*=1$.
For Kerr, $M$ and $a$ denote the mass and specific angular momentum of the black hole, and $r_+$ and $r_-$ the radii of the event and Cauchy horizons, the roots of
\begin{equation}
\Delta=r^2-2Mr+a^2=(r-r_+)(r-r_-) \, .
\label{eq:Delta_notation}
\end{equation}
The horizons have surface gravities $\varkappa_{r_\pm}$ and angular velocities $\Omega_{r_\pm}$ (\sec{s3}).
The \tk{} master function of spin weight $s$ is denoted by ${}_s\Psi$.
Its boost weight, $c$, equals $s$, because the master function is built with the Killing--Yano coefficient
\begin{equation}
\zeta=r-ia\cos\theta \, ,
\label{eq:zeta_KY}
\end{equation}
which is invariant under boosts and spin rotations, \textit{e.g.}, ${}_{-2}\Psi=\zeta^{4}\Psi_4$ (\ceqn{eq:TeukMaster_NewmanPenrose}).
In the Kinnersley tetrad,
\begin{equation}
\zeta=-1/\rho \, ,
\label{eq:zeta_rho}
\end{equation}
where $\rho$ is a Newman--Penrose spin coefficient (\apx{app:Dagger}).
For brevity, we write the radial function ${}_sR_{\omega \ell m}(r)$ as $R_s(r)$, keeping the spin weight $s$ but omitting its explicit dependence on the frequency $\omega$ and the harmonic numbers $\ell$ and $m$.
Likewise, we write the angular function ${}_sS_{\omega \ell m}(\theta)$ as $S_s(\theta)$.
\par In the hyperboloidal literature, the \textit{height function} $H(r)$ is defined by~\cite{Zenginoglu:2007jw,Zenginoglu:2011jz,PanossoMacedo:2023qzp}
\begin{equation}
    \label{eq:height_function}
    \tilde t \; = \; t + H(r) \; .
\end{equation}
\pfr{} works with its radial derivative, $h_t=dH/dr$, and with the analogous height-function derivative $h_z$ of each symmetry coordinate $z$, including the azimuthal coordinate, $z=\phi$, as defined in \eqn{p15}.
\par The \pfr{} parameters are of two kinds.
The gauge parameters $\alpha^{(z)}_k$ of the height-function derivatives $h_z(r)$ (\ceqn{p15b}), namely the constant term $\alpha^{(z)}_0$ and the residues $\alpha^{(z)}_k$, $k\geq1$, come in one set for each symmetry coordinate $z\in\{t,\phi\}$.
The tetrad parameters $\kappa_k$ number one for each finite regular singular point $r_k$, written $\kappa_\pm$ at the horizons $r_\pm$ and $\kappa_c$ at a cosmological horizon $r_c$.
When all $\kappa_k$ take a common value, we denote it by $\kappa$.
The tetrad parameters $\kappa$ should not be confused with the surface gravities $\varkappa_{r_h}$ of the horizons $r_h$.
The singular exponents of the scaling function are denoted by $\beta_k$ in general and, for the compactified Kerr problem of \sec{s3}, by $\mathcal{K}_j$ (\ceqn{K-beta}).
The integers used to count degrees of freedom are defined in \apx{app:GeometricRegularity} and collected in \ctbl{T:counting}.

\section{Summary of results}
\label{s:summary}
\par
\begin{figure*}[ht]
    \begin{tabular}{c}
        \hspace{-0.8cm}\includegraphics[width=0.96\textwidth]{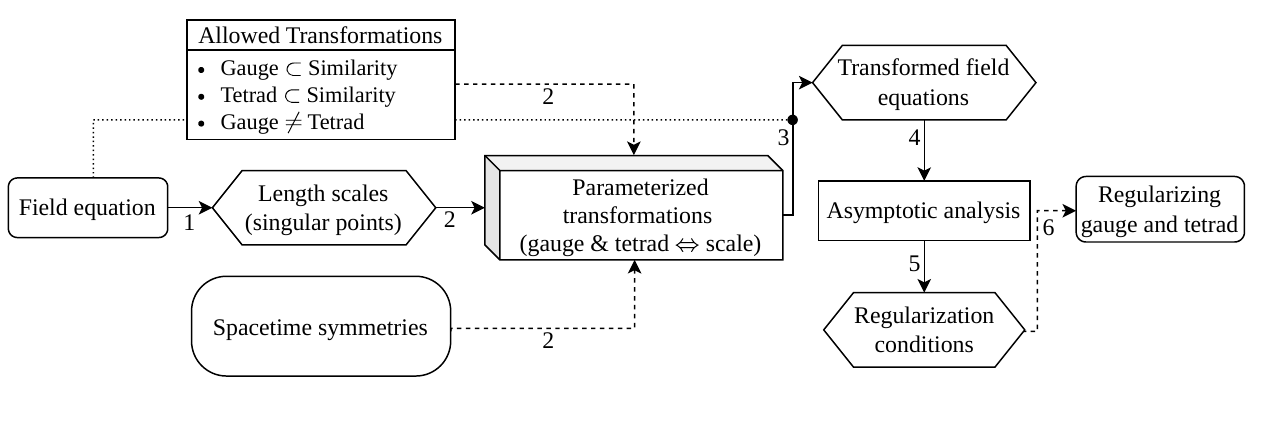}
    \end{tabular}
    \caption{Diagram of \pfr{}.
    The numbers on the edges give the sequence in which operations are performed.
    Dashed lines mark the (optional) components that give regularization a geometric meaning (\textit{i.e.}, a coordinate gauge and a tetrad).
    Dotted lines mark the connections required to evaluate a step.
    In the central box, \textit{scale} abbreviates \textit{scaling function}.}
    \label{F:pfr}
\end{figure*}

 The central result of this paper is a method, \pfr{}, for deriving regularizing gauge and tetrad choices from the boundary conditions of a linear field equation (\sec{s2} and \fig{F:pfr}).
For an equation with regular singular points and at most one irregular singular point, \pfr{} attaches one gauge parameter per singular point (the constant term only when the point at infinity is irregular) to each height-function derivative of a symmetry-adapted coordinate, and one tetrad parameter per finite regular singular point to a boost of the tetrad.
These transformations act on the field equation as similarity transformations, so that the singular exponents of the solution become affine functions of the parameters and of the mode numbers.
Requiring the exponents to be independent of the mode numbers yields a linear system that splits into one block per symmetry and one tetrad block.
A field is geometrically regular when every block is consistent: strongly so if the parameters are then fixed uniquely, and weakly so if some remain free (\apx{app:GeometricRegularity}).
Uniqueness here, and throughout this paper, means uniqueness within the \pfr{} class, in which gauge and tetrad parameters sit only at the singular points of the radial equation.
Regularizing gauges outside this class exist, such as the radial-fixing hyperboloidal gauge of Kerr, whose logarithmic term sits at $r=0$ (\sec{s4c}), and any hyperboloidal gauge yields regular \qnm{} functions.
Checking this criterion requires no explicit construction of coordinates or tetrads.
\par For Kerr \qnm{s} (\sec{s3}), the system is complete, and \pfr{} fixes all gauge and tetrad parameters uniquely.
In the resulting coordinates and tetrad, the \qnm{} functions are finite from $\mathcal{H}^+$ to $\mathscr{I}^+$.
The \pfr{} tetrad, a tetrad of the physical metric, is a boost of the Kinnersley tetrad by $\Delta=(r-r_+)(r-r_-)$.
It is the hyperboloidal tetrad of Ref.~\cite{Minucci:2024qrn} written for the physical metric, with the conformal factor placed entirely on $\bm{n}$, and both yield the same regular radial function (\apx{App:hyp}).
The tetrad parameters at the two horizons take a common value, and the boost reduces to that of \tk{} and Press: the regularized field coincides, up to a constant, with the spin-$(-s)$ field in their dagger tetrad, and pairing the dagger tetrad with the opposite tetrad parameter regularizes the time-reversed problem, on slices from $\mathcal{H}^-$ to $\mathscr{I}^-$ (\apx{app:Dagger}).
The same construction applies to Reissner--Nordstr\"om and to Kerr--Newman in the Dudley--Finley approximation, whereas higher-derivative corrections can be accommodated by, but not removed by, gauge and tetrad choices of the \pfr{} type (\sec{s4}).
Beyond general relativity (GR), \pfr{} applies unchanged when the corrections shift the horizon quantities, and also when they enter as a source of the Kerr \tk{} equation.
It also identifies, from the exponents alone, the cases in which no mode-independent gauge exists (\sec{s5}).
\par Applied to thirteen black hole spacetimes (\sec{s4a}, \sec{s4c} and \apx{app:Survey}), \pfr{} confirms the counting criterion in every case.
Kerr, Kerr--Newman, Kerr--Taub--NUT, Kerr--Sen and Reissner--Nordstr\"om, the charged cases with a \tk{}-type equation in the Dudley--Finley approximation, share Kerr's singular structure and are strongly geometrically regular.
The (anti-)de~Sitter, three-dimensional and five-dimensional cases are weakly geometrically regular.
Their radial equations have more singular points without boundary conditions than are needed to absorb the condition at infinity (\ceqn{D11}), and the associated parameters remain free.
In all thirteen cases, the residues of the regularizing height-function derivatives at the event horizon are fixed by its surface gravity and angular velocity, as for Kerr.
The residual freedom of weakly regular fields is not innocuous.
For Kerr--de~Sitter, two regularizing gauges give slices that are, respectively, partly timelike and everywhere spacelike on the exterior.
\par Table~\ref{T:summary} collects these thirteen spacetimes (the twelve of the survey of \sec{s4c} and Kerr--Newman in the Dudley--Finley approximation of \sec{s4a}), together with their geometric regularity and the regularizing gauges available in the prior literature. 
For ten of them, a hyperboloidal or otherwise regularizing gauge has been constructed before, in most cases from the asymptotic structure of the spacetime at the boundaries of the \qnm{} domain.
For five-dimensional Myers--Perry, the prior construction is partial, and for Kerr--Taub--NUT and Kerr--Sen we are not aware of one.
\pfr{} yields a regularizing gauge in all thirteen cases from the boundary conditions of the radial equation alone, independently of whether one was previously known.
Its height-function derivatives coincide with known ones for Kerr, Reissner--Nordstr\"om and Schwarzschild--anti-de~Sitter.
They provide the first regularizing gauges for Kerr--Taub--NUT and Kerr--Sen, the first in closed form for Kerr--de~Sitter and Myers--Perry, and new slicings of the remaining six spacetimes, which already had closed-form regularizing gauges.
Other hyperboloidal slicings, such as the constant-mean-curvature slices of Schwarzschild and Reissner--Nordstr\"om~\cite{Malec:2003dq,Tuite:2013hza}, are not compared here.
Their height-function derivatives involve square roots of the metric functions, are not rational in $r$, and so lie outside the \pfr{} class.
\begin{table*}[t]
    \centering
    \footnotesize
    \renewcommand{\arraystretch}{1.2}
    \setlength{\tabcolsep}{4pt}
    \begin{tabular}{@{}l c l c c c c c@{}}
        \hline\hline
        Spacetime & Regularity & Prior regularizing gauge & Type & This work & Spacelike & Status & $s$ \\
        \hline
        Kerr & strong & Ref.~\cite{PanossoMacedo:2019npm}, Eqs.~(14), (28), (71) & H & \eqn{heights} & yes & Known & $s$ \\
        Kerr--Newman (Dudley--Finley) & strong & Ref.~\cite{Arcos:2026eis}, Eq.~(2)$^{a}$ & H & \eqn{eq:heights_KN} & yes & New slicing & $s$ \\
        \rowcolor{newgauge}Kerr--Taub--NUT & strong & --- &  & \eqn{eq:H-flat} & yes$^{b}$ & \textit{\textbf{First}} & $s$ \\
        \rowcolor{newgauge}Kerr--Sen & strong & --- &  & \eqn{eq:H-flat} & yes & \textit{\textbf{First}} & $0$ \\
        Reissner--Nordstr\"om & strong & Ref.~\cite{PanossoMacedo:2018hab}, Eqs.~(137)--(139) & H & \eqn{eq:H_RN} & yes & Known & $s$ \\
        \rowcolor{newgauge}Kerr--de~Sitter & weak & Ref.~\cite{Dyatlov:2010hq}, Sec.~1, after Eq.~(1.3) & C & \eqn{eq:H-dS} & partly$^{c}$ & \textit{\textbf{Closed form}} & $s$ \\
        \rowcolor{newgauge}\quad ($r_-$-residue gauge) &  &  &  & \eqn{eq:H-KdS-rm} & yes & \textit{\textbf{Closed form}} &  \\
        \rowcolor{newgauge}\quad (corner-$L$ gauge) &  &  &  & \eqn{eq:H-KdS-L} & yes & \textit{\textbf{Closed form}} &  \\
        Schwarzschild--de~Sitter & weak & Ref.~\cite{Sarkar:2023rhp}, Eqs.~(2.23), (2.48), (2.62) & H & \eqn{eq:H-dS} & yes & New slicing & $s$ \\
        Reissner--Nordstr\"om--de~Sitter & weak & Ref.~\cite{Destounis:2023nmb}, Eqs.~(7), (14) & H & \eqn{eq:H-dS} & yes & New slicing & $s$ \\
        Kerr--anti-de~Sitter & weak & Ref.~\cite{Cardoso:2013pza}, Eq.~(2.15) & N & \eqn{eq:H-AdS} & yes & New slicing & $s$ \\
        Schwarzschild--anti-de~Sitter & weak & Ref.~\cite{Boyanov:2023qqf}, Eqs.~(13)--(16) & H & \eqn{eq:H-SAdS} & yes & Known & $s$ \\
        BTZ (3D) & weak & Ref.~\cite{Natsuume:2020snz}, Eq.~(2.9)$^{d}$ & N & \eqn{eq:H-AdS} & yes & New slicing & $0$ \\
        \rowcolor{newgauge}Myers--Perry (5D) & weak & Ref.~\cite{Peters:2026ofa}, Eqs.~(5.4)--(5.6)$^{e}$ & C & \eqn{eq:H-MP} & yes & \textit{\textbf{Closed form}} & $0$ \\
        Tangherlini (5D) & weak & Ref.~\cite{PanossoMacedo:2023qzp}, Eq.~(136) & H & \eqn{eq:H-Tang} & yes & New slicing & $0$ \\
        \hline\hline
    \end{tabular}
    \caption{Spacetimes treated in this paper.
    The spin weight is listed in the last column, as a symbolic $s$ for \tk{}-type equations and as $0$ for the scalar wave equation (with a mass term for BTZ).
    Geometric regularity is strong or weak in the sense of \cdefn{d2} and \cdefn{d3}; all thirteen fields are regularized by \pfr{}, and the counting behind each verdict is given in \ctbl{T:survey-count} (for Kerr--Newman in the Dudley--Finley approximation, it coincides with that for Kerr; \sec{s4a}).
    The third column points to one prior construction of a regularizing gauge, \textit{i.e.}, a coordinate system whose constant-time slices are regular at the future event horizon and reach the outer boundary of the \qnm{} domain: future null infinity, the future cosmological horizon, or the anti-de~Sitter boundary; ``---'' marks cases for which we are not aware of one.
    Equation numbers refer to the latest arXiv versions.
    The fifth column gives the height-function derivatives of this work (for weakly regular fields, in the zero-residue choice of \apx{app:Survey}, and for Kerr--de~Sitter also in the $r_-$-residue and corner-$L$ gauges of \sec{s4c}); the basis for each entry is given next to the corresponding equation in \apx{app:Survey}.
    The type of that gauge is given in the fourth column: H for hyperboloidal (minimal gauge), N for ingoing null coordinates of Eddington--Finkelstein type, and C for horizon-penetrating slices assembled from cut-off functions.
    The sixth column records whether the $\tilde t=$ const slices of that gauge are everywhere spacelike in the exterior, at all polar angles, which we checked on grids spanning the subextremal parameters of each spacetime.
    In the seventh column, \textit{\textbf{First}} marks the two spacetimes for which we are not aware of any prior regularizing gauge; \textit{\textbf{Closed form}}, spacetimes whose prior regularizing gauges use cut-off functions, for which ours are the first in closed form; ``New slicing'', height-function derivatives that differ from the prior ones, \textit{i.e.}, give different slices, not only a constant shift of $\tilde t$, for spacetimes that already had a closed-form regularizing gauge; and ``Known'', height-function derivatives that coincide with a prior one.
    Shaded rows are \textit{\textbf{First}} or \textit{\textbf{Closed form}}; for weakly regular fields, where the \pfr{} family has free residues, ``New slicing'' is a weak statement, since every member differs from the prior gauge.
    $^{a}$Built for the coupled gravito-electromagnetic perturbations, not for the Dudley--Finley equation.
    $^{b}$Except near the Misner strings on the symmetry axis, where all constant-$t$ surfaces are timelike for any choice of height-function derivative.
    $^{c}$In the zero-residue choice, the slices become timelike in part of the exterior above a threshold spin that rises from $a/M\simeq0.90$ (small cosmological constant $\Lambda$) to $a/M\simeq1.02$ ($\Lambda M^2=0.11$), for instance on $r_+<r<2.875\,M$ at the equator ($r_+<r<2.842\,M$ on the symmetry axis) when $a/M=0.995$ and $\Lambda M^2=0.03$; the slices of the $r_-$-residue and corner-$L$ gauges are spacelike everywhere.
    $^{d}$Ingoing coordinates in the rotating case; in the non-rotating limit, our gauge coincides with that of Ref.~\cite{Carballo:2024kbk}, in which regular \qnm{} functions were found.
    $^{e}$Slices that penetrate the horizon and become asymptotically null at large $r$, assembled from cut-off functions rather than given in closed form.}
    \label{T:summary}
\end{table*}
\par The paper is organized as follows.
\Sec{s2} presents \pfr{} as a six-step algorithm.
\Sec{s3} applies it to Kerr \qnm{s}, and \sec{s4} discusses other spacetimes and the survey.
We conclude in \sec{s5}.
The appendices contain the comparison with the hyperboloidal Cauchy-fixing gauge (\apx{App:hyp}), the Kerr background and \tk{} formalism (\apx{app:Kerr}), the dagger transformation (\apx{app:Dagger}), the counting criterion for geometric regularity (\apx{app:GeometricRegularity}), the survey tables and diagrams (\apx{app:Survey}), the relation between gauge, tetrad and similarity transformations (\apx{app:Geometry}), the relation between boundary conditions and similarity transformations (\apx{App:2}), and further details of the Kerr calculation (\apx{App:2a}).
\section{Parameterized field regularization}
\label{s2}
\par We now outline \pfr{}.
\pfr{} works on the singular exponents of the field equations.
Its only spacetime input is that $\omega$, $m$ and $s$ are conjugate to $t$, $\phi$ and the boost weight.
The gauge and tetrad are its output, not its input.
\pfr{} applies only when the field's asymptotic behavior can be determined analytically.
For simplicity, we restrict it to field equations that are linear and homogeneous (\textit{i.e.}, source free). 
The source term, if present, is transformed by the same similarity transformation (\sec{s5}).
We also require the gauge and tetrad to be independent of the field mode numbers, including spin and boost weight.
Motivated by common black hole problems, we assume that the field equations contain at most one irregular singular point in each variable.
\Sec{s3} gives a complete worked example.
\par Throughout, we use the classical notion of singular points of a linear ordinary differential equation~\cite{whittaker_watson_1996}.
For an equation of the form $\psi''+p\,\psi'+q\,\psi=0$ (\ceqn{p1} below), a point $r_k$ is \textit{ordinary} if $p$ and $q$ are analytic there, and \textit{singular} otherwise.
A singular point is \textit{regular} if $(r-r_k)\,p$ and $(r-r_k)^2\,q$ are analytic at $r_k$.
Solutions then behave locally as powers, $\psi\sim(r-r_k)^{\beta}$, where the two allowed exponents $\beta$ are the roots of an algebraic (indicial) equation.
Otherwise the singular point is \textit{irregular}, and solutions behave locally as exponentials multiplied by powers.
An example is the point at infinity of the radial \tk{} equation, where solutions behave as $e^{\pm i\omega r}\,r^{\beta}$.
In black hole perturbation theory, horizons are regular singular points of the radial equation, and the asymptotic boundary is either a regular or an irregular singular point.
\qnm{} boundary conditions are therefore statements about which of the two local behaviors the solution must have at each boundary point.
\smallskip
\par \pfr{} rests on a property of the field that we call \textit{geometric regularity}~(see \cdefn{d1}).
\begin{definition}[Geometric regularity]
    \label{d1}
    Let $\mcL$ be the linear differential operator for a field in one variable, and let the field of interest solve $\mcL \, \psi = 0$.
    Further, let the solution for $\psi$ be of the form $\psi=\eta f$, where $\eta$ is the non-analytic part of the field, containing all of its singular behavior at the singular points, and $f$ is the Frobenius series solution, \textit{i.e.}, the analytic part.
    The field is said to be \textbf{geometrically regular} if and only if there exists a net gauge and/or tetrad transformation such that $\eta$ is always regular.
\end{definition}
\apx{app:GeometricRegularity} gives a test of geometric regularity that relies only on counting degrees of freedom, so that the regularizing gauge and tetrad need not be constructed.
Requiring the singular exponents to be independent of the mode numbers gives a linear system for the parameters of the gauge and tetrad (Steps~2 and~3 below).
This system splits into one block per symmetry-adapted coordinate and one tetrad block.
Within the \pfr{} class, the field is geometrically regular if and only if every block is consistent.
It is \textit{strongly} geometrically regular (\cdefn{d2}) if the parameters are then fixed uniquely, and \textit{weakly} so (\cdefn{d3}) if some remain free.
Consistency thus guarantees that the regularity conditions can be imposed, and uniqueness guarantees that they determine the gauge and tetrad.
\par For simplicity, horizons are assumed non-degenerate, \textit{i.e.}, simple roots of the \textit{horizon function}, the metric function that vanishes at the horizon radii (such as $\Delta$ for Kerr and $\Delta_r$ for Kerr--de~Sitter, as listed in \ctbl{T:survey-sing}), so that they are regular singular points of the radial equation.
If the horizon is extremal, its root is double and the horizon becomes a rank-one irregular singular point, so that the radial equation has two irregular singular points, the horizon and infinity.
\par The counting of \apx{app:GeometricRegularity} allows at most one irregular singular point, at $r_0$ (Step~2 below).
Its extension to extremal black holes, which requires deciding how many irregular points the criterion admits, is left to future work.
The \pfr{} gauge of \sec{s3} shows how the extremal limit leaves the \pfr{} class.
As $r_-\rightarrow r_+$, its height-function derivatives tend to functions with a double pole at $r=M$, outside the \pfr{} class of simple poles, so near-extremal black holes lie at the edge of the present construction.
\smallskip
\bpar{\textbf{Overview:}} The following step-by-step overview follows \fig{F:pfr}, which shows \pfr{} as a six-step algorithm that takes one or more field equations as input and optionally outputs a field-regularizing gauge and tetrad.
Steps 1--5 largely follow the standard construction of Frobenius series solutions~\cite{whittaker_watson_1996}. 
What \pfr{} adds is that, for a geometrically regular field, the Frobenius scaling factor can be parameterized (Steps $2$ and $3$) and interpreted as gauge and tetrad choices (Steps $5$ and $6$).
\textit{Alternatively}, for a geometrically regular field one need not construct the regularizing gauge and tetrad explicitly.
The method of Frobenius, with the singular exponents fixed by the boundary conditions, already provides the regularized field near the regular singular points.
At an irregular singular point, the corresponding series are asymptotic, and the regularized field is defined there by Leaver's series, convergent only at the \qnm{} frequencies (see Refs.~\cite{Gajic:2019qdd,Gajic:2024xrn} for the Gevrey-regular function class).
Equivalently, the regularized equation is the frequency-domain representation of the field equation in a gauge and tetrad adapted to the boundaries of interest, as in the hyperboloidal approach~\cite{Zenginoglu:2011jz,PanossoMacedo:2019npm,PanossoMacedo:2023qzp,Gasperin2025}.
\pfr{} proceeds as follows:
\bpar{\textbf{Step 1:}} Let the field equation of interest be a linear second-order ordinary differential equation in canonical form\footnote{See, \textit{e.g.}, Sec.~10.6 of Ref.~\cite{whittaker_watson_1996}.}:
\begin{align}
    \label{p1}
     \dfrac{d^2 \psi(r)}{d r^2} + p({\bm{\mu}},r) \dfrac{d \psi(r)}{dr} + q({\bm{\nu}},r) \psi(r)  \; = \; 0 \; .
\end{align} 
In \eqn{p1}, $\psi(r)$ represents the field of interest, and $p$ and $q$ are typically rational functions of the domain variable $r$~\cite{whittaker_watson_1996,Kristensson:2010}.
Both $\bm{\mu}$ and $\bm{\nu}$ are lists of constants defined by the partial-fraction decomposition of $p$ and $q$, respectively.
Henceforth, we write all rational functions in partial-fraction form, so that each term depends on a single singular point.
\par The physical setting may have many inherent length scales, but those relevant for \pfr{} are defined by the regular and irregular singular points of \eqn{p1}.
These may be determined in the standard way (see, \textit{e.g.}, Refs.~\cite{ARFKEN2013401,Kristensson:2010,whittaker_watson_1996}).
\par Without loss of generality, we take $r$ to be the radial coordinate, as is relevant for defining the dominant length scales of black hole systems, such as that associated with the event horizon.
\bpar{\textbf{Step 2:}} Let the set of all singular points of \eqn{p1} be 
\begin{align}
    \label{p2}
    \mathcal{S}_N \; = \; \{r_0,r_1,r_2,\ldots,r_{N-2}, r_{N-1}\}\; ,
\end{align}
and let $r_0$ be the singular point whose nature is not prescribed, \textit{i.e.}, it may be either regular or irregular, while $r_1, r_2, \ldots, r_{N-1}$ are all regular singular points.
\smallskip
\par The second step of \pfr{} introduces the gauge and tetrad freedom that the later steps fix.
Each transformation below acts on the radial equation as a similarity (\textit{i.e.}, scaling, or s-homotopic) transformation~\cite{ronveaux1995heun,Slavyanov:2000}, which multiplies the field by a function of $r$.
Such a factor
($i$) changes the behavior of the field at each singular point while preserving the physical boundary conditions (for \qnm{s}, ingoing at the horizon and outgoing at infinity)~\cite{leaver85,TeuPre74_3}, and
($ii$) for the classes below, is exactly the effect of a change of gauge or tetrad, each dependent on physical length scales and spacetime symmetries~\cite{Hawking:1972hy,TeuPre74_3,Campanelli:2000nc,Zenginoglu:2011jz,PanossoMacedo:2019npm,Minucci:2024qrn} (\apx{app:Geometry}).
Regularization alone requires only ($i$), whereas interpreting it as a choice of geometry also requires ($ii$).

\bpar{Parameterized gauge and tetrad:}
The gauge transformations of this type are
\begin{subequations}
\label{p15}
\begin{align}
    \label{p15a}
    d\tilde{z} \; &= \; dz \, + \, h_z(r)\,dr \; ,
    \\
    \label{p15b}
    h_z(r)\; &=\; \alpha^{(z)}_0 + \sum_{k=1}^{N-1} \, \frac{\alpha^{(z)}_k}{r-r_k} \; ,
\end{align}
\end{subequations}
with $\alpha^{(z)}_0$ present only if $r_0$ is irregular (\apx{app:GeometricRegularity}).
In \eqn{p15a}, $z$ is a coordinate for which the metric possesses a translational symmetry.
For a spherically symmetric spacetime in Schwarzschild--Droste coordinates, $z=t$.
For a spacetime with azimuthal symmetry in \BL{} coordinates, $z\in\{t,\phi\}$~\cite{BoyerLindquist:1967}.
We call $h_z$ the \textit{height-function derivative} of $z$, and $H_z$ the height function of $z$, where
\begin{align}
    \label{eq:height_function_z}
    H_z(r) \; &= \; \int h_z\,dr \; ,
    \qquad
    \tilde z \; = \; z+H_z \; .
\end{align}
For $z=t$, $H_t$ is the height function $H$ of \eqn{eq:height_function}, and
\begin{align}
    \label{eq:ht_dHdr}
    h_t \; &= \; \frac{dH}{dr} \; .
\end{align}
Each $h_z$ carries its own gauge parameters: the constant term, $\alpha^{(z)}_0$, and the \textit{height-function residues}, or simply \textit{residues},
\begin{align}
    \label{eq:residues}
    \alpha^{(z)}_k \; &= \; \mathrm{Res}_{r_k}(h_z) \; , \qquad k=1,\dots,N-1 \; .
\end{align}
A mode then acquires a radial factor that depends on the height functions,
\begin{align}
    \label{eq:mode_radial_factor}
    e^{-i\omega t+im\phi} \; &= \; e^{-i\omega \tilde t+im\tilde\phi}\, e^{i\omega H_t-imH_\phi} \; .
\end{align}
The central observation of the hyperboloidal approach is that such changes of time regularize \qnm{} functions in the frequency domain~\cite{Zenginoglu:2007jw,Zenginoglu:2011jz,Ansorg:2016ztf,PanossoMacedo:2023qzp}, and \pfr{} uses them in this sense.
\smallskip
\par Tetrad vectors are geometric objects, so the tetrad transformations below are independent of the coordinate transformation of \eqn{p15a}, which changes only their components.
Both act on the physical metric.
In contrast to the hyperboloidal approach, no conformal rescaling is involved (\apx{App:hyp}).
\par Given the Newman--Penrose tetrad $(\bm{\ell},\bm{n},\bm{m},\bm{m}^*)$, we consider two classes of tetrad transformations that act on the field equations as similarity transformations.
The first class, which we call \textit{tilde transformations}, is
\begin{align} 
    \label{tilde}
    \tilde{\bm{\ell}} \; &= \; \lambda(r) \, \bm{\ell}
    \\ \nonumber
    \tilde{\bm{n}} \; &= \; \lambda(r)^{-1} \, \bm{n}
    \\ \nonumber
    \tilde{\bm{m}} \; &= \; \bm{m} \; ,
\end{align}
with the boost function
\begin{align}
    \label{eq:lambda}
    \lambda(r) \; = \; \prod_{k=1}^{N-1}(r-r_k)^{(1-\kappa_k)/2} \; ,
\end{align}
where the $\kappa_k$ are real tetrad parameters, one per finite regular singular point (\apx{app:Geometry}).
Under \eqn{tilde}, a field of boost weight $c$ is multiplied by $\lambda(r)^{c}$.
For \tk{}'s master functions, the boost weight equals the spin weight, $c=s$~\cite{GHP:1973a,Teukolsky:1973ha}.
They are built from the Weyl scalars $\Psi_0$ and $\Psi_4$, whose boost and spin weights are equal, $+2$ and $-2$ respectively, and from the Killing--Yano coefficient $\zeta=r-ia\cos\theta$, which no boost or spin rotation changes, \textit{e.g.}, ${}_{-2}\Psi=\zeta^{4}\Psi_4$ (\apx{App:hyp}).
Tilde transformations are continuous boost transformations that rescale the two real null vectors $\bm{\ell}$ and $\bm{n}$ inversely, while keeping $\bm{m}$ unchanged and preserving the normalization condition $\bm{\ell} \cdot \bm{n}=-1$.
They form a subclass of the type III transformations of Ref.~\cite{Chandrasekhar:1983mt}.
The second class, which we call \textit{dagger transformations}, swaps the ingoing and outgoing null directions, $\bm{\ell}\leftrightarrow \bm{n}$, accompanied by $\bm{m}\leftrightarrow\bm{m}^*$, which reverses the signs of the spin and boost weights.
\par Tilde transformations are the working tool of \pfr{}, and we use them throughout.
Dagger transformations provide an equivalent relabeling.
For Kerr, the tilde-boosted spin-$s$ field of \sec{s3} coincides, up to a constant, with the spin-$(-s)$ field in the dagger tetrad, and the opposite combination of dagger tetrad and tetrad parameter regularizes the time-reversed problem (\apx{app:Dagger}).

\par Since the \pfr{} gauge transformation depends on up to $N$ parameters for each symmetry coordinate $z$ ($\alpha^{(z)}_0$ only when $r_0$ is irregular), and the \pfr{} tetrad transformation depends on $N-1$ parameters, one per finite regular singular point, the gauge and tetrad transformations impart new parameters to the field equation in proportion to its number of singular points.
Because the result is an equivalence transformation of the original field equation, the problem does not become more complex.

\smallskip
The subsequent steps construct the asymptotic behavior of the field in terms of the \pfr{} parameters and, from it, a complete set of regularization conditions, one for each parameter.

\bpar{\textbf{Step 3:}} Having identified the singular point structure of \eqn{p1} through $\mathcal{S}_N$, we now seek a transformation that simplifies the equation while preserving its singular point structure.
Together, the gauge transformation of \eqn{p15a} and the tetrad transformation of \eqn{tilde} relate the original field to the transformed one through a single parameterized factor, $\Gamma(r)$, the product of the gauge and tetrad factors, $\Gamma_\alpha$ and $\Gamma_\kappa$, of \apx{app:Geometry}.
Being an equivalence transformation, it leaves the singular structure unchanged and shifts only the singular exponents.
We write the transformed field as the product of a scaling function, $\eta(r)$, and a new dependent variable, $f(r)$,
\begin{subequations}
    \label{p3}
    \begin{align}
        \psi(r) \; &= \; \eta(r)\, f(r) \; ,
        \\
        \label{p5}
        \tilde{\mcL}_r \, f(r) \; &= \; 0 \; , \quad
        \tilde{\mcL}_r \; = \; \eta(r)^{-1} \, \mcL_r \, \eta(r) \; ,
    \end{align}
\end{subequations}
where $\mcL_r\,\psi(r)=0$ is \eqn{p1} in the new gauge and tetrad.
We choose $\eta(r)$ to contain all of the non-analytic behavior of $\psi(r)$ at the singular points, so that $f(r)$ is the Frobenius part, as in \cdefn{d1}.
The singular structure $\mathcal{S}_N$ then fixes its form.
The product of power-law factors $(r - r_k)^{\beta_k}$ encodes the behavior at the regular singular points $r_1, \ldots, r_{N-1}$, while the exponential factor $e^{\beta_0(r-r_0)}$ governs the behavior at $r_0$,
\begin{align}
    \label{eq:similarity}
    \eta(r) \; = \; e^{ \beta_0 (r-r_0) } \,
    \prod_{k=1}^{N-1} \,(r-r_k)^{\beta_k} \; .
\end{align}
The exponents $\beta_k$ are those of the field in the transformed gauge and tetrad.
They carry everything \pfr{} needs.
Through \eqnsa{F6}{F14}, they depend on the gauge parameters $\alpha^{(z)}_k$, the tetrad parameters $\kappa_k$ and the mode numbers.
The boundary conditions fix them (Step~4), and regularization requires them to be independent of the mode numbers (Steps~5 and~6).
The tetrad contributes one parameter, $\kappa_k$, per finite regular singular point~(\ceqn{F14}).
For Kerr, the regularization conditions select $\kappa_k=-1$ at both horizons, so that the spin-$s$ \tk{} function, of boost weight $c=s$, is boosted to $\Delta^{s}R_s$~(\sec{s3}).
The boost does not change the spin weight.
For Kerr, this single boost is, up to a constant, the transformation of \tk{} and Press~\cite{TeuPre74_3} (\sec{s3}).

\bpar{\textbf{Step 4:}} The singular exponents $\beta_0,\dots,\beta_{N-1}$ are determined by the \qnm{} boundary conditions, expressed in terms of the physical and \pfr{} parameters, as in the construction of Frobenius-type series solutions~\cite{leaver85,Cook:2014cta,London:2023aeo,London:2023idh} (\apx{App:2}).

\bpar{\textbf{Step 5:}} Imposing a regularization condition on the exponents $\beta_k$ yields algebraic constraint equations.
These exponents depend on two sets of quantities: the free parameters $\alpha^{(z)}_k$ and $\kappa_k$ introduced in \eqnsa{p15b}{eq:lambda}, and the mode parameters characterizing the perturbation (\textit{e.g.}, frequency, azimuthal number, and spin weight, with the precise set determined by the symmetries of the spacetime).
The regularization condition requires the $\beta_k$ to be independent of all mode parameters.
Equivalently, the coefficient of each mode parameter in the $\beta_k$ expressions must vanish.
Because this must hold for all modes at once, it yields a system of algebraic constraints on $\alpha^{(z)}_k$ and $\kappa_k$.

The system is linear and splits into one block per symmetry and one tetrad block (\apx{app:GeometricRegularity}).
In practice, the $\kappa_k$ are determined first, as they are isolated by the constraints that eliminate the spin-weight-dependent terms.

\bpar{\textbf{Step 6:}} Finally, the same requirement, that the exponents $\beta_k$ be independent of the mode parameters, determines the parameters $\alpha^{(z)}_k$.
Since the $\alpha^{(z)}_k$ appear linearly in the expressions for $\beta_k$, this yields a unique solution when the field is strongly geometrically regular~(\cdefn{d2}), and hence a unique set of exponents $\beta_k$.
Otherwise, some parameters remain free~(\cdefn{d3}).
The regularity of the resulting field at each boundary point is then read off from the $\beta_k$, which are now independent of the mode numbers.
At a point where a boundary condition is imposed, the remaining exponent is a mode-independent constant with nonnegative real part.
For Kerr, it vanishes at the event horizon, and at infinity it describes the $1/r$ decay of the field~(\sec{s3}).
A point without a boundary condition, such as the Kerr inner horizon, lies outside the domain of interest.
There the exponent is not set locally, although its parameters may be fixed by the condition at infinity (as for Kerr).
With the resulting $\alpha^{(z)}_k$ substituted, the transformed operator $\tilde{\mathcal{L}}_r$ of \eqn{p5} takes a canonical form whose coefficients depend only on the physical parameters of the spacetime and the mode numbers of the perturbation.

\bpar{\textbf{Geometric description:}} For a strongly geometrically regular field, the regularization conditions determine the height-function derivatives $h_z(r)$ of \eqn{p15b} uniquely, and therefore the coordinate transformation of \eqn{p15a} (see \apx{app:Geometry}).

\section{Application to Kerr quasinormal modes}
\label{s3}
In this section, we apply the \pfr{} scheme of \sec{s2} to gravitational perturbations of the Kerr spacetime.
We show that the \qnm{} boundary conditions alone select coordinates and a tetrad in which the \qnm{} functions are finite on the whole black hole exterior.
The resulting time slices cross the future event horizon and reach future null infinity, without these properties being imposed \textit{a priori}, and without explicit control of the spacetime causal structure.
In the remainder of this section, we first recall the Kerr metric and the \tk{} equation, then follow Steps~1--6 of \sec{s2} to fix the gauge and tetrad parameters, and finally describe the resulting coordinates, which are the hyperboloidal coordinates of the Cauchy-fixing gauge.

\subsection{Kerr spacetime and the radial Teukolsky equation}
A rotating black hole of mass $M$ and specific angular momentum $a$ is described by the Kerr metric, which in \BL{} coordinates $x^\mu=(t,r,\theta, \phi)$ is
\begin{equation}
\begin{split}
\label{eq:Kerr_BL}
d s^2 =& -\left(1-\frac{2Mr}{\Sigma}\right) d t^2 - \frac{4Mar}{\Sigma}\sin^2\theta\, d t\, d \phi + \frac{\Sigma}{\Delta} d r^2 \\
&+ \Sigma\, d\theta^2   + \sin^2\theta\left( \Sigma_0 + \frac{2Ma^2r}{\Sigma}\sin^2\theta \right)d\phi^2 ,
\end{split}
\end{equation}
with
\begin{subequations}
\begin{align}
&\Delta(r) =  r^2 -2Mr + a^2 = (r-\rp)(r-\rm), \label{eq:Delta}  \\
\label{eq:Sigmas}
&\Sigma(r,\theta) = r^2 + a^2\cos^2\theta, \quad  \Sigma_0(r) = \Sigma(r,0) .
\end{align}
\end{subequations}
The roots of $\Delta$ are the radii of the event horizon, $\rp$, and of the Cauchy (inner) horizon, $\rm$,
\begin{equation}
\begin{split}
&\rp =  M \left(1 + \sqrt{1 - \dfrac{a^2}{M^2}}\right), \\
&\rm = M \left( 1 - \sqrt{1 - \dfrac{a^2}{M^2}}\right).
\end{split}
\end{equation}
Each horizon $r_\pm$ rotates with angular velocity
\begin{equation}
\label{horizonangularvelocity}
\Omega_{\rp} = \dfrac{a}{2M \rp}, \quad \Omega_{\rm } = \dfrac{a}{2M \rm},
\end{equation}
and has surface gravity
\begin{equation}
\label{horizonsurfacegravity}
\varkappa_{\rp} = \dfrac{1}{4M} - M \Omega_{\rp} ^2, \quad \varkappa_{\rm } = \dfrac{1}{4M} - M \Omega_{\rm } ^2.
\end{equation}
\par Perturbations of Kerr are governed by \tk{'s} master equation for a field ${}_s\Psi$ of spin weight $s$~\cite{Teukolsky:1973ha}.
For gravitational perturbations, $s=\pm2$, and ${}_s\Psi$ is built from the Weyl scalars $\Psi_0$ and $\Psi_4$ in the Kinnersley tetrad.
The master equation, the Kinnersley tetrad and the tortoise coordinates are collected in \apx{app:Kerr}.
Decomposing into modes, ${}_s\Psi=e^{-i\omega t+im\phi}\,R_s(r)\,S_s(\theta)$, the master equation separates into an angular equation for the spin-weighted spheroidal harmonics $S_s(\theta)$ (\apx{app:Kerr}) and the \textit{radial \tk{} equation},
\begin{equation}
\begin{split}
\label{eq:RadialTeuk_BL} 
 & \mcL_r^{\mathrm{BL}}R_s(r) \equiv \Delta^{-s} \dfrac{d}{d r} \left( \Delta^{s+1} \dfrac{d }{d r}  \right) R_s(r)\\
& \qquad + \left( 2i s \omega r -a^2\omega^2 \right)R_s(r)\\
& \qquad +\dfrac{1}{\Delta} \bigg(   (\omega\Sigma_0 )^2 - 4Mam\omega r + a^2m^2 \\
& \qquad\quad + 2i\spin\left[ am(r- M)-M\omega(r^2-a^2) \right] \bigg) R_s(r) \\
& \quad = A_\omega \, R_s(r) \; ,
\end{split}
\end{equation}
where $\mcL_r^{\mathrm{BL}}$ is the \BL{} radial operator, whose second-derivative term is $\Delta\,\partial_r^2$, and its eigenvalue, $A_\omega$, is the separation constant shared with the angular equation (\apx{app:Kerr}).
Since the angular equation is a standard (singular) Sturm--Liouville problem whose solutions are well known, we focus on the radial equation.
\subsection{Parameterized field regularization of the radial equation}
\bpar{\textbf{Counting:}} Whether a regularizing gauge and tetrad exist can be anticipated by counting (\apx{app:GeometricRegularity}).
The \qnm{} boundary conditions, at the event horizon and at infinity, impose conditions on the parameters of the gauge and tetrad transformations, while the Cauchy horizon, where no boundary condition is imposed, supplies further parameters.
For Kerr, conditions and parameters balance exactly, so a regularizing gauge and tetrad exist and are unique within the \pfr{} class.
Steps~1--6 below construct them explicitly, and aspects of the counting are highlighted throughout.

\bigskip
\bpar{\textbf{Step 1:}} \Eqn{eq:RadialTeuk_BL} is a \textit{confluent Heun equation}~\cite{ronveaux1995heun}, with regular singular points at $r=r_\pm$ and an irregular singular point for $r\rightarrow \infty$.
The horizon radii $r_\pm$ are the physical length scales of the system.
In the notation of \eqn{p2}, $N=3$ and $\mathcal{S}_3=\{r_0,r_+,r_-\}$, with $r_0=\infty$ irregular.
We label the two finite regular singular points, and the gauge and tetrad parameters attached to them, by $k\in\{+,-\}$ rather than $k\in\{1,2\}$.

\bigskip
\bpar{\textbf{Step 2:}} We introduce a new parameterized coordinate system
\begin{subequations}
\begin{align}
    \label{ptime15a}
    d\tilde{t} \; &= \; dt \, + \, h_t(r)\,dr \; ,
    \\
    \label{pazimuthal15b}
     d\tilde{\phi} \; &= \; d\phi \, + \, h_\phi(r)\,dr \;,
\end{align}
\end{subequations}
with height-function derivatives of the form of \eqn{p15b},
\begin{subequations}
    \begin{align}
        \label{ht0}
        h_t(r) \; &= \; \alpha^{(t)}_0 \, + \, \frac{\alpha^{(t)}_+}{r-r_+} \, + \, \frac{\alpha^{(t)}_-}{r-r_-} \; ,
        \\
        \label{hphi0}
        h_\phi(r) \; &= \; \alpha^{(\phi)}_0 \, + \, \frac{\alpha^{(\phi)}_+}{r-r_+} \, + \, \frac{\alpha^{(\phi)}_-}{r-r_-} \; .
    \end{align}
\end{subequations}
The six gauge parameters are the constant terms $\alpha^{(z)}_0$, present because $r_0=\infty$ is irregular, and the residues $\alpha^{(z)}_\pm=\mathrm{Res}_{r_\pm}(h_z)$ of \eqn{eq:residues}, for $z\in\{t,\phi\}$.
Setting all six to zero recovers the \BL{} coordinates.
\par The tetrad transformation of Step~2 is applied at the same stage.
It is the tilde transformation of \eqn{tilde}, with the boost function of \eqn{eq:lambda} for the two finite regular singular points,
\begin{align}
    \label{eq:lambda_kerr}
    \lambda(r) \; = \; (r-r_+)^{(1-\kappa_+)/2}\,(r-r_-)^{(1-\kappa_-)/2} \; ,
\end{align}
with one real tetrad parameter at each horizon, $\kappa_+$ and $\kappa_-$.
This is a boost.
It does not change the spin weight, and it multiplies the spin-$s$ field, of boost weight $c=s$, by $\lambda(r)^{s}$.
On the radial function, it acts through the tetrad factor, $\Gamma_\kappa$, of \eqn{F14} with $c=s$.
Together, the coordinate and tetrad transformations replace the \BL{} radial function, $R_s$, by a new radial function, $P_s(r)$, defined by
\begin{align}
    \label{kappa-step}
    R_s(r) \; = \; & (r-r_+)^{-s(1-\kappa_+)/2}\,(r-r_-)^{-s(1-\kappa_-)/2} \nonumber \\
    & \times\, e^{-i\omega H_t(r)+imH_\phi(r)}\,P_s(r) \; .
\end{align}
The powers of $(r-r_\pm)$, which form $\lambda(r)^{-s}$, carry the tetrad transformation, and the exponential carries the coordinate transformation, through the height functions $H_z$ of \eqn{eq:height_function_z} and the mode factor of \eqn{eq:mode_radial_factor}.
Since $P_s$ is the spin-$s$ field in the new coordinates and tetrad, it solves a radial equation of the same spin weight, $s$, at the same $(\omega,m)$ and with the same eigenvalue, $A_\omega$.
Setting the six gauge parameters to zero and $\kappa_+=\kappa_-=1$ recovers the \BL{} radial function in the Kinnersley tetrad, $P_s=R_s$.
In the counting of \apx{app:GeometricRegularity}, $\kappa_+$ and $\kappa_-$ are two real unknowns, in addition to the six gauge parameters.
\medskip
\bpar{\textbf{Step 3:}} \Eqn{kappa-step} has the form $R_s=\Gamma_{\mathrm{K}}\,P_s$, with the Kerr form of the gauge and tetrad factor, $\Gamma(r)$, of Step~3 of \sec{s2},
\begin{align}
    \label{GammaK}
    \Gamma_{\mathrm{K}}(r) \; = \; \lambda(r)^{-s}\,e^{-i\omega H_t(r)+imH_\phi(r)} \; .
\end{align}
The radial operator acting on $P_s$ is therefore related to the \BL{} operator by the similarity transformation
\begin{align}
    \label{LrSim}
    \mcL_r \; = \; \Gamma_{\mathrm{K}}(r)^{-1}\,\mcL_r^{\mathrm{BL}}\,\Gamma_{\mathrm{K}}(r) \; ,
\end{align}
which preserves the second-derivative term, $\Delta\,\partial_r^2=(r-r_-)(r-r_+)\,\partial_r^2$.
After the transformations of Step~2, the radial \tk{} equation therefore takes the form
\begin{align}
    \label{TkEqn2}
    \mcL{_r}P_s(r) =  &\bigg[ \bigg({\text{D}_0}+{\text{D}_1}r+\text{D}_2\,r^2+\frac{{\text{D}_3}}{r-{\rm}} +\frac{{\text{D}_4}}{r-{\rp}}\bigg)  \nonumber  \\
  &+({\text{D}_5}+{\text{D}_6} r+{\text{D}_7} r^2) \, \partial_r \nonumber \\
  &+\; (r-{\rm}) (r-{\rp}) \, \partial_r^2 \bigg] P_s(r) \nonumber \\
  = \; & A_\omega \, P_s(r) \; .
\end{align}
The coefficients $\text{D}_0,\dots,\text{D}_7$ depend on the gauge parameters $\alpha^{(z)}_0$ and $\alpha^{(z)}_\pm$, the tetrad parameters $\kappa_\pm$, the horizon radii and the mode numbers, but not on $A_\omega$, and are listed in \eqn{H7}.
Apart from the term $\text{D}_7\,r^2\,\partial_r$, with $\text{D}_7=-2i(\omega\alpha^{(t)}_0-m\alpha^{(\phi)}_0)$, which reflects the exponential behavior at the irregular singular point, \eqn{TkEqn2} has the same schematic form as the \BL{} radial equation.
\par We then introduce a M\"obius transformation to obtain a compact radial coordinate, $\xi$, which makes the singular points of interest (the event and Cauchy horizons, and $r\rightarrow\infty$) explicit in the radial equation,
\begin{align}
    \label{mobius}
    \xi \; = \dfrac{ r-r_+}{r-r_-} \;,
\end{align}
so that the radial equation \eqref{TkEqn2} has the form:
\begin{align}
\label{eq:radialMobiustransformed}
    \mcL_\xi\,P_s(\xi) \; &= \, A_\omega \, P_s(\xi) \; ,
\end{align}
where $\mcL_\xi$ is $\mcL_r$ written in $\xi$. 
Since the M\"obius map takes $\Delta\,\partial_r^2$ to $\xi(1-\xi)^2\partial_\xi^2$, the eigenvalue is unchanged. 
Note that the M\"obius transformation is optional.
We implement it simply to expose the singular structure.
\par As in Step~3 of \sec{s2}, we next introduce a similarity transformation for the radial function,
\begin{align}
    \label{scale-fac}
    \eta(\xi) \; = \; \xi^{\mathcal{K}_0} \, (1-\xi)^{\mathcal{K}_1} \; \, e^{\mathcal{K}_2/(1-\xi)} \; ,
\end{align}
with singular exponents $\mathcal{K}_0$, $\mathcal{K}_1$, and $\mathcal{K}_2$ determined by the physical boundary conditions (see \apx{App:2}).
While \eqn{LrSim} imposed the gauge and tetrad transformations, \eqn{scale-fac} imposes the physical boundary conditions.
\par The function $\eta(\xi)$ is the scaling function $e^{\beta_0 r}(r-r_+)^{\beta_+}(r-r_-)^{\beta_-}$ of \eqn{eq:similarity}, written in the compact coordinate.
Using $r-r_+=\xi\,(r-r_-)$ and $r-r_-=(r_+-r_-)/(1-\xi)$, the two sets of exponents are related, up to constant factors, by
\begin{align}
    \label{K-beta}
    \mathcal{K}_0 \; &= \; \beta_+ \; , \qquad
    \mathcal{K}_1 \; = \; -\left(\beta_++\beta_-\right) \; , \nonumber \\
    \mathcal{K}_2 \; &= \; (r_+-r_-)\,\beta_0 \; .
\end{align}
Thus $\mathcal{K}_0$ controls the behavior at the event horizon, while $\mathcal{K}_1$ and $\mathcal{K}_2$ control the power-law and exponential behavior at infinity.
Accordingly, the radial function is written as
\begin{align}
 P_s(\xi) \; = \; \eta(\xi) \, f_s(\xi) \; ,
\end{align}
which defines the new radial function $f$, the analytic part of the field in the sense of \cdefn{d1}.
The wave operator $\mcL_\xi$ then transforms as
\begin{align}
   \tilde{\mcL}_\xi \; &= \; \eta^{-1}(\xi)\,\mcL_\xi \, \eta(\xi) \; ,
\end{align}
and Eq.~\eqref{eq:radialMobiustransformed} becomes
\begin{align}
    \tilde{\mcL}_\xi \, f_s(\xi) \; &= \; A_\omega \, f_s(\xi) \; .
\end{align}
After the similarity transformation, the equation has regular singular points at $r_+$ ($\xi_+=0$) and $r_-$ ($\xi_-=\infty$), and an irregular singular point at $r\rightarrow\infty$ ($\xi_\infty=1$).

\bpar{\textbf{Step 4:}}
To determine the singular exponents $\mathcal{K}_0$, $\mathcal{K}_1$, and $\mathcal{K}_2$, we express the \qnm{} boundary conditions in terms of physical and coordinate parameters (\apx{App:2}).
We follow Refs.~\cite{leaver85,Cook:2014cta,London:2023aeo,London:2023idh}, which outline the construction of a Frobenius-type series solution $f_s(\xi)$, with $\mathcal{K}_j$ chosen so that the full solution $P_s(\xi)$ is compatible with the \qnm{} boundary conditions.
A key step is to determine $\mathcal{K}_j$ algebraically so that the potential of $\tilde{\mcL}_\xi$ is at most linear~\cite{ronveaux1995heun}.
This yields four possible solutions\footnote{There are not eight solutions to consider, because the regular singular point at $r=r_-$ ($\xi=\infty$) lies outside our domain of interest.}, corresponding to the $2\times2$ combinations of local behavior at the two boundaries: two choices of $\mathcal{K}_0$ (waves entering or leaving the event horizon), and two choices of the pair $(\mathcal{K}_1,\mathcal{K}_2)$ (waves leaving or entering from infinity), where $\mathcal{K}_1$ is fixed once $\mathcal{K}_2$ is chosen.
Only one of these possibilities is consistent with the \qnm{} boundary conditions.
The other three describe the time-reversed problem and the two total-transmission modes, and may be discarded~\cite{Teukolsky:1973ha,Cook:2014cta} (see \apx{App:2}).
The values of $\mathcal{K}_j$ consistent with the \qnm{} boundary conditions are
\begin{subequations}
    \label{Ks}
    \begin{align}
        \label{Ks-0}
        \mathcal{K}_0 \; &= \; i\omega\left(\alpha^{(t)}_+ - \frac{r_+\left(r_-+r_+\right)}{r_+-r_-}\right)
        \\ \nonumber
        &\;\;\, - im\left(\alpha^{(\phi)}_+ - \frac{\sqrt{r_-r_+}}{r_+-r_-}\right) -\frac{1}{2}\,s\left(1+\kappa_+\right) \; ,
        \\
        \label{Ks-1}
        \mathcal{K}_1 \; &= \; 1 - i\omega\left(\alpha^{(t)}_+ + \alpha^{(t)}_- + r_-+r_+\right)
        \\ \nonumber
        &\;\;\, + im\left(\alpha^{(\phi)}_+ + \alpha^{(\phi)}_-\right) +\frac{1}{2}\,s\left(2+\kappa_++\kappa_-\right) \; ,
        \\
        \label{Ks-2}
        \mathcal{K}_2 \; &= \; i\left(r_+-r_-\right)\left[\omega\left(\alpha^{(t)}_0+1\right) - m\,\alpha^{(\phi)}_0\right] \; .
    \end{align}
\end{subequations}
The tetrad parameters enter only through the $s$-dependent terms, which follow from \eqn{kappa-step}.
At $\mathcal{H}^+$ the \qnm{} solution behaves as $R_s\sim\Delta^{-s}$, and at infinity as $R_s\sim r^{-1-2s}$ (\apx{App:2}), while $\lambda^{s}$ behaves as $(r-r_+)^{s(1-\kappa_+)/2}$ near $r_+$ and as $r^{s(2-\kappa_+-\kappa_-)/2}$ as $r\rightarrow\infty$.
Their product gives the term $-\tfrac12 s(1+\kappa_+)$ of $\mathcal{K}_0$, which depends only on the tetrad parameter at the event horizon, and the term $\tfrac12 s(2+\kappa_++\kappa_-)$ of $\mathcal{K}_1$, which depends on both.
\par Since $f_s(\xi)$ is required to be regular at $\xi=0$ and, at the irregular point $\xi=1$, is understood in the sense of Leaver's series, which converges there only at the \qnm{} frequencies (\apx{App:2})\footnote{For the precise function space at the irregular point, see the Gevrey-class analysis of Refs.~\cite{Gajic:2019qdd,Gajic:2024xrn}.}, the net solution $P_s(\xi)=\eta(\xi)\,f_s(\xi)$ is finite on the closed exterior, $0\le\xi\le1$, if and only if $\eta(\xi)$ is.
This requires $\mathrm{Re}\,\mathcal{K}_0\ge0$ and $\mathrm{Re}\,\mathcal{K}_1\ge0$, together with $\mathrm{Re}\,\mathcal{K}_2\le0$, so that the exponential factor in \eqn{scale-fac} remains bounded as $\xi\rightarrow1$.
In \BL{} coordinates these conditions fail.
For \qnm{s}, $\mathrm{Im}\,\omega<0$, and the $\omega$-dependent terms of \eqn{Ks} give, \textit{e.g.}, $\mathrm{Re}\,\mathcal{K}_2=-(r_+-r_-)\,\mathrm{Im}\,\omega>0$ (\textit{cf.}~\ceqn{appG5}).
Since the signs of the real parts depend on the mode numbers, the only mode-independent way to meet these conditions is to remove the dependence of the $\mathcal{K}_j$ on $s$, $\omega$ and $m$ altogether, and then to check the remaining constants directly.
This is where the counting enters: each coefficient of $s$, $\omega$ or $m$ in \eqn{Ks} is one condition on the six gauge parameters, $\alpha^{(t)}_0$, $\alpha^{(t)}_\pm$, $\alpha^{(\phi)}_0$ and $\alpha^{(\phi)}_\pm$, and the two tetrad parameters, $\kappa_\pm$.
\bpar{\textbf{Step 5:}}
The algebraic constraints follow from \eqn{Ks}.
We require the coefficients of $s$, $\omega$ and $m$ to vanish, which gives the following equations for $\alpha^{(z)}_0$, $\alpha^{(z)}_\pm$ and $\kappa_\pm$:
\begin{subequations}
    \label{kerr-constraints}
    \begin{align}
        \kappa_++1&=0
        \\
        \kappa_++\kappa_-+2&=0
        \\
        \alpha^{(t)}_+ - \frac{r_+\left(r_-+r_+\right)}{r_+-r_-}&=0
        \\
        \alpha^{(\phi)}_+ - \frac{\sqrt{r_-r_+}}{r_+-r_-}&=0
        \\
        \alpha^{(t)}_+ + \alpha^{(t)}_- + r_-+r_+&=0
        \\
        \alpha^{(\phi)}_+ + \alpha^{(\phi)}_-&=0
        \\
        \alpha^{(t)}_0+1&=0
        \\
        \alpha^{(\phi)}_0&=0
    \end{align}
\end{subequations}

\par We now check, using \eqn{Ks}, that such regularizing values of $\alpha^{(z)}_0$, $\alpha^{(z)}_\pm$ and $\kappa_\pm$ exist. 
First, these parameters appear linearly in \eqn{Ks}, so the constraints form a linear system. 
Second, the coefficients of $s$, $\omega$ and $m$ in \eqns{Ks-0}{Ks-2} provide eight constraints, which are linearly independent.
Since the six gauge parameters and two tetrad parameters are eight unknowns, \eqn{Ks} yields a complete linear system for them. 
This balance of constraints against parameters is one instance of a general count, which \apx{app:GeometricRegularity} develops for other spacetimes.
\par Each row of \eqn{kerr-constraints} fixes one parameter.
The two rows from $s$ form the tetrad block.
The row from $\mathcal{K}_0$ fixes $\kappa_+$ at the event horizon, and the row from $\mathcal{K}_1$ fixes only the sum $\kappa_++\kappa_-$.
This sum is met by $\kappa_-$ at the Cauchy horizon.
The remaining rows form the two gauge blocks, one for $z=t$ and one for $z=\phi$.
The rows from $\mathcal{K}_0$ fix the residues $\alpha^{(t)}_+$ and $\alpha^{(\phi)}_+$ at the event horizon, and the rows from $\mathcal{K}_2$ fix the constant terms $\alpha^{(t)}_0$ and $\alpha^{(\phi)}_0$.
The rows from $\mathcal{K}_1$ fix only the sums $\alpha^{(t)}_++\alpha^{(t)}_-$ and $\alpha^{(\phi)}_++\alpha^{(\phi)}_-$.
These sums are met by the residues $\alpha^{(t)}_-$ and $\alpha^{(\phi)}_-$ at the Cauchy horizon, where no boundary condition is imposed.
Hence no parameter is left free.
\par The $s$-dependent terms in \eqnsa{Ks-0}{Ks-1} vanish for
\begin{align}
    \kappa_+\;=\;\kappa_-\;=\;-1 \; ,
\end{align}
so that $\lambda=\Delta$ in \eqn{eq:lambda_kerr}.
The two tetrad parameters, introduced independently in Step~2, therefore take a common value, $\kappa=-1$ (\apx{app:GeometricRegularity}).
With this value, the \pfr{} tetrad transformation coincides, up to a constant, with that of \tk{} and Press~\cite{TeuPre74_3}, which acts on the radial functions as a boost by $\Delta/2$ (\ceqn{kappa-step-reg}).
\bpar{\textbf{Step 6:}}
The remaining constraints, from the coefficients of $\omega$ and $m$, determine the gauge parameters, which are therefore independent of the mode numbers.
Their unique solution is
\begin{subequations}
    \label{reg_alphas}
    \begin{align}
        \alpha^{(t)}_0 \; &= \; -1 \; ,
        \\
        \alpha^{(t)}_+ \; &= \; \frac{r_+\left(r_-+r_+\right)}{r_+-r_-} \; ,
        \\
        \alpha^{(t)}_- \; &= \; -\frac{\left(2r_+-r_-\right)\left(r_-+r_+\right)}{r_+-r_-} \; ,
        \\
        \alpha^{(\phi)}_0 \; &= \; 0 \; ,
        \\
        \alpha^{(\phi)}_+ \; &= \; \frac{\sqrt{r_-r_+}}{r_+-r_-} \; ,
        \\
        \alpha^{(\phi)}_- \; &= \; -\frac{\sqrt{r_-r_+}}{r_+-r_-} \; .
    \end{align}
\end{subequations}
The corresponding values of $\mathcal{K}_j$ are
\begin{align}
    \mathcal{K}_0 \; = \; 0 \text{, }\quad\quad \mathcal{K}_1 \; = \; 1 \text{, }\quad\quad \mathcal{K}_2 \; = \; 0 \; .
\end{align}
All three exponents are now independent of the mode numbers, and $\eta(\xi)=1-\xi$ is finite on $0\le\xi\le1$.
The remaining factor, $\mathcal{K}_1=1$, describes the $1/r$ decay of the field at infinity, since $1-\xi\propto1/r$ as $r\rightarrow\infty$.
In the hyperboloidal approach, the same factor is supplied by the conformal factor (\apx{App:hyp}).
The corresponding height-function derivatives are given in \eqn{heights} below.
\par With \eqn{reg_alphas}, the radial operator $\tilde{\mcL}_\xi$ becomes
\begin{align}
    \nonumber
    \tilde{\mcL}_\xi  \; &= \; (\text{C}_0+\text{C}_1 [1-\xi] )
    \\ \nonumber
    & + \; \left(\text{C}_2+\text{C}_3 [1-\xi] +\text{C}_4 [1-\xi] ^2\right)\partial_{\xi} 
    \\ 
    & + \; \xi  (\xi -1)^2 \partial_{\xi}^2 \; ,
\end{align}
where the $\text{C}_i$ depend only on $M$, $a$, $s$, $\omega$ and $m$, and are given in \eqn{H8}.
The eigenvalue of $\tilde{\mcL}_\xi$ remains $A_\omega$ (\textit{cf.}~Ref.~\cite{London:2023aeo}).

\medskip
\par \textbf{Geometric description.} The regularization conditions fix the height-function derivatives $h_t(r)$ and $h_\phi(r)$ of \eqnsa{ht0}{hphi0}, and therefore the coordinate transformation
\begin{subequations}
    \label{dCoords}
    \begin{align}
        \label{dtau}
        d\tau \; &= \; dt \, + \, h_t(r)\,dr \; ,
        \\
        \label{dphi}
        d\varphi \; &= \; d\phi \, + \, h_\phi(r)\,dr \; ,
    \end{align}
\end{subequations}
where $(t,\phi)$ are the \BL{} coordinates of Step~2.
With \eqn{reg_alphas} inserted into \eqnsa{ht0}{hphi0}, the height-function derivatives become
\begin{subequations}
\label{heights}
\begin{align}        
    h_t(r) \; = \; &-1+\frac{r_+ \left(r_-+r_+\right)}{\left(r_+-r_-\right)\left(r-r_+\right)}
    \\ \nonumber
        &\quad\;\;\,- \; \frac{\left(2r_+-r_-\right) \left(r_-+r_+\right)}{\left(r_+-r_-\right)\left(r-r_-\right)} \; ,
    \\
    h_\phi(r) \; = \; &\frac{\sqrt{r_- r_+}}{r_+-r_-}\left(\frac{1}{r-r_+}-\frac{1}{r-r_-}\right)
    \\ \nonumber
        = \; &\frac{\sqrt{r_- r_+}}{\left(r-r_-\right) \left(r-r_+\right)} \; .
\end{align}
\end{subequations}
The surfaces of constant $\tau$ extend from the future event horizon $\mathcal{H}^+$ to future null infinity $\mathscr{I}^+$ (teal curves in \fig{F:kerr} and \fig{F:dagger}a).
These height-function derivatives are not new.
They are those of the Cauchy-fixing minimal gauge of Ref.~\cite{PanossoMacedo:2019npm}, so that the \pfr{} slices form the Cauchy-fixing hyperboloidal foliation (\apx{App:hyp} and \ctbl{T:summary}).
This is expected, since Leaver's ansatz is Cauchy-fixing, and serves as a consistency check.
The time orientation matters here.
Applying the same height-function derivatives to the time-reversed coordinates $(-t,-\phi)$ would give slices from $\mathcal{H}^-$ to $\mathscr{I}^-$ instead (\apx{app:Dagger}).

\medskip
\par \textbf{Tetrad description.} The regularization conditions fix both tetrad parameters of \eqn{eq:lambda_kerr} to the common value $\kappa=-1$, so that $\lambda=\Delta$.
The \pfr{} tetrad is therefore the Kinnersley tetrad boosted by $\Delta=(r-r_+)(r-r_-)$, $\tilde{\bm{\ell}}=\Delta\,\bm{\ell}$, $\tilde{\bm{n}}=\Delta^{-1}\bm{n}$ and $\tilde{\bm{m}}=\bm{m}$ (\ceqn{A8}), and \eqn{kappa-step} becomes
\begin{align}
    \label{kappa-step-reg}
    P_s(r) \; = \; e^{i\omega H_t(r)-imH_\phi(r)}\,\Delta(r)^{s}\,R_s(r) \; .
\end{align}
This single boost is the transformation of \tk{} and Press~\cite{TeuPre74_3}.
Their tetrad, which is regular on $\mathcal{H}^+$, is the Kinnersley tetrad boosted by $\Delta/(2\Sigma)$ and rotated in the $\bm{m}$--$\bm{m}^*$ plane, followed by the exchange $\bm{\ell}\leftrightarrow\bm{n}$, $\bm{m}\leftrightarrow\bm{m}^*$ (\apx{app:Dagger}).
The factor $\Sigma$ and the rotation are absorbed by the master functions, so that on the radial functions the transformation acts as a boost by $\Delta/2$, \textit{i.e.}, as \eqn{eq:lambda_kerr} with $\kappa_+=\kappa_-=-1$, up to a constant.
The exchange of $\bm{\ell}$ and $\bm{n}$ reverses the spin and boost weights, so that in their tetrad the same function carries the opposite spin weight.
Indeed, Eq.~(2.5) of Ref.~\cite{TeuPre74_3}, with $s\rightarrow-s$, gives the field of spin weight $-s$ in their tetrad as $\adj{\psi}_{-s}=(\Delta/2)^{s}\psi_s$ (\ceqn{C4}), so that, apart from the gauge factor, $P_s$ is $2^{s}$ times its radial function.
The factor $2^{s}$ is a constant normalization.
By the \tk{}--Press identity, $\Delta^{s}R_s(\omega,m)$ also solves the radial \tk{} equation of spin weight $-s$ at $(-\omega,-m)$ (\apx{App:hyp}).
\tk{} and Press use a single boost factor, whereas \pfr{} introduces one tetrad parameter per finite regular singular point and obtains their common value from the regularization conditions.
For Kerr, the two coincide.
For spin-$s$ fields with a cosmological horizon or an anti-de~Sitter boundary, a single tetrad parameter is not sufficient (\apx{app:GeometricRegularity}).
\par The \pfr{} tetrad is a tetrad of the physical metric, whereas the hyperboloidal tetrad of Ref.~\cite{Minucci:2024qrn} is a tetrad of the conformally rescaled metric.
Under the conformal map that places the conformal factor entirely on $\bm{n}$, \eqn{A10}, the \pfr{} tetrad is that hyperboloidal tetrad written for the physical metric.
Both routes yield the same regular radial function, up to a constant, and a detailed comparison is provided in \apx{App:hyp}.

\section{Application to other spacetimes}
\label{s4}
\par The construction of \sec{s3} relied on only three ingredients:
($i$) the singular structure of the radial equation, namely two regular singular points at the roots of $\Delta(r)$ and an irregular singular point at $r\rightarrow\infty$,
($ii$) the \qnm{} boundary conditions at the future event horizon and at infinity, and
($iii$) the fact that the resulting singular exponents are affine in the mode numbers $(s,\omega,m)$~(\textit{cf.}~\ceqn{D3}).
Any problem that shares these features inherits the result of \sec{s3} with minimal modification.
Here we briefly review several such cases, and one case where ($iii$) may fail (Secs.~\ref{s4a} and \ref{s4b}).
We then summarize a survey of twelve black hole spacetimes, which, with Kerr--Newman, brings the total treated in this paper to thirteen.
Most of them do \emph{not} share ingredient ($i$), and the survey illustrates both strong and weak geometric regularity (\sec{s4c}).
\subsection{Kerr--Newman in the Dudley--Finley approximation, and Reissner--Nordstr\"om}
\label{s4a}
\par The Kerr--Newman spacetime, of electric charge $Q$, has the line element of \eqn{eq:Kerr_BL}, with $2Mr\rightarrow 2Mr-Q^2$ and
\begin{align}
    \label{eq:Delta_KN}
    \Delta(r) \; = \; r^2-2Mr+a^2+Q^2 \; = \; (r-r_+)(r-r_-) \; ,
\end{align}
so that $r_\pm = M\pm\sqrt{M^2-a^2-Q^2}$, and now $r_+r_-=a^2+Q^2$ rather than $a^2$.
The horizon angular velocity and surface gravity are
\begin{align}
    \label{eq:KN_horizon}
    \Omega_{r_+} \; = \; \frac{a}{r_+^2+a^2} \; , \qquad
    \varkappa_{r_+} \; = \; \frac{r_+-r_-}{2\left(r_+^2+a^2\right)} \; .
\end{align}
\par For $Q\neq0$, gravitational and electromagnetic perturbations couple~\cite{Chandrasekhar:1983mt}.
Separated equations for these coupled perturbations have only recently been obtained~\cite{KNsep:2609.33661,KNsep:2610.07142,Motohashi:2610.10529}.
They involve combinations of Weyl scalars of different spin weight (see the end of this subsection).
A widely used approximation, due to Dudley and Finley~\cite{DudleyFinley:1979}, neglects this coupling and retains a single \tk{}-type equation (see also Ref.~\cite{BertiKokkotas:2005KN}).
Its radial part is
\begin{align}
    \label{eq:DF_radial}
    & \Delta^{-s}\frac{d}{dr}\!\left(\Delta^{s+1}\frac{dR}{dr}\right)
    + \frac{K^2-2is(r-M)K}{\Delta}\,R \nonumber \\
    & \quad + \left(4is\omega r - a^2\omega^2 + 2am\omega\right)R \; = \; A_\omega \, R \; ,
\end{align}
with $K=(r^2+a^2)\omega-am$, $A_\omega$ the separation constant, and $\Delta$ given by \eqn{eq:Delta_KN}.
For $Q=0$, \eqn{eq:DF_radial} reduces to \eqn{eq:RadialTeuk_BL}.
\par \Eqn{eq:DF_radial} has exactly the singular structure of the Kerr problem: regular singular points at $r_\pm$ and an irregular singular point at infinity.
Steps~1--6 of \sec{s3} therefore proceed unchanged.
The only difference is that the simplifications in \eqn{reg_alphas} that used $a=\sqrt{r_+r_-}$ no longer apply.
Each term of the regularizing height-function derivatives is best understood through what it must cancel.
The constant term of $h_t$ removes the exponential behavior $e^{i\omega r}$ at infinity.
Its residue at $r_+$ equals $1/(2\varkappa_{r_+})$, which converts the \BL{} time to an ingoing time at $\mathcal{H}^+$.
Its residue at $r_-$ is then fixed so that the sum of residues equals $-2M$, which removes the power law $r^{2iM\omega}$ at infinity.
Analogous reasoning for $h_\phi$ gives a residue $\Omega_{r_+}/(2\varkappa_{r_+})$ at $r_+$ and a vanishing sum of residues, so that no logarithm in $\phi$ survives at infinity.
Together, these give
\begin{subequations}
\label{eq:heights_KN}
\begin{align}
    h_t(r) \; &= \; -1 \, + \, \frac{2M(2r_+-r)-Q^2}{\Delta} \; ,
    \\
    h_\phi(r) \; &= \; \frac{a}{\Delta} \; ,
\end{align}
\end{subequations}
with $\kappa=-1$ and $(\mathcal{K}_0,\mathcal{K}_1,\mathcal{K}_2)=(0,1,0)$.
For $Q=0$, \eqn{eq:heights_KN} reproduces \eqn{A4}, and hence \eqn{heights}.
These height-function derivatives give a new slicing for Kerr--Newman, though not its first regularizing gauge (\ctbl{T:summary}).
In the present convention, the hyperboloidal gauges adopted for Kerr--Newman in Refs.~\cite{Arcos:2026eis,Destounis:2026qne} belong to the radial-fixing minimal type, with $h_t=(r^2+a^2)/\Delta-2-4M/r$.
Their difference from \eqn{eq:heights_KN} is $d[4M\ln(1-r_-/r)]/dr$, which places their logarithmic term at $r=0$ instead of $r_-$ (\sec{s4c}).
The tetrad transformation is again the tilde transformation, with $\kappa_\pm=-1$, so that $\lambda(r)=\Delta(r)$, now given by \eqn{eq:Delta_KN}.
\par The Reissner--Nordstr\"om case follows by setting $a=0$.
Then $h_\phi=0$, the azimuthal number drops out of the radial equation, and only the time coordinate is transformed ($n_\gamma=1$ in the notation of \apx{app:GeometricRegularity}).
The height-function derivative is
\begin{align}
    \label{eq:H_RN}
    h_t(r) \; = \; -1 \, + \, \frac{2M(2r_+-r)-Q^2}{\Delta} \; .
\end{align}
This height-function derivative is identical to that of the Cauchy-horizon-fixing minimal gauge in Ref.~\cite{PanossoMacedo:2018hab} (Eq.~(139) of that reference, with their parameter $c=0$; \ctbl{T:summary}).
For $Q=0$, it reduces to the Schwarzschild result,
\begin{align}
    \label{eq:H_Schw}
    h_t(r) \; = \; -1 \, + \, \frac{2M}{r-2M} \, - \, \frac{4M}{r} \; ,
\end{align}
with M\"obius coordinate $\xi=1-2M/r$.
Here $r_-=0$, so $r=0$ is a regular singular point of the radial equation, and it carries the residue $-4M$ that compensates the power law at infinity (\ctbl{T:survey-gauge}).
The radial- and Cauchy-fixing compactifications of \sec{s4c}, $r=r_+/\sigma$ and $r=r_-+(r_+-r_-)/\sigma$, then coincide, so for Schwarzschild the radial-fixing gauge belongs to the \pfr{} family.
It lies outside the family only when $r_-\neq0$, as for Kerr, Kerr--Newman and Reissner--Nordstr\"om with $Q\neq0$, where $r=0$ is not a singular point of the radial equation.
\par Beyond the Dudley--Finley approximation, coupled gravito-electromagnetic perturbations of Reissner--Nordstr\"om can be decoupled into Regge--Wheeler- and Zerilli-type master equations~\cite{Chandrasekhar:1983mt}.
These equations have additional regular singular points away from the black hole exterior: $r=0$ and, in the polar sector, points whose locations depend on the mode numbers.
No boundary condition is imposed at any of these points.
The mode-dependent points are apparent singularities.
Their exponents are integers independent of the mode numbers, and no logarithms appear, as we have checked for the Zerilli equation of Schwarzschild.
They require no gauge parameter, and attaching one would make the gauge depend on $\ell$, which \sec{s2} excludes.
Within the \pfr{} class, apparent singular points therefore carry no parameters and are not counted in $n_r^{(F)}$, the number of finite regular singular points (\apx{app:GeometricRegularity}).
The point $r=0$, in contrast, is a genuine regular singular point.
In the language of \apx{app:GeometricRegularity}, it increases $n_r^{(F)}$ without increasing $n_b^{(F)}$, so that $n^{\mathrm{(free)}}_{\gamma}>0$~(\ceqn{D6}).
The regularity conditions at $r_+$ and at infinity can still be met, but the gauge parameters at $r_-$ and $r=0$ are then fixed only in combination, and one of them is left undetermined.
Such fields are therefore weakly geometrically regular~(\cdefn{d3}), with a residual gauge freedom.
We fix it with the \textit{zero-residue choice}, in which the height-function derivatives retain only those residues demanded by the boundary conditions.
Every parameter attached to a point outside the exterior vanishes, unless a compensating residue is needed to correct the power law at infinity, as happens here at $r_-$ (\apx{app:Survey}).
This recovers \eqn{eq:heights_KN} with $a=0$ (see also Ref.~\cite{PanossoMacedo:2018hab}).
\par The separated equations for the coupled gravito-electromagnetic perturbations of Kerr--Newman~\cite{KNsep:2609.33661,KNsep:2610.07142,Motohashi:2610.10529} involve combinations of Weyl scalars of different spin weight, pairing $\Psi_4$ with $\Psi_3$ and $\Psi_0$ with $\Psi_1$, so that the action of the tetrad boosts of \sec{s2} on the corresponding master functions, and the relation of these equations to \eqn{eq:DF_radial}, are not immediate.
We therefore do not apply \pfr{} to them here.
Their relation to the Dudley--Finley equation, and hence to \pfr{}, will be discussed elsewhere.
Since the asymptotic behavior of perturbations at $\mathcal{H}^+$ and $\mathscr{I}^+$ is still set by $\Delta$, $\Omega_{r_+}$ and $\varkappa_{r_+}$, we expect \eqn{eq:heights_KN} to remain a natural candidate gauge for that problem.
This problem is connected to rigorous analyses of coupled electromagnetic-gravitational perturbations of Kerr--Newman~\cite{Giorgi:2020ujd,Giorgi:2023fqi} and of the nonlinear stability of its de~Sitter counterpart, Kerr--Newman--de~Sitter~\cite{Hintz:KN}, as well as to numerical computations of the coupled Kerr--Newman spectrum~\cite{DiasGodazgarSantos2015}.
We leave a systematic treatment to future work.
\subsection{Weakly coupled higher-derivative gravity}
\label{s4b}
\par We now consider rotating black holes in higher-derivative extensions of GR, treated as an effective field theory at weak coupling.
There, decoupled \tk{}-type equations have been derived at leading order in the coupling~\cite{Cano:UniversalTeukolsky,Cano:HDGQNMs}.
Assuming a separated radial equation is available, we write its \BL{} radial operator as $\mcT_r^\mathrm{BL}+V^{(1)}$.
Here, $\mcT_r^\mathrm{BL}$ is the GR operator and $V^{(1)}$ holds the higher-derivative corrections.
A natural question is whether the height-function derivatives may be chosen to simplify, or even nullify, $V^{(1)}$.
\par Let $h_t$ and $h_\phi$ in \eqnsa{ptime15a}{pazimuthal15b} be general functions of $r$, and define
\begin{align}
    \label{eq:hmw}
    h(r) \; = \; m\,h_\phi(r) \, - \, \omega\,h_t(r) \; .
\end{align}
A mode $e^{-i\omega\tilde t+im\tilde\phi}P(r)$ in the new coordinates corresponds to $R_s(r)=\Gamma(r)\,P(r)$ in \BL{} coordinates, with the gauge factor $\Gamma(r)=e^{i\int^r h}$.
The radial operator acting on $P$ is therefore
\begin{align}
    \label{GenTr}
    \mcT_r \; &= \; \mcT_r^\mathrm{BL} \, + \, i\,\mcT_r^h \, - \, \Delta\,h^2 \, + \, V^{(1)} \; ,
    \\
    \mcT_r^h \; &= \; \Delta^{-s}\,\partial_r\!\left[\Delta^{s+1}\,h\right] \, + \, 2\,\Delta\,h\,\partial_r \; .
\end{align}
Because $\mcT_r^h$ contains a first-derivative term, $\mcT_r$ is not simply $\mcT_r^\mathrm{BL}$ with a modified potential.
That form is restored by the scaling transformation $P(r)=\Gamma(r)^{-1}\,\hat P(r)$, \textit{i.e.},
\begin{align}
    \label{etaScale}
    \mcT_r' \; = \; \Gamma\,\mcT_r\,\Gamma^{-1} \; ,
\end{align}
where requiring that the first-derivative term of $\mcT_r'$ match the \BL{} case gives
\begin{align}
    \label{etaSol}
    \partial_r\log\Gamma \; = \; i\,h
    \quad\Longrightarrow\quad
    \Gamma(r) \; = \; e^{i\int^r h(r')\,dr'} \; .
\end{align}
Since $\Gamma^{-1}$ exactly undoes the gauge factor relating $R_s$ and $P$, the $-\Delta h^2$ term in \eqn{GenTr} cancels against the terms generated by \eqn{etaScale}, leaving
\begin{align}
    \label{TpFin}
    \mcT_r' \; = \; \mcT_r^\mathrm{BL} \, + \, V^{(1)} \; .
\end{align}
\par \Eqn{TpFin} is a special case of the equivalence between gauge and similarity transformations discussed in \apx{app:Geometry}.
Similarity transformations leave the normal-form invariant of a second-order ordinary differential equation unchanged.
For \eqn{p1}, that invariant is $q-\tfrac{1}{2}p'-\tfrac{1}{4}p^2$.
It follows that no choice of $h_t$ and $h_\phi$ can absorb $V^{(1)}$, whether or not the height-function derivatives depend on the higher-derivative couplings.
Coordinate and tetrad choices of the \pfr{} type can only adapt to the asymptotic behavior that $V^{(1)}$ induces.
\par The relevant question for \pfr{} is therefore how $V^{(1)}$ modifies the singular structure and the singular exponents.
We distinguish two scenarios.
\begin{itemize}
    \item[($a$)] The corrections shift the length scales, \textit{i.e.}, the horizon radii, $\varkappa_{r_+}$ and $\Omega_{r_+}$, while the exponents remain affine in $(s,\omega,m)$.
    \pfr{} then applies verbatim with the corrected length scales.
    The height-function derivatives depend on the couplings through these quantities but remain independent of the mode numbers, and the field remains strongly geometrically regular.
    In this scenario, the corrected length scales should be used non-perturbatively in $\eta(r)$.
    Expanding, \textit{e.g.}, $(r-r_+)^{-i(\omega-m\Omega_{r_+})/(2\varkappa_{r_+})}$ about its GR value generates logarithms in $r-r_+$ at each order in the coupling, which would spoil regularity.
    \item[($b$)] The corrections introduce exponents that are not affine in the mode numbers, or new singular points at which boundary conditions are required.
    Then \eqn{D3} no longer holds, and the counting of \apx{app:GeometricRegularity} does not guarantee a mode-independent regularizing gauge.
    The field may at best be weakly geometrically regular.
    Otherwise, regularization requires height-function derivatives that depend on the mode numbers, which can no longer be interpreted as a single spacetime coordinate system.
\end{itemize}
Which scenario applies depends on whether the higher-derivative theory modifies the \qnm{} boundary conditions themselves (see, \textit{e.g.}, Ref.~\cite{Cano:HDGQNMs}).
\par Scenario~($a$) highlights a feature of the Reissner--Nordstr\"om, Kerr and Kerr--Newman cases.
There, every length scale in the \BL{} potential couples to $\omega$ and $m$ in such a way that the singular exponents are affine in the mode numbers.
This is what allows $h_t$ and $h_\phi$ to be independent of the mode numbers.
\subsection{A survey of black hole spacetimes}
\label{s4c}
\par To test the criterion of \apx{app:GeometricRegularity} beyond Kerr, we have applied Steps~1--6 of \pfr{} to twelve stationary black hole spacetimes.
These are Kerr, Kerr--Taub--NUT, Kerr--Sen, Reissner--Nordstr\"om, Kerr--de~Sitter, Schwarzschild--de~Sitter, Reissner--Nordstr\"om--de~Sitter, Kerr--anti-de~Sitter, Schwarzschild--anti-de~Sitter, the three-dimensional BTZ black hole, and the five-dimensional Myers--Perry and Schwarzschild--Tangherlini black holes.
For the four-dimensional cases other than Kerr--Sen, we use \tk{}-type equations of spin weight $s$, with $s$ kept symbolic (for the charged cases in the Dudley--Finley approximation of \sec{s4a}).
For Kerr--Sen, BTZ, Myers--Perry and Tangherlini, we use the scalar wave equation.
In each case, we constructed the regularizing gauge and tetrad explicitly and checked them on the transformed radial equation and, where a master equation exists, on the full partial differential equation.
Whether the slices are spacelike was tested independently (\ctbl{T:summary}).
Since Reissner--Nordstr\"om, Kerr--Newman and Kerr--Sen are not vacuum solutions, the equations above govern test fields on these backgrounds rather than their coupled gravito-electromagnetic perturbations.
For Kerr--Sen, we work in the Einstein frame~\cite{Sen:1992ua,Bernard:2016wqo}.
The singular structure of each radial equation, the counting of \apx{app:GeometricRegularity}, the resulting height-function derivatives and tetrad parameters, and Carter--Penrose diagrams of the regularizing slices are collected in \apx{app:Survey}.
In every case, the counting of \eqnsa{D6}{D9} agrees with the rank of the explicit system of constraints.
\par Four spacetimes are strongly geometrically regular: Kerr, Kerr--Taub--NUT, Kerr--Sen and Reissner--Nordstr\"om.
They share the singular structure of Kerr, with two regular singular points at the horizon radii and an irregular singular point at infinity, and the regularizing gauge takes the same form in each.
The constant term of $h_t$ is $-1$, its residue at the event horizon is $1/(2\varkappa_{r_+})$, and its residues sum to $-2M$, with the residue at $r_-$ compensating the power law at infinity.
For spin-weighted fields, the tetrad parameters are $\kappa_+=\kappa_-=-1$, so that $\lambda=\Delta$, as in \sec{s3}.
For these spacetimes, the M\"obius map $\xi=(r-r_+)/(r-r_-)$ sends the exterior $r\in[r_+,\infty)$ to the compact interval $\xi\in[0,1]$, with the inner horizon at $\xi\rightarrow\infty$ and any singular points at $r<r_-$ at $\xi>1$, outside the domain.
For Kerr, it is the compactified coordinate of the Cauchy-fixing hyperboloidal gauge, $\xi=1-\sigma$ (\ceqn{A6}), and for Reissner--Nordstr\"om it corresponds in the same way to the Cauchy-horizon-fixing gauge of Ref.~\cite{PanossoMacedo:2018hab}.
For Kerr--Taub--NUT and Kerr--Sen, it is the same map with their own $r_\pm$.
Its interpretation as a hyperboloidal compactification rests on the slices of \eqn{eq:H-flat} being spacelike and reaching the outer boundary (\ctbl{T:summary}), which for Kerr--Taub--NUT, whose asymptotic region is non-standard, holds only away from the Misner strings.
\par The remaining eight spacetimes are weakly geometrically regular (\cdefn{d3}).
Their radial equations have additional regular singular points at which no boundary condition is imposed: the inner horizon and the negative root of the horizon function in de~Sitter (\ctbl{T:survey-sing}), the complex roots of the horizon function in anti-de~Sitter, $r=0$, and the mirror roots $r=-r_\pm$ in three and five dimensions.
In de~Sitter and anti-de~Sitter, infinity is moreover a regular singular point.
In de~Sitter, the boundary condition at infinity is replaced by one at the cosmological horizon, $r_c$, and the constant terms $\alpha^{(z)}_0$ of the height-function derivatives are absent.
The gauge parameters of the points without boundary conditions are left free, as are, for spin-weighted fields, the corresponding tetrad parameters.
The numbers of free parameters, from $1$ for Tangherlini to $9$ for Myers--Perry, are listed in \ctbl{T:survey-count}.
The tetrad block also shows why per-point tetrad parameters are needed.
With a single parameter, the conditions of \eqn{D7} cannot be met for spin-weighted fields in de~Sitter, where the exponent at $r_c$ carries no $s$, or in anti-de~Sitter, where the coefficient of $s$ in the exponent at infinity is $e_0=-2$ while the horizon function has four factors (\apx{app:GeometricRegularity}).
\par In all twelve cases, the residues of the regularizing height-function derivatives at the event horizon are those of Kerr: $1/(2\varkappa_{r_+})$ for $h_t$, and $\Omega_{r_+}/(2\varkappa_{r_+})$ for each azimuthal height-function derivative.
They convert the \BL{} time to an advanced time at $\mathcal{H}^+$.
At a cosmological horizon, the residue is $1/(2\varkappa_{r_c})$, with $\varkappa_{r_c}>0$ the magnitude of its surface gravity, which converts the \BL{} time to a retarded time there.
In this sense, the structure found in \sec{s3} is generic.
The boundary conditions fix the residues at the boundary points, and only the treatment of the remaining singular points differs among spacetimes.
\par
\begin{figure*}[t]
    \centering
    \includegraphics[width=0.92\textwidth]{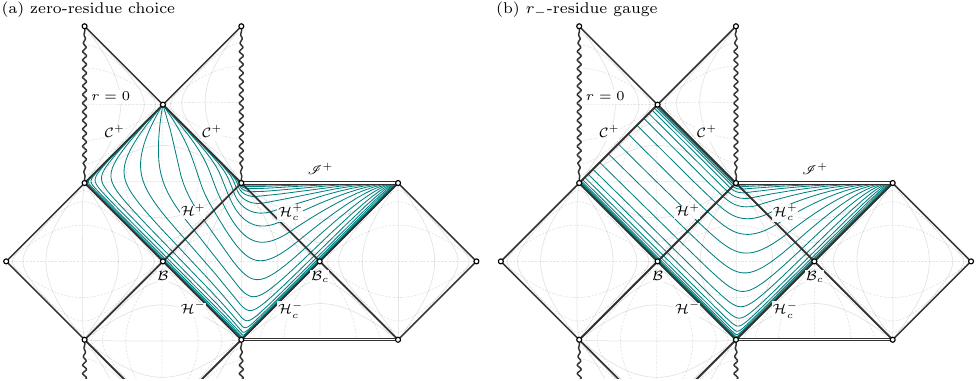}
    \caption{Carter--Penrose diagrams of Kerr--de~Sitter ($a/M=0.995$, $\Lambda M^2=0.03$; symmetry-axis $(t,r)$ quotient), for two regularizing gauges.
    Teal curves are surfaces of constant time, $\tilde t=t+\int h_t\,dr=$ const [\eqn{ptime15a}]; they form a hyperboloidal foliation only in (b).
    The notation is that of \fig{F:kerr}; in addition, $\mathcal{H}_c^{\pm}$ are the future and past cosmological horizons, $\mathcal{B}_c$ is their bifurcation surface, and $\mathscr{I}^+$ (double line) is the spacelike future infinity of de~Sitter.
    (a) The zero-residue choice, with vanishing residues at $r_-$ and at the negative root of the horizon function; the slices are timelike for $1.216<r/M<2.842$.
    (b) The $r_-$-residue gauge, in which those residues equal the residues of the tortoise coordinate; the slices are spacelike throughout the exterior.
    Both gauges give the same regularized exponents at the event and cosmological horizons, which illustrates the residual freedom of a weakly geometrically regular field.}
    \label{F:kds}
\end{figure*}

 In weakly regular cases, the free parameters must be fixed by a choice that the boundary conditions do not make.
Different choices give the same regularized exponents at the boundary points, and regularized radial equations related by a similarity transformation that is regular on the exterior, but they can give different slices.
\Fig{F:kds} illustrates this for Kerr--de~Sitter.
The zero-residue choice sets the free residues at $r_-$ and at the negative root, $r_n$, of $\Delta_r$ to zero (\fig{F:kds}a).
The slices then reach $\mathcal{H}^+$ and the future cosmological horizon, as required, but are timelike in part of the exterior.
For $a/M=0.995$ and $\Lambda M^2=0.03$, this region extends from $r_+$ to $r/M=2.842$ on the symmetry axis and to $r/M=2.875$ at the equator.
The $r_-$-residue gauge instead sets the residues at $r_-$ and at the negative root equal to those of the tortoise coordinate $r_*$, with $dr_*/dr=\Xi\,(r^2+a^2)/\Delta_r$, $\Xi=1+\Lambda a^2/3$ (\apx{app:Survey-heights}) and $\Delta_r$ the horizon function of \ctbl{T:survey-sing}.
It gives $\tilde t=t+r_*-2\,\mathrm{Res}_{r_c}(dr_*/dr)\ln|r-r_c|$, which is an advanced time near $r_+$ and a retarded time near $r_c$, and slices that are spacelike throughout the exterior.
Both gauges are regularizing in the sense of \cdefn{d1}.
Weak geometric regularity therefore guarantees regular \qnm{} functions, but not, by itself, a hyperboloidal foliation.
\par Requirements beyond regularity can be added to select members of the family.
A slice is spacelike where $d\tilde t=dt+h_t\,dr$ is timelike, \textit{i.e.}, where $|w_\theta|<1$ for $\Delta_r>0$ and $|w_\theta|>1$ for $\Delta_r<0$, with $w_\theta=h_t\Delta_r/(\Xi\sqrt{\mathcal{P}})$ and $\mathcal{P}=(r^2+a^2)^2-a^2\Delta_r\sin^2\theta/(1+\tfrac{\Lambda}{3}a^2\cos^2\theta)$.
On the axis, $w_\theta=h_t/(dr_*/dr)$, and the condition is most restrictive at the equator.
Inside the black hole, the ratio $\varsigma=\mathrm{Res}_{r_-}(h_t)/\mathrm{Res}_{r_-}(dr_*/dr)$ determines where the slices terminate.
\par If $\varsigma>1$, all of them reach the corner $L$ of the region between the horizons, which is the future timelike infinity of the other exterior, and none crosses the Cauchy horizon.
This is the case for the Kerr gauge, with $\varsigma=2r_+/r_--1$.
With $\varsigma=0$, the zero-residue choice instead has slices that terminate at the inner bifurcation sphere (\apx{app:Survey}).
Since $w_\theta\rightarrow\varsigma$ at $r_-$, $\varsigma>1$ also keeps the slices spacelike next to the Cauchy horizon.
\par Because, at each $(r,\theta)$, the spacelike condition depends linearly on the two free residues, the residues for which the slices end at $L$ and are spacelike both in the exterior and between the horizons fill a convex region.
For $1<\varsigma<\varsigma_{\max}$, the allowed residue at $r_n$ occupies a single window.
The bound $\varsigma_{\max}$ equals $6.1$ at $a/M=0.995$, $\Lambda M^2=0.03$, and is at least $1.48$ everywhere in the $(a,\Lambda)$ plane.
\par Choosing Kerr's value of $\varsigma$ (computed from the Kerr--de~Sitter horizon radii) and setting the residue at $r_n$ equal to that of $dr_*/dr$ yields the closed-form \textit{corner-$L$ gauge} of \eqn{eq:H-KdS-L}, introduced in the companion Letter~\cite{London:2026nmz}.
\par If the slices are instead required to remain spacelike past the Cauchy horizon, all the way to the ring singularity, then $\varsigma=1$ and $h_t(0)=0$, and both residues are fixed (the \textit{ring gauge}, \apx{app:Survey}).
However, this condition is imposed where exterior data no longer determine the solution~\cite{Dafermos:2017dbw,Cardoso:2017soq}.
We leave open whether such a requirement removes the residual freedom completely, for Kerr--de~Sitter or for the other weakly regular cases.
\par A related, but distinct, freedom is present in the hyperboloidal framework.
In the minimal gauge, introduced for Schwarzschild and Reissner--Nordstr\"om in Refs.~\cite{Ansorg:2016ztf,PanossoMacedo:2018hab} and for Kerr in Ref.~\cite{PanossoMacedo:2019npm}, the height functions are fixed by the behavior at the horizon and at infinity, and two compactifications are distinguished~\cite{PanossoMacedo:2019npm}: \textit{radial fixing}, $r=r_+/\sigma$, which places the Cauchy horizon at a finite, spin-dependent value of $\sigma$, and \textit{Cauchy fixing}, $r=r_-+(r_+-r_-)/\sigma$, which places it at $\sigma\rightarrow\infty$ and reproduces Leaver's ansatz (see also Ref.~\cite{Minucci:2024qrn}).
In both, the height function takes the same form in $\sigma$~\cite{PanossoMacedo:2019npm}.
Since $\sigma$ is a different function of $r$ in each case, the two time functions differ.
For Kerr, Eqs.~(28) and (60)--(62) of Ref.~\cite{PanossoMacedo:2019npm} give $\tilde t_{\mathrm{radial}}-\tilde t_{\mathrm{Cauchy}}=4M\ln(1-r_-/r)$, up to a constant.
The logarithmic term of the time function lies at $r=0$ for radial fixing and at $r=r_-$ for Cauchy fixing.
This difference is smooth and bounded on the exterior and vanishes at infinity, so both slicings are hyperboloidal and give the same exponents at $\mathcal{H}^+$ and $\mathscr{I}^+$, but their slices differ.
The M\"obius map of \sec{s3} is the Cauchy-fixing compactification, $\xi=1-\sigma$, while radial fixing would correspond to $\xi=1-r_+/r$.
Radial fixing lies outside the \pfr{} family, because, for $r_-\neq0$, $r=0$ is not a singular point of the radial \tk{} equation and therefore carries no gauge parameter.
Instead, \pfr{} selects the Cauchy-fixing slices.
The residual freedom of weakly regular fields, in contrast, is attached to singular points of the radial equation and lies within the \pfr{} family, but it is not fixed by the boundary conditions.
\begin{figure*}[t]
    \centering
    \includegraphics[width=0.85\textwidth]{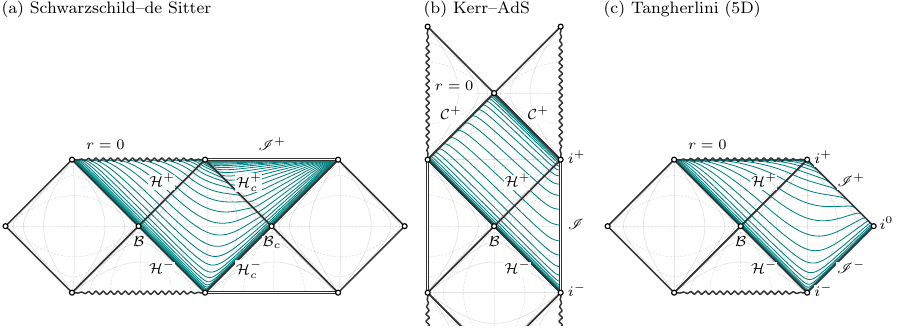}
    \caption{Carter--Penrose diagrams for three spacetimes of the survey of \sec{s4c}, with the \pfr{} slices of the zero-residue choice (teal), drawn to a common scale; the notation is that of \fig{F:kerr} and \fig{F:kds}.
    In each case, the slices cross the future event horizon $\mathcal{H}^+$ and reach the outer boundary of the \qnm{} domain.
    (a) Schwarzschild--de~Sitter ($\Lambda M^2=0.06$): the slices reach the future cosmological horizon $\mathcal{H}_c^+$; the curvature singularity $r=0$ (wavy) is spacelike.
    (b) Kerr--anti-de~Sitter ($a/M=0.919$, \textit{i.e.}, $99.5\%$ of the extremal spin at anti-de~Sitter radius $\ell_{\mathrm{AdS}}=3M$; symmetry-axis $(t,r)$ quotient): the slices reach the timelike anti-de~Sitter boundary $\mathscr{I}$ (double line), between $i^-$ and $i^+$.
    (c) The five-dimensional Schwarzschild--Tangherlini black hole: the slices reach future null infinity $\mathscr{I}^+$.
    The diagrams for all twelve spacetimes are shown in \fig{F:survey-all}.}
    \label{F:survey-sel}
\end{figure*}
\section{Discussion}
\label{s5}
\par \pfr{} reduces the construction of regularizing gauge and tetrad choices to a linear algebraic problem for the singular exponents of the field equation (\sec{s:summary}).
Because it starts from the frequency-domain equations but returns a spacetime gauge and tetrad, it connects the equation-first and geometry-first strategies for \qnm{} regularization.
For Kerr, it recovers the Cauchy-fixing hyperboloidal coordinates, and it identifies the tetrad and the decay factor at infinity that the hyperboloidal approach builds into the conformal tetrad.
The survey of \sec{s4c} shows that this structure is not specific to Kerr.
\par In \pfr{}, the boundary conditions fix the residues of the height-function derivatives at the boundary points to those of an advanced time at the event horizon and of a retarded time at a cosmological horizon or at null infinity.
Consequently, each regularizing gauge produced by \pfr{} penetrates the event horizon and extends to the outer boundary of the \qnm{} problem.
\par Whether the slices are also spacelike in between is a separate question, answered for each spacetime in \ctbl{T:summary}.
The slices are spacelike in all cases except the Kerr--de~Sitter zero-residue choice, and for Kerr--Taub--NUT they are spacelike only away from its Misner strings.
In this sense, the transformations that regularize the \qnm{} functions of the radial equation are the frequency-domain counterparts of horizon-penetrating, boundary-reaching slicings.
Weak geometric regularity is generic once the radial equation has more singular points without boundary conditions than are needed to absorb the condition at infinity, as in (anti-)de~Sitter and in higher dimensions.
\par Weak geometric regularity raises a question that we have not resolved.
The residual freedom does not affect the regularity of the \qnm{} functions, but, as the Kerr--de~Sitter example shows, it can change the causal character of the slices.
This freedom can be used to impose additional requirements.
In that example, requiring slices that are spacelike and end where Kerr's do restricts the free residues to a convex region, which contains the closed-form corner-$L$ gauge of \eqn{eq:H-KdS-L}, a hyperboloidal foliation suited to evolutions with excision.
It remains open whether such a requirement singles out a unique member of the family, how it carries over to the other weakly regular cases, and how it can be cast within \pfr{} in general.
This freedom differs from the choice between radial and Cauchy fixing in the hyperboloidal minimal gauge~\cite{PanossoMacedo:2019npm}.
That choice also changes the slices by a function that is bounded on the exterior, but radial fixing places the logarithmic term of the time function at $r=0$, which for $r_-\neq0$ is not a singular point of the radial equation, so radial fixing lies outside the \pfr{} family (\sec{s4c}).
\par The analysis of dagger transformations in \apx{app:Dagger} shows that the regularization conditions select consistent pairs of foliation and tetrad: future slices with a tetrad regular on $\mathcal{H}^+$ for \qnm{s}, and past slices with a tetrad regular on $\mathcal{H}^-$ for their time-reversed counterparts.
It also clarifies why bilinear products that pair a \qnm{} with the time-reversed image of another \qnm{} cannot be regularized on a single foliation~\cite{GHSS2023,Minucci:2026dgo}.
The two sets of boundary conditions require opposite gauge parameters at the same boundary points, an obstruction that holds for every spacetime of the survey (\apx{app:Dagger}).
Since \pfr{} provides \qnm{} functions that are finite on the whole exterior, it is a natural starting point for \qnm{} scalar products and orthogonality relations~\cite{London:2023aeo,GHSS2023,Minucci:2026dgo}, and hence for the practical projection of individual modes, or families of modes with fixed mode numbers, out of numerical signals~\cite{London:2026khd}.
We leave the construction of such products in the \pfr{} gauge to future work.
\par Several extensions are possible.
First, we have used \pfr{} to construct global gauge and tetrad choices, but the regularity conditions are local to each singular point, and the method can equally be used to construct gauges adapted to a single boundary, when global regularity is unnecessary or hard to achieve.
Second, we have only considered gauge transformations along the Killing directions $t$ and $\phi$, and boosts of the tetrad.
Transformations involving the polar angle, or spin rotations of the tetrad, would extend \pfr{} to problems where the angular dependence of the field couples to the boundary conditions.
Third, the recently obtained separated equations for coupled gravito-electromagnetic perturbations of Kerr--Newman~\cite{KNsep:2609.33661,KNsep:2610.07142,Motohashi:2610.10529} combine Weyl scalars of different spin weight.
Extending \pfr{} to such systems, and relating them to the Dudley--Finley equation, is left to future work, although the height-function derivatives of \eqn{eq:heights_KN} are natural candidate gauges for them (\sec{s4a}).
\par The construction is not tied to general relativity.
\pfr{} uses only the separated radial equations, the boundary conditions, and the fact that $\omega$, $m$ and $s$ are conjugate to $t$, $\phi$ and the boost weight.
The underlying theory enters only through the singular structure and the singular exponents.
This makes \pfr{} well suited to theories beyond GR, where the asymptotic structure of perturbations is often less well understood than for Kerr.
\par \pfr{} constructs a regularizing gauge and tetrad whenever one exists within its class, and the counting of \apx{app:GeometricRegularity} decides, before any construction, whether one does.
When the corrections shift the horizon radii, surface gravities and angular velocities, as in scenario~($a$) of \sec{s4b}, \pfr{} applies unchanged and yields the regularizing gauge in closed form~\cite{London:2026nmz}, with residues at the event horizon fixed by the corrected $\varkappa_{r_+}$ and $\Omega_{r_+}$, as in the survey of \sec{s4c}.
This holds also when the corrections are known only perturbatively, provided the corrected length scales are kept non-perturbatively in $\eta(r)$.
\par Several approaches to rotating black holes beyond GR instead keep the GR operator on the left-hand side and move the corrections to the right-hand side, as an effective source built from solutions of the GR problem~\cite{LiWagleChenYunes:2022,HussainZimmerman:2022}.
The left-hand side is then the Kerr \tk{} operator, so the gauge and tetrad of \sec{s3} apply to it unchanged, and the similarity transformation acts on the source, $\mathscr{S}$, in the same way, $\mathscr{S}\rightarrow\eta^{-1}\mathscr{S}$.
This has a practical advantage.
In \BL{} coordinates, the singular exponents of a \qnm{} depend on $\omega$, so expanding the corrected solution about the GR frequency, $\omega\rightarrow\omega+\delta\omega$, produces secular terms proportional to $\delta\omega\,r_*$, which diverge at both the horizon and infinity.
\par In the \pfr{} gauge, the exponents are independent of $\omega$ and $m$, $(\mathcal{K}_0,\mathcal{K}_1,\mathcal{K}_2)=(0,1,0)$, so we expect a frequency shift to change only the analytic factor $f$, and the source, built from regular GR \qnm{} functions and background corrections that are regular on the exterior, to remain regular after the similarity transformation.
This holds as long as the corrections leave $\varkappa_{r_+}$ and $\Omega_{r_+}$ unchanged.
If they shift them, the Kerr gauge leaves exponents proportional to the shift, which are again mode dependent, and, as in scenario~($a$), the gauge should be built from the corrected quantities.
\par In theories with additional propagating fields, such as scalar--tensor or vector--tensor theories, perturbations obey coupled systems of radial equations.
The construction extends directly.
The fields share the coordinates and hence the gauge parameters, tetrad parameters are assigned to each field according to its boost weight, and the regularity conditions remain linear.
If all fields propagate on the light cones of the background metric, they require the same residues at the boundary points, and a single gauge regularizes them all.
If some propagate on an effective metric with its own horizon, the coupled system acquires further singular points, and the counting decides whether one gauge can serve all fields or whether they must be regularized separately.
\par Where the exponents are not affine in the mode numbers, as in scenario~($b$) of \sec{s4b}, the obstruction is not specific to \pfr{}.
For a field of mass $m_{\mathrm{f}}$ in an asymptotically flat spacetime, for instance, solutions at infinity behave as $e^{\pm i\sqrt{\omega^2-m_{\mathrm{f}}^2}\,r}$, whereas any change of time coordinate $t\rightarrow t+F(r)$ multiplies a mode by $e^{i\omega F(r)}$, which is linear in $\omega$.
No mode-independent choice of coordinates can absorb this behavior, and \pfr{} identifies such cases from the exponents alone.
In anti-de~Sitter, where infinity is a regular singular point, the mass enters only the mode-independent part of the exponents, which is why the massive scalar field of BTZ can be regularized (\ctbl{T:survey-count}).
\par Where the perturbation equations of a rotating black hole beyond GR do not separate, as is often the case beyond leading order in the coupling~\cite{Cano:UniversalTeukolsky,Cano:HDGQNMs}, the residues of the height-function derivatives at the boundary points are still set by the local horizon and asymptotic data, and so provide natural candidate gauges for the full partial differential equations, as for the coupled Kerr--Newman problem (\sec{s4a}).
\par Finally, the present construction relies on assumptions whose role deserves further study.
We have assumed at most one irregular singular point, singular exponents that are affine in the mode numbers, and gauge and tetrad choices that are independent of the mode numbers.
The first assumption is one of convenience (\apx{app:GeometricRegularity}), although the form of the exponential factor must be generalized when an irregular point has non-integer rank, as for Myers--Perry in the variable $r^2$.
The second may fail for higher-derivative corrections that modify the boundary conditions (\sec{s4b}).
\par At an anti-de~Sitter boundary, the two Frobenius exponents differ by an integer, so that logarithmic terms may appear even when the exponents are mode independent.
The same can happen at a horizon $r_h$, at isolated frequencies.
There the two exponents differ by $s+2i\varpi_h$, with $\varpi_h=(\omega-m\Omega_{r_h})/(2\varkappa_{r_h})$ and $s$ the spin weight of the field, since a boost shifts both exponents equally.
This difference is not an integer as long as $\omega-m\Omega_{r_h}$ has a non-zero real part.
When $\omega-m\Omega_{r_h}$ is purely imaginary, as for the purely damped de~Sitter modes, $\omega\approx-in\varkappa_{r_c}$ with $n$ a positive integer, or for the algebraically special frequency of Schwarzschild, the difference is real and can be an integer.
If the exponent selected by the boundary condition is then the larger of the two, its Frobenius series contains no logarithm.
If it is the smaller, either its series contains a logarithm or, when the coefficient of the logarithm vanishes, the other solution is analytic as well, so that regularity at that boundary no longer distinguishes ingoing from outgoing behavior.
For example, at a Kerr horizon this occurs at $\omega=m\Omega_{r_h}-ij\varkappa_{r_h}$ with $j$ a positive integer~\cite{Abedi:2026mun}.
At such frequencies, regularity of $f$ does not by itself characterize the \qnm{}, and the boundary condition must be imposed by other means~\cite{Gajic:2019qdd,Gajic:2024xrn}.
\par Distinguishing the assumptions that are essential to \pfr{} from those that can be relaxed will be important in applying it to a wider class of perturbation problems, including those of black hole spectroscopy and of ringdown tests of general relativity.
\begin{acknowledgments}
The authors thank Alejandro Cárdenas-Avendaño, Bernard Whiting, Aaron Zimmerman and Hengrui Zhu for supportive discussions. 
L.L.\ was funded at King's College London by the Royal Society {URF{\textbackslash}R1{\textbackslash}211451}.
L.L.\ also acknowledges the 2023 Sustainable Tourism Annual Plan via Programa de Foment a la Recerca ITS2023-086.
M.M.\ is supported by the European Union's Horizon Europe 2024 research and innovation programme under the Marie Sklodowska-Curie grant agreement No.~101154525.
The Center of Gravity is a Center of Excellence funded by the Danish National Research Foundation under grant No.~DNRF184.
M.Fo.\ was funded at King's College London by Royal Society enhancement grant {RF{\textbackslash}ERE{\textbackslash}210040} and by the King's College London department of physics.
R.P.M.\ acknowledges support from the Villum Investigator program supported by the VILLUM Foundation (grant no.\ VIL37766) and the DNRF Chair program (grant no.\ DNRF162) by the Danish National Research Foundation.
This study was financed, in part, by the São Paulo Research Foundation (FAPESP), Brasil.
Process Number 2026/04088-0.
A.V.V.\ was supported by the CAIB Talent J\'unior program (TALJUN\_24) and by the Vicenç Mut program (POSTDOC2024\_20, funded by the Ministry of Education and Universities and by the European Union ESF+).
A.V.V.\ was also supported by the Programa de Foment de la Recerca i la Innovació de la UIB 2024--2026 (supported by ITS2023-086); the Spanish Agencia Estatal de Investigación grants PID2022-138626NB-I00, RED2024-153978-E, RED2024-153735-E, funded by MICIU/AEI/10.13039/501100011033 and the ERDF/EU; and the CAIB via project PRD2025\_[099/100] and via the Conselleria d'Educació i Universitats with EU funds -- European Regional Development Fund (ERDF) (SINCO2022/18146).
M.Fe.\ was supported by UK Science and Technology Facilities Council grant ST/Y509280/1.
\end{acknowledgments}
\ipar{Data availability}
The \textit{Mathematica} notebooks and \textit{Python} scripts used in this work are available from the corresponding author upon reasonable request.
\ipar{Use of generative AI}
All key physical and mathematical insights were accomplished by the authors.
Generative-AI tools (Anthropic's Claude Opus~4.7--5.6) were used during this work to assist with manuscript preparation, code review, and the development and debugging of parts of the validation and test infrastructure.
We followed the polycritical method~\cite{London:2026ai}, with AI use limited to activities I--IV of its taxonomy (\textit{i.e.} AI was not used for conjecture and refutation).
All AI-assisted code and text were independently inspected and validated by the authors.
The authors take full responsibility for the content of this work.
\appendix
\section{Comparison with the hyperboloidal Cauchy-fixing gauge}
\label{App:hyp}
In this appendix, we compare the coordinates, tetrad and regularized field obtained with \pfr{} in \sec{s3} with the hyperboloidal formulation of the \tk{} equation in the Cauchy-fixing minimal gauge, as presented in Ref.~\cite{Minucci:2024qrn} (see also Refs.~\cite{PanossoMacedo:2019npm,Zenginoglu:2011jz}).

We use the main-text notation throughout.
Ref.~\cite{Minucci:2024qrn} denotes the event and Cauchy horizons by $r_{h}$ and $r_{c}$, and the null vectors by $\ell_+^a$ and $\ell_-^a$.
Here these are $r_+$, $r_-$, $\ell^a$ and $n^a$ (in this paper, $r_c$ denotes a cosmological horizon).
We write $\lambda_0$ for the constant length scale $\lambda$ of Ref.~\cite{Minucci:2024qrn}, to avoid a clash with the boost function $\lambda(r)$ of \sec{s2}, and $\bar H$ for its dimensionless height function, to distinguish it from the height function $H$ of \eqn{eq:height_function}.
We find the following.
\begin{itemize}
\item[($i$)] The \pfr{} coordinates are the Cauchy-fixing hyperboloidal coordinates.
The height-function derivatives agree term by term, the M\"obius coordinate of \sec{s3} is $\xi=1-\sigma$, and the slices extend from $\mathcal{H}^+$ to $\mathscr{I}^+$.
\item[($ii$)] With $\kappa_\pm=-1$, $\lambda(r)=\Delta$, and the tilde transformation is a boost by $\Delta$, which does not change the spin weight.
The boosted spin-$s$ function, $\Delta^{s}R_s$, has the mode-independent exponents $(0,1,0)$, is regular on the exterior, and is the function that \pfr{} regularizes (\ceqn{kappa-step-reg}).
The \pfr{} tetrad is a tetrad of the physical metric $g_{ab}$, whereas that of Ref.~\cite{Minucci:2024qrn} is a tetrad of the conformal metric $\bar g_{ab}=\Omega^2 g_{ab}$, with conformal factor $\Omega$ (\eqn{A7}).
Under the conformal map of \eqn{A10}, which places the conformal factor entirely on $\bm{n}$, the \pfr{} tetrad is the tetrad of Ref.~\cite{Minucci:2024qrn} written for the physical metric.
A comparison through a Cauchy-fixing tetrad of the physical metric, \eqn{A7b}, depends on how $\Omega$ is split between $\bm{\ell}$ and $\bm{n}$.
\item[($iii$)] The conformal factor $\Omega$, which Ref.~\cite{Minucci:2024qrn} places in the tetrad, appears in \pfr{} as the exponent $\mathcal{K}_1=1$ of the similarity transformation, \eqn{scale-fac}.
\item[($iv$)] Consequently, for a field of spin weight $s$, both approaches yield the same regular radial function, up to a constant.
\end{itemize}
We have verified ($i$)--($iv$) directly against the radial operator obtained in \sec{s3} (see the end of this appendix).
\subsection{Coordinates}
Following Ref.~\cite{Minucci:2024qrn} (Eqs.~(87), (94) and (118)--(119) there), hyperboloidal coordinates $\bar x^\mu=(\bar t,\sigma,\theta,\bar\phi)$ are introduced via
\begin{subequations}
\label{A1}
\begin{align}
t &= \lambda_0\left[\bar t - \bar H(\sigma)\right] , \\
r &= r_- + \frac{r_+-r_-}{\sigma} , \\
\phi &= \bar\phi - \bar\chi(\sigma) .
\end{align}
\end{subequations}
The Cauchy-fixing choice of radial compactification places the future event horizon at $\sigma=1$, future null infinity at $\sigma=0$, and the Cauchy horizon at $\sigma\rightarrow\infty$.
In the minimal gauge, the height and azimuthal functions are (Eqs.~(97), (102) and (103) of Ref.~\cite{Minucci:2024qrn}, with the Cauchy-horizon terms vanishing as the Cauchy-horizon location $\sigma_{\mathrm{c}}$ of that reference tends to infinity)
\begin{subequations}
\label{A2}
\begin{align}
\bar H(\sigma) &= -\frac{r_+-r_-}{\lambda_0\,\sigma} + \frac{2M}{\lambda_0}\ln\sigma + \frac{1}{2\lambda_0\varkappa_{\rp}}\ln(1-\sigma) \; , \\
\bar\chi(\sigma) &= \frac{\Omega_{\rp}}{2\varkappa_{\rp}}\ln(1-\sigma) \; ,
\end{align}
\end{subequations}
with $\varkappa_{\rp}$ and $\Omega_{\rp}$ as in Eqs.~\eqref{horizonsurfacegravity} and \eqref{horizonangularvelocity}.
In terms of $r$, Eq.~(124) of Ref.~\cite{Minucci:2024qrn} gives, up to an additive constant,
\begin{align}
\label{A3}
\lambda_0 \bar H(\sigma(r)) =& -r - 2M\ln\frac{r}{r_+} + \frac{1}{2\varkappa_{\rp}}\ln\!\left(1-\frac{r_+}{r}\right) \nonumber \\
&- \left(2M+\frac{1}{2\varkappa_{\rp}}\right)\ln\!\left(1-\frac{r_-}{r}\right) .
\end{align}
\par With \eqn{A1} written in the form of \eqnsa{eq:height_function}{p15a}, $\lambda_0\bar t = t + H$ and $\bar\phi=\phi+\bar\chi$, with $H=\lambda_0\bar H$, the corresponding height-function derivatives are $h_t = dH/dr$ and $h_\phi = d\bar\chi/dr$.
Differentiating \eqn{A3} and using $1/(2\varkappa_{\rp}) = 2Mr_+/(r_+-r_-)$ and $\Omega_{\rp}/(2\varkappa_{\rp}) = a/(r_+-r_-)$, we obtain
\begin{subequations}
\label{A4}
\begin{align}
h_t(r) &= -1 + \frac{2Mr_+}{r_+-r_-}\,\frac{1}{r-r_+} - \frac{2M(2r_+-r_-)}{r_+-r_-}\,\frac{1}{r-r_-} \nonumber \\
&= \; -1+\frac{2M(2r_+-r)}{\Delta} \; , \\
h_\phi(r) &= \frac{a}{r_+-r_-}\left(\frac{1}{r-r_+}-\frac{1}{r-r_-}\right) \; = \; \frac{a}{\Delta} \; .
\end{align}
\end{subequations}
With $r_++r_-=2M$ and $r_+r_-=a^2$, the \pfr{} parameters of \eqn{reg_alphas}, inserted into \eqnsa{ht0}{hphi0}, give
\begin{align}
\label{A5}
&\alpha^{(t)}_0 = -1 , \quad \alpha^{(t)}_+ = \frac{2Mr_+}{r_+-r_-} , \quad \alpha^{(t)}_- = -\frac{2M(2r_+-r_-)}{r_+-r_-} , \nonumber \\
&\alpha^{(\phi)}_0 = 0 , \quad \alpha^{(\phi)}_+ = -\alpha^{(\phi)}_- = \frac{a}{r_+-r_-} .
\end{align}
These are exactly the coefficients of \eqn{A4}, so \eqn{heights} reproduces the Cauchy-fixing height-function derivatives term by term.
Since Step~2 of \sec{s3} applies these height-function derivatives to the \BL{} $(t,\phi)$, the \pfr{} time and angle are $\tau=\tilde t=\lambda_0\bar t$ and $\varphi=\tilde\phi=\bar\phi$, up to constant shifts.
The resulting slices are the future hyperboloidal slices of \fig{F:kerr}, extending from $\mathcal{H}^+$ to $\mathscr{I}^+$.
Moreover, the M\"obius coordinate of \sec{s3} is
\begin{align}
\label{A6}
\xi \; = \; \frac{r-r_+}{r-r_-} \; = \; 1-\sigma \; .
\end{align}
\subsection{Tetrads}
\par We compare the tetrads in three steps.
We start from the hyperboloidal Cauchy-fixing tetrad of the conformal metric used in Ref.~\cite{Minucci:2024qrn}.
We then construct a corresponding tetrad of the physical metric, obtained with one particular split of the conformal factor, and finally compare it with the tetrad selected by \pfr{}.
\bpar{(a) Cauchy-fixing tetrad of the conformal metric:} Reference~\cite{Minucci:2024qrn} constructs a null tetrad of the conformal metric $\bar g_{ab}=\Omega^2 g_{ab}$, with $\Omega=\sigma/\lambda_0$ (not to be confused with the horizon angular velocities $\Omega_{r_\pm}$), from the Kinnersley tetrad via
\begin{align}
\label{A7}
&\bar{\bm{\ell}} = \frac{\Upsilon}{\Omega}\,\bm{\ell} \; , \qquad
\bar{\bm{n}} = \frac{1}{\Upsilon\,\Omega}\,\bm{n} \; , \nonumber \\
&\bar{\bm{m}} = \frac{1}{\Omega}\,\bm{m} \; , \qquad
\Upsilon = \frac{\Omega\,\Delta}{\lambda_0} \; ,
\end{align}
that is, $\bar{\bm{\ell}}=(\Delta/\lambda_0)\,\bm{\ell}$, $\bar{\bm{n}}=\lambda_0\,\Omega^{-2}\Delta^{-1}\bm{n}$ and $\bar{\bm{m}}=\Omega^{-1}\bm{m}$.
It is normalized with respect to $\bar g_{ab}$, $\bar g_{ab}\bar\ell^a\bar n^b=-1$.
Its components are regular on $\sigma\in[0,1]$, with $\bar{\bm{\ell}}$ generating $\mathcal{H}^+$ and $\bar{\bm{n}}$ generating $\mathscr{I}^+$ (Eqs.~(120)--(123) of Ref.~\cite{Minucci:2024qrn}).
In particular, $\bar{\bm{n}}$ and $\bar{\bm{m}}$ remain finite and non-degenerate at $\mathscr{I}^+$.
Hence \eqn{A7} is a regular frame on the conformally compactified spacetime, including $\mathscr{I}^+$.
\bpar{(b) A Cauchy-fixing tetrad of the physical metric:} The map from a null tetrad of $\bar g_{ab}=\Omega^2g_{ab}$ to one of $g_{ab}$ is not unique.
The normalization fixes only the product of the factors on $\bm{\ell}$ and $\bm{n}$, and that of the factors on $\bm{m}$ and $\bm{m}^*$, so the factor $\Omega^{-2}$ can be shared between $\bm{\ell}$ and $\bm{n}$ in any proportion.
Different shares differ by a boost by a power of $\Omega$.
\Eqn{A7} can be read as a boost by $\Upsilon$, followed by a uniform rescaling of all four legs by $\Omega^{-1}$, the ``democratic'' split.
Removing that rescaling gives one Cauchy-fixing tetrad of the physical metric,
\begin{align}
\label{A7b}
&\bm{\ell}_{\mathrm{CF}} = \Upsilon\,\bm{\ell} \; , \qquad
\bm{n}_{\mathrm{CF}} = \Upsilon^{-1}\,\bm{n} \; , \qquad
\bm{m}_{\mathrm{CF}} = \bm{m} \; , \nonumber \\
&\Upsilon \; = \; \frac{\Omega\,\Delta}{\lambda_0} \; = \; \frac{(r_+-r_-)\,(r-r_+)}{\lambda_0^2} \; ,
\end{align}
where we used $\sigma=(r_+-r_-)/(r-r_-)$ from \eqn{A1}.
\Eqn{A7b} is normalized with respect to $g_{ab}$.
It is a representative, used here because it makes the comparison with \pfr{} explicit, and not a preferred tetrad of the physical metric.
Another split of $\Omega$ gives a tetrad that differs from it by a boost.

In the Cauchy-fixing compactification, the factor $(r-r_-)$ of $\Delta$ is canceled by $\Omega\propto(r-r_-)^{-1}$, so the boost $\Upsilon$ contains only the event-horizon factor $(r-r_+)$.
\par The tetrad \eqn{A7b} is regular on $\mathcal{H}^+$, since the factor $(r-r_+)$ removes the singularity of the Kinnersley $\bm{\ell}$ there, and $\bm{\ell}_{\mathrm{CF}}$ generates $\mathcal{H}^+$.
At $\mathscr{I}^+$, all of its legs vanish as $\sigma$ in the coordinates of \eqn{A1}.
It is $\Omega$ times the regular frame \eqn{A7}, as expected for a tetrad of the physical metric.
Since a field of boost weight $c$ is multiplied by $\Upsilon^{c}$, and $c=s$ for \tk{}'s field variables (see below), the radial function becomes $\Upsilon^{s}R_{s}\propto(r-r_+)^{s}R_{s}$.
For a \qnm{}, $R_{s}\sim\Delta^{-s}e^{-i(\omega-m\Omega_{r_+})r_*}$ at the horizon and $R_{s}\sim r^{-1-2s}e^{i\omega r_*}$ at infinity (\apx{App:2}).
The boosted field is therefore free of $s$-dependent powers at $\mathcal{H}^+$, but behaves as $r^{-1-s}$ at infinity.
An $s$-dependent power survives at $\mathscr{I}^+$.
In the notation of \eqn{F14}, \eqn{A7b} corresponds to the per-point tetrad parameters $\kappa_+=-1$ and $\kappa_-=+1$.
It satisfies the condition of \eqn{D7} at the event horizon, but not the condition at $r_0$, which requires $\kappa_++\kappa_-=-2$.
\bpar{(c) \pfr{} tetrad:} In \pfr{}, the tetrad freedom is the tilde transformation of \sec{s2}.
For Kerr, the tetrad block of \apx{app:GeometricRegularity} gives $\kappa_+=\kappa_-=-1$ in \eqn{F14}, \textit{i.e.}, $\lambda(r)=(r-r_+)(r-r_-)=\Delta$ in \eqn{F10}, as selected by the regularity condition of \eqn{Ks}.
Written in field-independent form, the tilde transformation then reads
\begin{align}
\label{A8}
\tilde{\bm{\ell}} \; = \; \Delta\,\bm{\ell} \; , \qquad
\tilde{\bm{n}} \; = \; \Delta^{-1}\,\bm{n} \; , \qquad
\tilde{\bm{m}} \; = \; \bm{m} \; ,
\end{align}
under which a field of boost weight $c$ is multiplied by $\Delta^{c}$.
For the Weyl scalars, $\tilde\Psi_0=\Delta^{2}\Psi_0$ and $\tilde\Psi_4=\Delta^{-2}\Psi_4$.
Since ${}_{-2}\Psi=\zeta^{4}\Psi_4$ and ${}_{+2}\Psi=\Psi_0$ (\eqn{eq:TeukMaster_NewmanPenrose}), with $\zeta=r-ia\cos\theta$ unchanged by any boost, a master function of spin weight $s$ transforms as ${}_{s}\Psi\rightarrow\Delta^{s}\,{}_{s}\Psi$, \textit{i.e.}, $c=s$ for \tk{}'s field variables.
The boost itself does not change the spin weight.
Applied to the spin-$s$ field, \eqn{A8} gives $\Delta^{s}R_s$, the function regularized in \sec{s3} (\ceqn{kappa-step-reg}).
For a \qnm{}, $\Delta^{s}R_{s}$ is free of $s$-dependent powers at both $\mathcal{H}^+$ and infinity, where it behaves as $r^{-1}$.
The remaining factor $r^{-1}$ is the exponent $\mathcal{K}_1=1$ of \eqn{scale-fac}.
Expressed in the coordinates of \eqn{A1}, the real null vectors of \eqn{A8} read
\begin{subequations}
\label{A9}
\begin{align}
\tilde{\bm{\ell}} &= \frac{4Mr_+}{\lambda_0}\,\partial_{\bar t} \; - \; (r_+-r_-)(1-\sigma)\,\partial_\sigma \; + \; 2a\,\partial_{\bar\phi} \; , \\
\tilde{\bm{n}} &= \frac{1}{\lambda_0\,\Sigma\,(r_+-r_-)}\Big[\big(r_+(1+\sigma)-r_-(1-\sigma)\big)\,\partial_{\bar t} \nonumber \\
&\qquad + \; \frac{\lambda_0\,\sigma^2}{2}\,\partial_\sigma\Big] ,
\end{align}
\end{subequations}
where $\sigma^2\Sigma = \left(r_+-r_-(1-\sigma)\right)^2 + a^2\sigma^2\cos^2\theta$ is finite and positive on $\sigma\in[0,1]$.
At $\sigma=1$, $\tilde{\bm{\ell}}=(4Mr_+/\lambda_0)\,\partial_{\bar t}+2a\,\partial_{\bar\phi}$ is the generator of $\mathcal{H}^+$.
At $\mathscr{I}^+$, $\tilde{\bm{\ell}}$ remains finite, while $\tilde{\bm{n}}$ points along the generator $\partial_{\bar t}$ but vanishes as $\sigma^2$, and $\tilde{\bm{m}}$ vanishes as $\sigma$.

Neither real vector depends on the time orientation, and no exchange of $\bm{\ell}$ and $\bm{n}$ is involved.
\bpar{Comparison:} As a comparison of \eqnsa{A7b}{A8} shows, the tetrad of \eqn{A7b} and the \pfr{} tetrad are related by a boost,
\begin{align}
\label{A10b}
\bm{\ell}_{\mathrm{CF}} \; &= \; \frac{\Omega}{\lambda_0}\,\tilde{\bm{\ell}} \; , \qquad
\bm{n}_{\mathrm{CF}} \; = \; \frac{\lambda_0}{\Omega}\,\tilde{\bm{n}} \; , \nonumber \\
\bm{m}_{\mathrm{CF}} \; &= \; \tilde{\bm{m}} \; ,
\end{align}
with boost factor $\Omega/\lambda_0=(r_+-r_-)/[\lambda_0^2\,(r-r_-)]$.
The two tetrads share the same principal null directions and time orientation, and they coincide on $\mathcal{H}^+$ up to a constant, since $\Omega$ is finite and non-zero there.
They differ only by the inner-horizon factor $(r-r_-)$.
\pfr{} boosts by the full $\Delta$ ($\kappa_-=-1$), whereas \eqn{A7b} boosts by $(r-r_+)$ alone ($\kappa_-=+1$).
In the Cauchy-fixing compactification, this factor is the conformal factor itself, $(r-r_-)=(r_+-r_-)/(\lambda_0\Omega)$.
That it appears as a boost reflects the democratic split of \eqn{A7b}, and another split would move it.
When \eqnsa{A7b}{A10b} are combined with the conformal rescaling, the conformal tetrad of Ref.~\cite{Minucci:2024qrn} and the \pfr{} tetrad are related by
\begin{align}
\label{A10}
\bar{\bm{\ell}} \; = \; \frac{1}{\lambda_0}\,\tilde{\bm{\ell}} \; , \qquad
\bar{\bm{n}} \; = \; \frac{\lambda_0}{\Omega^{2}}\,\tilde{\bm{n}} \; , \qquad
\bar{\bm{m}} \; = \; \frac{1}{\Omega}\,\tilde{\bm{m}} \; .
\end{align}
Using \eqn{A9}, one recovers Eqs.~(120)--(121) of Ref.~\cite{Minucci:2024qrn} directly from \eqn{A10}.
The split dependence cancels in \eqn{A10}, which is the split-independent statement.
It is the conformal map that places the conformal factor entirely on $\bm{n}$, with $\bar g_{ab}\bar\ell^a\bar n^b=g_{ab}\tilde\ell^a\tilde n^b=-1$ and $\bar g_{ab}\bar m^a\bar m^{*b}=g_{ab}\tilde m^a\tilde m^{*b}=1$.
The \pfr{} tetrad is therefore the hyperboloidal tetrad of Ref.~\cite{Minucci:2024qrn} written for the physical metric under this map, and no further boost relates them.
\par Read through \eqn{A7b}, the two constructions account for the same factor of $\Omega$ in different ways.
Starting from \eqn{A7b}, which is regular on $\mathcal{H}^+$ but leaves an $s$-dependent power at $\mathscr{I}^+$, Ref.~\cite{Minucci:2024qrn} applies a uniform conformal rescaling by $\Omega^{-1}$.
This yields a frame of $\bar g_{ab}$ that is regular and non-degenerate at $\mathscr{I}^+$, and, together with the definition of the conformal master function, the regular field of \eqn{A11}.
\pfr{}, instead, stays with the physical metric and applies a further boost by $(r-r_-)\propto\Omega^{-1}$, which is the inner-horizon parameter $\kappa_-=-1$ required by the regularity condition at $r_0$.
The resulting tetrad degenerates at $\mathscr{I}^+$, as any tetrad of $g_{ab}$ must.
The remaining $s$-independent factor $r^{-1}$ is then supplied by the Frobenius exponent $\mathcal{K}_1=1$.
This bookkeeping depends on the democratic split, whereas \eqn{A10} does not.
Both routes lead to the same regular radial function, up to a constant (\eqn{A12} below).
\subsection{Master functions}
\bpar{Hyperboloidal:} In the hyperboloidal frequency-domain decomposition, the \BL{} radial function $R_s$ and the hyperboloidal radial function $\bar R$ are related by (Eq.~(93) of Ref.~\cite{Minucci:2024qrn})
\begin{align}
\label{A11}
R_s(r) \; = \; \bar{\mathcal{Z}}(\sigma)\,\bar R(\sigma) \; , \qquad
\bar{\mathcal{Z}} \; = \; \Omega\,\Delta^{-s}\,e^{-i\omega H}\,e^{im\bar\chi} \; .
\end{align}

The factor $\Delta^{-s}$ reflects the boost $\bar{\bm{\ell}}\propto\Delta\,\bm{\ell}$, the factor $\Omega$ reflects the conformal rescaling, and the exponentials reflect the height-function derivatives.
The resulting exponents at the horizon and at infinity are given in Eq.~(125) of Ref.~\cite{Minucci:2024qrn}, and they reproduce Leaver's ansatz.
\bpar{\pfr{}:} The \pfr{} construction applies the same three ingredients in turn.
\begin{enumerate}
\item Step~2 of \sec{s3} applies the height-function derivatives, which multiply the radial function by $e^{i\omega H}e^{-im\bar\chi}$, up to a constant.
\item With $\kappa_+=\kappa_-=-1$, the boost of \eqn{A8} multiplies the spin-$s$ function by $\Delta^{s}$ (\ceqn{kappa-step-reg}).
\item The similarity transformation of \eqn{scale-fac}, with final exponents $(\mathcal{K}_0,\mathcal{K}_1,\mathcal{K}_2)=(0,1,0)$, divides it by $\eta=1-\xi=\sigma=\lambda_0\,\Omega$, using \eqn{A6}.
\end{enumerate}
The factor that Ref.~\cite{Minucci:2024qrn} attributes to the conformal tetrad thus appears in \pfr{} as $\mathcal{K}_1=1$.
\par The $s$-dependent terms of \eqn{Ks} confirm this reading.
For a field of spin weight $s$, the ingoing solution behaves as $R_{s}\sim\Delta^{-s}e^{-i(\omega-m\Omega_{r_+})r_*}$ near the future horizon, and the outgoing solution as $R_{s}\sim r^{-1-2s}e^{i\omega r_*}$ near infinity.
For $\kappa=1$, no boost is applied.
The horizon exponent is $-s$, and the exponent of $(1-\xi)\propto r^{-1}$ is $1+2s$.
For $\kappa=-1$, the boost $\Delta^{s}$ removes both the horizon power $\Delta^{-s}$ and the excess decay $r^{-2s}$, leaving exponents $0$ and $1$.
Both cases are summarized by $-\tfrac{1}{2}s(1+\kappa)$ and $1+s(1+\kappa)$, which are exactly the $s$-dependent terms of $\mathcal{K}_0$ and $\mathcal{K}_1$ in \eqnsa{Ks-0}{Ks-1} at $\kappa_+=\kappa_-=\kappa$.
For real $\kappa_\pm$ in general, they are the exponents of the boosted field $\lambda^{s}R_s$, with $\lambda$ of \eqn{eq:lambda_kerr} (\ceqn{kappa-step}).
\bpar{Comparison:} Combined, the three steps give the regular \pfr{} radial function, $f$ of \sec{s3},
\begin{align}
\label{A12}
f \; = \; \sigma^{-1}\,\Delta^{s}\, e^{i\omega H}\,e^{-im\bar\chi}\,R_{s} \; \propto \; \bar{\mathcal{Z}}^{-1} R_{s} \; = \; \bar R_{s} \; ,
\end{align}
where $\bar{\mathcal{Z}}$ is given by \eqn{A11}.
\pfr{} and the hyperboloidal Cauchy-fixing formulation of Ref.~\cite{Minucci:2024qrn} therefore regularize the same function, on the same slices, with tetrads related by the conformal map of \eqn{A10}, which places the conformal factor entirely on $\bm{n}$.
They differ in how they account for the conformal factor.
Ref.~\cite{Minucci:2024qrn} builds it into a tetrad of $\bar g_{ab}$, whereas \pfr{} keeps a tetrad of the physical metric and recovers the same factor from the Frobenius analysis, as the exponent $\mathcal{K}_1=1$ at the irregular singular point.
\subsection{Explicit check and the dagger transformation}
The statements above can be checked directly on the regularized radial operator of \sec{s3}, as given in \apx{App:2a}.
Substituting
\begin{align}
\label{A13}
R_{s}(\omega,m;r) \; = \; \Delta^{-s}\,e^{-i\omega H}\,e^{im\bar\chi}\,P_s(r)
\end{align}
into \eqn{eq:RadialTeuk_BL} with spin weight $s$, the \emph{same} $(\omega,m)$ and eigenvalue $A_\omega$, reproduces that operator exactly.
\Eqn{A13} is \eqn{kappa-step} at $\kappa_+=\kappa_-=-1$.
The alternatives do not reproduce it.
The spin-$s$ equation without a boost, and the spin-$(-s)$ equation at the same $(\omega,m)$ with $R_{-s}=\Delta^{s}e^{-i\omega H}e^{im\bar\chi}P_s$, both leave nonvanishing remainders.
This check identifies which function \eqn{H5} describes, but it does not show that the alternatives fail to be regular.
In particular, the boosted spin-$(-s)$ function $\Delta^{-s}R_{-s}$ has the same exponents $(0,1,0)$ and is equally regular, but it solves a different radial equation.
By the \tk{}--Press identity~\cite{TeuPre74_3}, however, $\Delta^{s}R_s(\omega,m)$ solves the spin-$(-s)$ equation with $(\omega,m)\rightarrow(-\omega,-m)$ and eigenvalue $A_\omega+2s$.
Substituting $R_{-s}(-\omega,-m;r)=e^{-i\omega H}e^{im\bar\chi}P_s(r)$, without a boost, into that equation therefore reproduces \eqn{H5} as well.
Equivalently, $\Delta^{s}R_{s}(\omega,m)$, which is Eq.~(2.5) of Ref.~\cite{TeuPre74_3} with $s\rightarrow-s$ and, by \eqn{C4}, the dagger field $\adj{\psi}_{-s}$ up to a constant, solves the spin-$(-s)$ radial equation with $(\omega,m)\rightarrow(-\omega,-m)$.
At the level of the radial operator, the \pfr{} construction and its time-reversed reading are therefore indistinguishable.
The distinction lies in how the height-function factors in \eqn{A13} are attributed to the coordinates.
Attributing them to the \BL{} $(t,\phi)$, as in Step~2 of \sec{s3}, gives the future slices of \fig{F:dagger}a.
Attributing them to the time-reversed coordinates $(-t,-\phi)$, in which the dagger tetrad is the Kinnersley tetrad, gives the past slices of \fig{F:dagger}b (\apx{app:Dagger}).
With the \qnm{} boundary conditions imposed at $\mathcal{H}^+$ and $\mathscr{I}^+$, only the former is consistent, and the \pfr{} tetrad is the tilde transformation of \eqn{A8}, applied to the spin-$s$ field, on the future hyperboloidal slices of \eqn{A1}.

\section{Kerr background and the Teukolsky formalism}
\label{app:Kerr}
Here we collect the background material on Kerr that is used, but not derived, in \sec{s3} and in the other appendices.
\bpar{Tortoise coordinates:} In terms of the horizon angular velocities and surface gravities of \eqnsa{horizonangularvelocity}{horizonsurfacegravity}, the tortoise coordinate $r_*(r)$ satisfies
\begin{equation}
\dfrac{dr_*(r)}{dr}=\dfrac{r^2 +a^2}{\Delta(r)},
\end{equation}
which integrates to
\begin{equation}
\label{eq:tort_r}
\begin{split}
r_*(r) =& \; r + 2 M \ln\left( \dfrac{r}{\rp} \right) + \dfrac{1}{2 \varkappa_{\rp}} \ln\left(1-  \dfrac{\rp}{r} \right) \\
&+ \dfrac{1}{2 \varkappa_{\rm }} \ln\left(1 -  \dfrac{\rm}{r} \right),
\end{split}
\end{equation}
whereas the ``tortoise'' azimuthal angular phase $\phi_*(r)$ satisfies
 \begin{equation}
 \dfrac{d\phi_*(r)}{dr} = \dfrac{a}{\Delta(r)},
\end{equation}
which integrates to
 \begin{equation}
 \label{eq:tort_chi}
  \phi_*(r) = \dfrac{\Omega_{\rp}}{2\varkappa_{\rp}} \ln\left(1-  \dfrac{\rp}{r} \right) + \dfrac{\Omega_{\rm }}{2\varkappa_{\rm }} \ln\left(1-  \dfrac{\rm}{r} \right).
\end{equation}
\bpar{Teukolsky master equation:} The dynamics of perturbations of Kerr are governed by the source-free \tk{} equation, which, in \BL{} coordinates $x^\mu=(t, r, \theta, \phi)$, takes the form
\begin{equation}
\begin{split}
& \bigg\{ \Box_{g}  + \dfrac{ 2 s}{\Sigma(r,\theta)} \bigg[ (r-M) \partial_r \\
&+\left( \dfrac{M(r^2-a^2)}{\Delta(r)} - r- i a\cos\theta \right) \partial_{t}  \\
&+ \left( \dfrac{a(r-M)}{\Delta(r)} + i\dfrac{\cos\theta}{\sin^2\theta}\right) \partial_{\phi} \\
&- \frac{1}{2}(\spin\cot^2\theta -1) \bigg] \bigg\} {}_s\Psi (x^\mu)=0, 
\end{split}
\end{equation}
where $\Box_{g}$ is the Laplace--Beltrami operator specialized to the Kerr metric.
Its unknown, ${}_s\Psi (x^\mu)$, has spin weight $s$: $s=0$ for scalar fields, $s=\pm1$ for electromagnetic fields, and $s=\pm2$ for gravitational perturbations.
\par We consider the gravitational case, in which ${}_s\Psi$ is built from the Weyl scalars $\Psi_0$ and $\Psi_4$,
\begin{equation}
\label{eq:TeukMaster_NewmanPenrose}
\begin{split}
&{}_{+2}\Psi (t,r,\theta,\phi) = \Psi_0(t,r,\theta,\phi), \\
&{}_{-2}\Psi (t,r,\theta,\phi) = \left( r - i a \cos\theta \right)^{4} \Psi_4(t,r,\theta,\phi).
\end{split}
\end{equation}
Both Weyl scalars are projections onto the \textit{Kinnersley null tetrad} $(\ell^a, n^a, m^a, m^*{}^a)$, given in \BL{} coordinates by
\begin{equation}
\begin{split}
\label{eq:Kin_null_tetrad}
&\ell^\mu = \dfrac{r^2+a^2}{\Delta(r)}\delta^\mu_t + \delta^\mu_r + \dfrac{a}{\Delta(r)}\delta^\mu_\phi, \\
&n^\mu =\dfrac{1}{2\Sigma(r, \theta)}\bigg( \left(r^2+a^2\right)\delta^\mu_t -\Delta(r) \, \delta^\mu_r + a\,\delta^\mu_\phi\bigg), \\
& m^\mu = \dfrac{1}{{\sqrt{2} (r+ i a \cos\theta)}} \left( i a \sin\theta \delta^\mu_t + \delta^\mu_\theta + \dfrac{i}{\sin\theta}\delta^\mu_\phi \right),
\end{split}
\end{equation}
which is well behaved on the past horizon $\mathcal{H}^-$. 
\bpar{Separation of variables:} The \tk{} equation separates in the frequency domain under the Fourier decomposition
\begin{equation}
\label{eq:Fourier_BL}
\begin{split}
{}_s \Psi(t, r, \theta, \phi) = {}& \dfrac{1}{2 \pi} \int_{-\infty }^{\infty } d\omega \sum_{\ell = |s|}^{\infty}\sum_{m=-\ell}^{\ell} \\
& \times e^{-i \omega t + i m \phi} R_s(r)S_s( \theta) ,
\end{split}
\end{equation}
which gives the radial equation, \eqn{eq:RadialTeuk_BL}, and the angular \tk{} equation
\begin{equation}
\begin{split}
 &\dfrac{1}{\sin\theta} \dfrac{\partial}{\partial \theta}\left( \sin\theta \dfrac{\partial}{\partial \theta} \right) S_s( \theta)  +\bigg{(}a^2\omega^2\cos^2\theta - 2\spin a\omega\cos\theta \\
 &-\left(\dfrac{m+\spin\cos\theta}{\sin\theta}\right)^2+s\bigg{)}S_s( \theta) = -A_\omega \, S_s(\theta) , \label{eq:SpinWeightSphHarm}
 \end{split}
\end{equation}
with the same separation constant, $A_\omega$, as eigenvalue.
Both equations have two regular singular points at finite values of the independent variable and one irregular singular point at infinity.
\Eqn{eq:SpinWeightSphHarm} is a Sturm--Liouville eigenvalue problem, whose solutions $S_s(\theta)$ are the spin-weighted spheroidal harmonics~\cite{Teukolsky:1973ha}.

\section{\texorpdfstring{Dagger transformations and the $s \rightarrow -s$ map}{Dagger transformations and the s -> -s map}}
\label{app:Dagger}
In addition to the continuous type~III (\textit{tilde}) transformations of \eqn{F9}, \pfr{} makes use of a discrete class of tetrad transformations.
Following Ref.~\cite{TeuPre74_3}, we call these \textit{dagger transformations}.
They are defined by
\begin{align}
\label{C1}
    &\adj{\bm{\ell}} \; = \; \Lambda_{\mathrm{TP}}\, \bm{n} \; , \qquad
     \adj{\bm{n}} \; = \; \Lambda_{\mathrm{TP}}^{-1}\, \bm{\ell} \; , \qquad
    \adj{\bm{m}} \; = \; e^{i\Theta}\, \bm{m}^* \; ,
\end{align}
where the boost factor $\Lambda_{\mathrm{TP}}(r,\theta)$ and the phase $\Theta(r,\theta)$ are real functions, and \eqn{C1} generalizes \eqn{F12}, with the same convention for the boost.
\par \Eqn{C1} exchanges the outgoing and ingoing null directions, $\bm{\ell}\leftrightarrow\bm{n}$, together with $\bm{m}\leftrightarrow\bm{m}^*$.
It is therefore the \ghp{} prime operation~\cite{GHP:1973a} composed with a boost and a spin rotation.
The prime maps a quantity of \ghp{} type $(p,q)$ to type $(-p,-q)$, and boosts and spin rotations leave the type unchanged.
A dagger transformation therefore reverses the sign of both the spin weight and the boost weight.
Applying \eqn{C1} twice returns the original tetrad, so each dagger transformation is an involution.
The tilde transformation with $\kappa=-1$ is a boost and does not change the spin weight.
Applied to the spin-$s$ field, it gives $\Delta^{s}R_s$, the function regularized in \sec{s3}.
That function can be read in two equivalent ways: as the tilde-boosted spin-$s$ field (\sec{s3} and \apx{App:hyp}), or as the spin-$(-s)$ field in the dagger tetrad, evaluated at the same point and at the same $(\omega,m)$.
We show below that the two readings give the same function, up to a constant, which is the content of Eq.~(2.5) of Ref.~\cite{TeuPre74_3}.
\par For perturbations of Kerr, applying the dagger transformation to the Kinnersley tetrad, \eqn{eq:Kin_null_tetrad}, gives $\Lambda_{\mathrm{TP}} = -2\Sigma/\Delta$ and $e^{i\Theta} = \rho^*/\rho$, where $\rho = -(r-ia\cos\theta)^{-1}$:
\begin{align}
\label{C2}
&\adj{\ell}{}^{\mu} = -\frac{2\Sigma}{\Delta}\, n^\mu \; , \qquad
 \adj{n}{}^{\mu} = -\frac{\Delta}{2\Sigma}\, \ell^\mu \; , \nn \\
&\adj{m}{}^{\mu} = \frac{r - ia\cos\theta}{r + ia\cos\theta}\, m^{*\mu} \; .
\end{align}
\Eqn{C2} is exactly the pullback of the Kinnersley tetrad under the time reversal $\mathsf{T}:(t,\phi)\mapsto(-t,-\phi)$, which is an isometry of Kerr (\textit{cf.}~\apx{App:hyp}).
This explains the overall minus signs.
The vectors $\adj{\bm{\ell}}$ and $\adj{\bm{n}}$ are past directed.
In ingoing Kerr coordinates $(v,r,\theta,\phi_{\mathrm{in}})$, with advanced time $v=t+r_*$ and $\phi_{\mathrm{in}}=\phi+\phi_*$ (\apx{app:Kerr}), $\adj{\bm{\ell}} = \partial_r$, and all legs of the dagger tetrad are regular on the future event horizon $\mathcal{H}^+$.
It is related to the Hartle--Hawking tetrad, $\bm{\ell}_{\mathrm{HH}}=\Delta\,\bm{\ell}/[2(r^2+a^2)]$, $\bm{n}_{\mathrm{HH}}=2(r^2+a^2)\,\bm{n}/\Delta$, by exchanging $\bm{\ell}$ and $\bm{n}$, together with an overall sign, the boost $\Sigma/(r^2+a^2)$ and the spin rotation $e^{i\Theta}=\rho^*/\rho$ of $\bm{m}^*$: $\adj{\bm{\ell}}=-\Sigma\,\bm{n}_{\mathrm{HH}}/(r^2+a^2)$ and $\adj{\bm{n}}=-(r^2+a^2)\,\bm{\ell}_{\mathrm{HH}}/\Sigma$.
The boost is smooth and positive on the exterior and on $\mathcal{H}^+$, so it does not affect regularity there.
\par The minus signs in \eqn{C2} cancel in $\Psi_0$, $\Psi_2$ and $\Psi_4$, each of which contains an even number of factors of $\bm{\ell}$ and $\bm{n}$, whereas $\Psi_1$ and $\Psi_3$ change sign.
Substituting \eqn{C2} into the Weyl-tensor projections $\Psi_0 = C_{abcd}\,\ell^a m^b \ell^c m^d$ and $\Psi_4 = C_{abcd}\,n^a m^{*b} n^c m^{*d}$, and using $\Sigma = (\rho\rho^*)^{-1}$, gives
\begin{align}
\label{C3}
\adj{\Psi}_0 \; = \; \frac{4}{\Delta^{2}}\,\rho^{-4}\,\Psi_4 \; , \qquad
\adj{\Psi}_4 \; = \; \frac{\Delta^{2}}{4}\,\rho^{4}\,\Psi_0 \; .
\end{align}
The spin coefficient $\rho$ is unchanged by \eqn{C2}: $\adj{\rho} = -(-2\Sigma/\Delta)\,\mu = \Sigma\rho^2\rho^* = \rho$, using the Kinnersley value of the spin coefficient $\mu = \rho^2\rho^*\Delta/2$.
\tk{'s} master functions, $\psi_{2}=\Psi_0$ and $\psi_{-2}=\rho^{-4}\Psi_4$, therefore have the same form in both tetrads, and \eqn{C3} becomes
\begin{align}
\label{C4}
\adj{\psi}_{s} \; = \; \left(\frac{\Delta}{2}\right)^{-s} \psi_{-s} \; , \qquad s=\pm 2 \; .
\end{align}
\Eqn{C4} is \eqn{F13} with the effective boost factor $\Lambda_{\mathrm{eff}}=2/\Delta$ of \eqn{F12}.
The remaining factor $-\Sigma$ of $\Lambda_{\mathrm{TP}}=-2\Sigma/\Delta$ and the phase $e^{i\Theta}$ are absorbed by the factors of $\rho$ in the master functions, leaving $(\Delta/2)^{-s}$.
\par \Eqnsa{C3}{C4} relate components of the \emph{same} perturbation in two tetrads, at the same point.
Since \eqn{C4} holds for both signs of $s$, it also gives $\adj{\psi}_{-s}=(\Delta/2)^{s}\psi_{s}$.
For a \qnm{}, the spin-$s$ field behaves as $\psi_{s}\sim(r-r_+)^{-s-i\varpi}$, with $\varpi=(\omega-m\Omega_{r_+})/(2\varkappa_{r_+})$ as in \eqn{appG2}, at $\mathcal{H}^+$ and as $\psi_{s}\sim r^{-1-2s+2iM\omega}e^{i\omega r}$ at infinity (\apx{App:2}).
The dagger field of spin weight $-s$ therefore behaves as
\begin{align}
\label{C5}
\adj{\psi}_{-s} \; \sim \;
\begin{cases}
    (r-r_+)^{-i\varpi}\,, & r\rightarrow r_+\,, \\
    r^{-1+2iM\omega}\,e^{i\omega r}\,, & r\rightarrow\infty\,.
\end{cases}
\end{align}
Neither exponent depends on $s$.
If \pfr{} is applied to $\adj{\psi}_{-s}$, with the \qnm{} boundary conditions imposed in the \BL{} time $t$, the tetrad block of \apx{app:GeometricRegularity} has $e_+=e_0=0$ and is solved by $\kappa_k=1$.
No further boost is needed.
The gauge block involves only $\omega$ and $m$, so it is unaffected by the change of tetrad and returns the parameters of \eqn{reg_alphas}.
The resulting foliation is the Cauchy-fixing foliation of \eqn{dCoords}, extending from $\mathcal{H}^+$ to $\mathscr{I}^+$ (\fig{F:dagger}a).
Moreover, $\adj{\psi}_{-s}=(\Delta/2)^{s}\psi_{s}$ is, up to the constant $2^{-s}$, exactly the tilde-boosted spin-$s$ function that \sec{s3} regularizes with $\kappa_+=\kappa_-=-1$ (\textit{cf.}~\ceqnsa{kappa-step-reg}{A12}).
The dagger construction and that of \sec{s3} are therefore the same, under two labelings.
\subsection{Geometric interpretation: future- and past-adapted tetrads (Kerr)}
\label{app:Dagger_geometry}
\par The tetrad parameter $\kappa$ and the choice of base tetrad play complementary roles.
The dagger tetrad, \eqn{C2}, is regular on $\mathcal{H}^+$ and singular on $\mathcal{H}^-$, whereas the Kinnersley tetrad is regular on $\mathcal{H}^-$ and singular on $\mathcal{H}^+$.
A tilde transformation with $\kappa=-1$ boosts by $\Delta$ and moves the singularity from one horizon to the other.
Applied to the Kinnersley tetrad, it gives a tetrad that is regular on $\mathcal{H}^+$, which coincides with the dagger tetrad up to the \ghp{} prime and a regular rescaling.
Applied to the dagger tetrad, it gives, in the same sense, a tetrad regular on $\mathcal{H}^-$.
The \emph{net} tetrad is therefore regular on $\mathcal{H}^+$ for (Kinnersley, $\kappa=-1$) and (dagger, $\kappa=+1$), and regular on $\mathcal{H}^-$ for (Kinnersley, $\kappa=+1$) and (dagger, $\kappa=-1$).
The regularization conditions constrain the tetrad after the tilde transformation, not the base tetrad.
For example, \qnm{}s may be computed in the Kinnersley tetrad, which is regular on $\mathcal{H}^-$.
The factor $\Delta^{-s}$ that they then carry at $\mathcal{H}^+$ is the singularity of the Kinnersley tetrad there, and $\kappa=-1$ removes it.
\par Which of these the regularization conditions select depends on the boundary conditions.
For \qnm{}s, \eqn{C5} shows that the dagger field already has $s$-independent exponents, so the tetrad block gives $\kappa=+1$ for the dagger tetrad and $\kappa=-1$ for the Kinnersley tetrad, as in \sec{s3}.
For anti-\qnm{}s, \textit{i.e.}, solutions that are outgoing at $\mathcal{H}^-$ and incoming from $\mathscr{I}^-$, the roles are exchanged.
In the Kinnersley tetrad, these behave as $R_s\sim e^{+i(\omega-m\Omega_{r_+})r_*}$ at the horizon and $R_s\sim e^{-i\omega r_*}/r$ at infinity, with no $s$-dependent powers, so $\kappa=+1$.
In the dagger tetrad, \eqn{C4} then gives $\adj{\psi}_{-s}\sim\Delta^{s}$ at the horizon, and the tetrad block requires $\kappa=-1$.
At the same time, the anti-\qnm{} boundary conditions reverse the sign of the $\omega$- and $m$-dependent terms in every exponent, so the gauge block returns the height-function derivatives with the opposite sign relative to $t$ and $\phi$.
The coordinates are $\tau'=-t+\int h_t\,dr$ and $\varphi'=-\phi+\int h_\phi\,dr$, and the slices $\tau'=$ const run from $\mathcal{H}^-$ to $\mathscr{I}^-$.
The regularization conditions thus select consistent pairs of foliation and tetrad, summarized in \ctbl{T:dagger}.
\begin{table}[!htb]
    \centering
    \small
    \renewcommand{\arraystretch}{1.25}
    \begin{tabularx}{\columnwidth}{@{}l X X@{}}
        \hline\hline
        & \qnm{s} & anti-\qnm{s} \\
        \hline
        Boundary conditions & $\mathcal{H}^+$, $\mathscr{I}^+$ & $\mathcal{H}^-$, $\mathscr{I}^-$ \\
        Coordinates & $\tau=t+\int h_t\,dr$, \;  $\varphi=\phi+\int h_\phi\,dr$ & $\tau'=-t+\int h_t\,dr$, $\varphi'=-\phi+\int h_\phi\,dr$ \\
        Kinnersley tetrad & $\kappa=-1$ & $\kappa=+1$ \\
        Dagger tetrad & $\kappa=+1$ & $\kappa=-1$ \\
     Tetrad regular on & $\mathcal{H}^+$ & $\mathcal{H}^-$ \\
        \hline\hline
    \end{tabularx}
    \caption{Foliations and tetrad parameters selected by the \pfr{} regularization conditions for \qnm{s} and anti-\qnm{s} of Kerr, for either choice of base tetrad.}
    \label{T:dagger}
\end{table}
\begin{figure*}[t]
    \centering
    \includegraphics[width=0.62\textwidth]{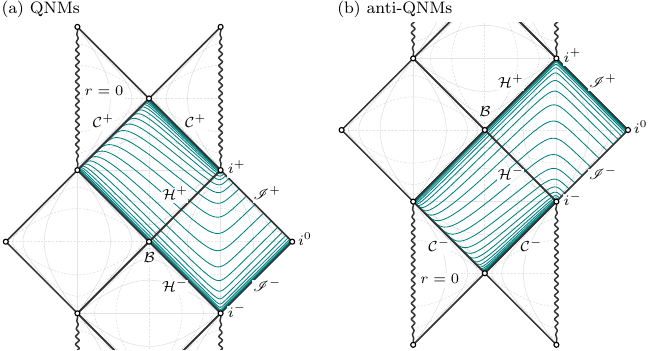}
    \caption{Carter--Penrose diagrams of Kerr ($a/M=0.995$; symmetry-axis $(t,r)$ quotient), showing the two foliations of \ctbl{T:dagger}; the notation is that of \fig{F:kerr}, with $\mathcal{C}^-$ the past Cauchy horizon.
    The exterior $r_+<r<\infty$, bounded by $\mathcal{H}^{\pm}$ and $\mathscr{I}^{\pm}$, is the domain on which the boundary conditions are imposed; faint lines are $r=$ const (solid) and $t=$ const (dashed).
    (a) \qnm{s}: the Cauchy-fixing slices $\tau=t+\int h_t\,dr=$ const of \eqn{dCoords} (teal), with $\varphi=\phi+\int h_\phi\,dr$ and $h_t$, $h_\phi$ given by \eqn{heights}, extend from the future event horizon $\mathcal{H}^+$ to future null infinity $\mathscr{I}^+$.
    They regularize \qnm{s} together with a tetrad regular on $\mathcal{H}^+$: Kinnersley with $\kappa=-1$, or dagger with $\kappa=+1$.
    (b) Anti-\qnm{s}: the same height-function derivatives in the time-reversed coordinates $(t',\phi')=(-t,-\phi)$ give $\tau'=-t+\int h_t\,dr$ and $\varphi'=-\phi+\int h_\phi\,dr$; the slices $\tau'=$ const extend from the past horizon $\mathcal{H}^-$ to past null infinity $\mathscr{I}^-$.
    They regularize anti-\qnm{s} together with a tetrad regular on $\mathcal{H}^-$: Kinnersley with $\kappa=+1$, or dagger with $\kappa=-1$.
    The angle does not appear in the symmetry-axis quotient, so only the $\tau$ and $\tau'$ slices are drawn.
    The time reversal $\mathsf{T}:(t,\phi)\mapsto(-t,-\phi)$ maps the exterior to itself and panel (a) onto panel (b), which is cropped accordingly.
    Beyond $\mathcal{H}^+$ in (a) and beyond $\mathcal{H}^-$ in (b), the slices are shown only for orientation; $h_t$ is not regular at $r_-$.}
    \label{F:dagger}
\end{figure*}
\par The two columns of \ctbl{T:dagger} are exchanged by the time reversal $\mathsf{T}:(t,\phi)\mapsto(-t,-\phi)$, which acts on the coordinates and on the tetrad at once.
It maps $(\tau,\varphi)$ onto $(\tau',\varphi')$, and hence the future slices onto the past slices, and, by \eqn{C2}, the Kinnersley tetrad onto the dagger tetrad (\fig{F:dagger}).
Using the dagger tetrad with the opposite value of the tetrad parameter, $\kappa=-1$, is therefore the \pfr{} regularization of the time-reversed problem.
Equivalently, it is the construction of \sec{s3} carried out in the time-reversed coordinates $(t',\phi')=(-t,-\phi)$, in which the dagger tetrad is the Kinnersley tetrad.
If, instead, the dagger tetrad with $\kappa=-1$ is combined with \qnm{} boundary conditions, the tetrad is singular on the horizon that the slices cross, the $s$-dependent exponents at $\mathcal{H}^+$ and $\mathscr{I}^+$ do not cancel, and the field is not regular.
Conversely, no choice of tetrad makes a \qnm{} regular on $\mathcal{H}^-$.
There it grows as $e^{-i(\omega-m\Omega_{r_+})v}$ with $v\rightarrow-\infty$, an $s$-independent divergence that the tetrad, which contributes only powers of $\Delta$, cannot remove.
In this sense, the gauge block fixes \emph{which} slices are used, and the tetrad block fixes \emph{which horizon} the tetrad must be regular on.
The two choices are consistent only in the pairs of \ctbl{T:dagger}.
\par This structure matches the future and past hyperboloidal foliations used to study bilinear products and \qnm{} orthogonality~\cite{Minucci:2026dgo} (see also Ref.~\cite{GHSS2023}).
In Schwarzschild, the left column of \ctbl{T:dagger} reproduces their future hyperboloidal coordinates.
\Eqn{eq:H_Schw} is $dH/dr$, with $H=\lambda_0\bar H$ and $\bar H$ their minimal-gauge height function.
The right column, with $(t',\phi')=(-t,-\phi)$, reproduces their past hyperboloidal coordinates (Eq.~(48) of Ref.~\cite{Minucci:2026dgo}), $t=-\lambda_0(\check\tau-\bar H)$, $\phi=-\check\phi$, which regularize anti-\qnm{}s.
Here $\lambda_0$ is a constant length scale, $\bar H$ the dimensionless minimal-gauge height function (\apx{App:hyp}), and $(\check\tau,\check\phi)$ the past hyperboloidal time and angle.
The operator $\mathcal{J}$ of Ref.~\cite{Minucci:2026dgo}, which maps \qnm{s} to anti-\qnm{s}, is the coordinate pullback $\mathsf{T}$.
For the scalar field of Ref.~\cite{Minucci:2026dgo}, $\mathcal{J}$ acts only on the coordinates $(t,\phi)$.
For spin-weighted fields, it also acts on the tetrad, and \eqn{C4} gives
\begin{align}
\label{C6}
\left(\mathcal{J}\psi_{-s}\right)(x) \; = \; \adj{\psi}_s(\mathsf{T}x) \; = \; \left(\frac{\Delta}{2}\right)^{-s}\psi_{-s}(\mathsf{T}x) \; ,
\end{align}
so that $\mathcal{J}$ maps the spin-$(-s)$ field to a spin-$s$ field.
This agrees with the operator $\mathcal{J}$ defined for the \tk{} equation in Ref.~\cite{GHSS2023} (their Eqs.~(36) and (39)), which also maps the Kinnersley tetrad onto \eqn{C2}.
In the language of \ctbl{T:dagger}, $\mathcal{J}$ maps a \qnm{} on future slices with a tetrad regular on $\mathcal{H}^+$ to an anti-\qnm{} on past slices with a tetrad regular on $\mathcal{H}^-$.
\par The counting of \apx{app:GeometricRegularity} also explains why the bilinear products of Ref.~\cite{Minucci:2026dgo} diverge on any single foliation.
Those products pair a \qnm{} with the $\mathcal{J}$-image of another \qnm{}, \textit{i.e.}, with an anti-\qnm{}.
Regularizing both entries at once would require imposing the \qnm{} and the anti-\qnm{} boundary conditions at the same boundary points.
Since the two sets of conditions have opposite $\omega$- and $m$-dependent exponents, the gauge block would require both $\alpha^{(z)}_k$ and $-\alpha^{(z)}_k$, which is inconsistent unless $\omega=m=0$.
For $s\neq0$, the tetrad block would likewise require both $\kappa=+1$ and $\kappa=-1$.
The pair is therefore not geometrically regular in the sense of \cdefn{d1}.
The divergent factor $e^{-2i\lambda_0\omega\bar H}=e^{-2i\omega H}$ found in Ref.~\cite{Minucci:2026dgo} is the ratio of the \pfr{} gauge factors of \eqn{F6} for the two columns of \ctbl{T:dagger}, which in Kerr is $e^{-2i\int(\omega h_t-m\,h_\phi)\,dr}$ and reduces to $e^{-2i\omega\int h_t\,dr}$ in Schwarzschild, where $h_\phi=0$.
In this sense, the divergence of \qnm{} bilinear products is a structural feature rather than a defect of the coordinates, in agreement with Ref.~\cite{Minucci:2026dgo}.
\par The argument uses only two ingredients: that the \qnm{} and anti-\qnm{} problems are exchanged by the time-reversal isometry $\mathsf{T}$, which flips the sign of the part of every exponent that depends on $\omega$ and $m$, and that the residues of the height-function derivatives at the boundary points are fixed by the boundary conditions.
Both hold for every spacetime of \apx{app:Survey}, all of which carry a boundary condition at the event horizon.
Near any horizon $r_h$ at which the horizon function has a simple root, the radial equation has the two exponents $i k_h$ and $-s-ik_h$, with $k_h$ linear in $\omega$ and $m$ and proportional to $1/\varkappa_{r_h}$, and the \qnm{} and anti-\qnm{} conditions select opposite ones.
The two problems therefore require opposite residues at the same boundary points, and, for $s\neq0$, opposite tetrad parameters.
The free residues of weakly regular fields sit at points without boundary conditions and cannot help.
We have checked this explicitly for Schwarzschild--de~Sitter, where the \tk{}-type radial equation has exponents $i\omega\,\mathrm{Res}_{r_h}(dr_*/dr)$ and $-s-i\omega\,\mathrm{Res}_{r_h}(dr_*/dr)$ at both $r_+$ and $r_c$.
There, \qnm{s} require $(\alpha^{(t)}_+,\kappa_+)=(\mathrm{Res}_{r_+}(dr_*/dr),-1)$ and $(\alpha^{(t)}_c,\kappa_c)=(-\mathrm{Res}_{r_c}(dr_*/dr),+1)$, and anti-\qnm{s} the opposite signs.
The obstruction is therefore generic for the spacetimes of this paper.
Whether it extends to backgrounds without a time-reversal isometry, or to bilinear forms that do not pair a \qnm{} with an anti-\qnm{}, is left open.

\section{Geometric regularity}
\label{app:GeometricRegularity}
\par 
This appendix supplies the details for \sec{s2}.
It gives a criterion for whether \eqn{p1} is geometrically regular~(\cdefn{d1}) that relies only on counting degrees of freedom and does not require constructing a regularizing gauge and tetrad explicitly.
\smallskip
\bpar{Counting quantities:} Let \eqn{p1} be given, together with its singular point set, $\mathcal{S}_N$~(\ceqn{p2}), and let the spacetime have continuous symmetries with symmetry-adapted coordinates $z$~(\ceqn{p15a}), and the field satisfy the \qnm{} boundary conditions described in \sec{s2}.
We introduce the non-negative integers used to count degrees of freedom as they are needed, beginning with those that characterize $\mathcal{S}_N$.
\begin{definition}[Singular-point counts: $n_r$, $n_i$]
    \label{d:sing}
    Let $N=|\mathcal{S}_N|$ be the total number of singular points of \eqn{p1}, of which $n_r$ are regular and $n_i$ are irregular, so that $N=n_r+n_i$.
    We write $n_r=n_r^{(F)}+n_r^{(\infty)}$ and $n_i=n_i^{(F)}+n_i^{(\infty)}$, where $n_r^{(F)}$ and $n_i^{(F)}$ are the numbers of regular and irregular singular points at finite coordinate locations, and $n_r^{(\infty)}$ and $n_i^{(\infty)}$ are the numbers at non-finite coordinate locations.
    Apparent singular points, at which the exponents are mode-independent integers and no logarithms appear, carry no gauge or tetrad parameter and are not counted in $N$ (\sec{s4a}).
\end{definition}
Since \sec{s2} allows at most one irregular singular point, $r_0$, with $r_1,\dots,r_{N-1}$ all regular~(\ceqn{p2}), $n_i^{(F)}=0$.
Further, for the black hole problems considered here, $r_0$ is the point at infinity, which is either regular or irregular, so that $n_r^{(\infty)}+n_i^{(\infty)}=1$ and the finite regular singular points are $r_1,\dots,r_{N-1}$, with $n_r^{(F)}=N-1$.
For Kerr, $N=3$, $n_r=n_r^{(F)}=2$ (\textit{i.e.}, $r_\pm$), $n_r^{(\infty)}=0$ and $n_i=n_i^{(\infty)}=1$.
\smallskip
\bpar{General scaling exponents:} Generalizing the Frobenius form of \eqn{F5}, which also covers the gauge and tetrad factors of \eqnsa{F6}{F14}, the scaling function of \eqn{p3} may be written, for the full singular structure of \eqn{p1}, as
\begin{align}
    \label{D1}
    \eta(r) \; = \; e^{\beta_0 (r-r_0)} \, \prod_{j=1}^{N-1} \, (r-r_j)^{\beta_j} \; ,
\end{align}
where the exponents $\beta_j$, $j=0,\dots,N-1$, absorb the gauge parameters $\alpha^{(z)}_k$, the physical length scales in $\mathcal{S}_N$, and, if applicable, tetrad parameters, $\kappa_k$~(\ceqn{F14}).
\Eqn{D1} is an example, adapted to the singular structure of \sec{s2}, rather than the most general form of $\eta(r)$.
If, for instance, a finite singular point $r_j$ is irregular, then $\eta(r)$ acquires an additional factor of the form $e^{\beta'_j/(r-r_j)^{\varrho}}$, where $\varrho$ is the rank of $r_j$, and $\beta'_j$ is an additional exponent to be treated in the same way as $\beta_0$.
The arguments below apply to such scalings, provided the gauge and tetrad transformations contain corresponding terms, \textit{e.g.}, higher-order poles in the height-function derivatives~(\ceqn{p15b}).
\begin{definition}[Mode-number counts: $n_\gamma{,}n_\kappa{,}n_m$]
    \label{d:modes}
    Let $n_\gamma$ be the number of continuous spacetime symmetries used to define \pfr{}'s gauge transformation~(\ceqn{p15a}), \textit{i.e.}, the number of symmetry-adapted coordinates $z$, and let $n_\kappa$ be the number of independent tetrad-related mode numbers upon which the field depends (\textit{e.g.}, spin and boost weight).
    The number of mode numbers appearing in \eqn{p1} is then
    \begin{align}
        \label{D2}
        n_m \; = \; n_\gamma \, + \, n_\kappa \; .
    \end{align}
\end{definition}
\Eqn{D2} follows because each symmetry-adapted coordinate contributes one mode number conjugate to its Killing vector (\textit{e.g.}, $\omega$ and $m$, conjugate to $\partial_t$ and $\partial_\phi$ for Kerr), in addition to the $n_\kappa$ mode numbers already carried by the tetrad.
\par We assume, as holds for \tk{}'s equation~(\textit{cf.}~\ceqn{Ks}), that the Frobenius indicial equation is at most linear in the field's mode numbers.
The separation constant, $A_\omega$ in Kerr, also depends on the mode, but it does not enter the exponents at the boundary points, and so does not count among the $\nu_p$ below.
In every radial equation of this paper, it multiplies a term of $q$ in \eqn{p1} that has at most a simple pole at each root of the horizon function and falls off at least as $r^{-2}$ at large $r$.
For Kerr, this term is $-A_\omega/\Delta$, once $A_\omega R_s$ is moved to the left of \eqn{eq:RadialTeuk_BL}.
At a horizon, a regular singular point, the indicial equation involves only the coefficient of the double pole of $q$, so the separation constant drops out.
At an irregular point at infinity of rank one, solutions behave as $e^{\gamma r}r^{\epsilon}$, where $\gamma$ is fixed by the large-$r$ limit of $q$ and $\epsilon$ by its $r^{-1}$ term, so the separation constant, which first appears at order $r^{-2}$, enters neither.
At a regular singular point at infinity, as in anti-de~Sitter, the exponents depend on the limit of $r^2q$, to which the separation constant does not contribute, so they depend only on $s$ and on the mass of the field.
The same holds for the cosmological horizon and for the higher-dimensional equations, where the separation constant plays the role of the angular-momentum barrier.
Since \sec{s2} restricts gauge and tetrad choices to those that are independent of the mode numbers, each $\beta_j$ is an affine function of the $n_m$ mode numbers, $\nu_p$,
\begin{align}
    \label{D3}
    \beta_j \; = \; C_{0j} \, + \, \sum_{p=1}^{n_m} \, C_{pj} \, \nu_p \; , \qquad j=0,\dots,N-1 \;,
\end{align}
where, \textit{e.g.}, $\nu_p\in\{s,\omega,m\}$ for the Kerr application of \sec{s3}~(\textit{cf.}~\ceqn{Ks}), and the constants $C_{pj}$ depend on the gauge and tetrad parameters together with the elements of $\mathcal{S}_N$.
\par Irregular singular points generically arise by confluence, in which two or more regular singular points coalesce.
For example, the confluent, doubly confluent, biconfluent and triconfluent Heun equations all follow from Heun's equation in this way~\cite{ronveaux1995heun}.
Equations with more than one irregular singular point, such as the doubly confluent Heun equation, are therefore not exceptional, and the restriction of \sec{s2} to at most one irregular singular point is made for convenience.
Provided \eqn{D3} continues to hold, we expect the counting below to extend to such equations, with the exponential rate at each irregular singular point treated in the same way as $\beta_0$.
\smallskip
\bpar{Degree-of-freedom counting:} By \cdefn{d1}, \eqn{p1} is geometrically regular if and only if there exists a choice of gauge and tetrad parameters for which $\eta(r)$~(\ceqn{D1}) is always regular, \textit{i.e.}, regular for arbitrary mode numbers.
Given \eqn{D3}, this amounts to demanding that the coefficients $C_{pj}$, $p=1,\dots,n_m$, vanish at every singular point subject to a genuine physical boundary condition.
The remaining, mode-number-independent piece, $C_{0j}$, is then free to be fixed by that boundary condition (or, if no boundary condition is imposed at $r_j$, left unconstrained, as occurs at the Kerr inner horizon, \textit{cf.}\ the discussion following \ceqn{Ks}).
\begin{definition}[Boundary-condition counts: $n_b$]
    \label{d:bcs}
    Let $n_b=n_b^{(F)}+n_b^{(\infty)}$ be the number of the field's physical (asymptotic) boundary conditions, where $n_b^{(F)}$ counts those imposed at finite regular singular points (\textit{e.g.}, event and cosmological horizons), and $n_b^{(\infty)}\in\{0,1\}$ counts one imposed at $r_0$ (\textit{e.g.}, outgoing radiation, or a condition at an AdS boundary).
\end{definition}
\par A boundary condition at a finite point $r_j$ fixes one exponent, $\beta_j$.
A boundary condition at $r_0$ fixes the net power of $\eta$ as $r\rightarrow\infty$, \textit{i.e.}, $\sum_{k=1}^{N-1} \beta_k$, and, if $r_0$ is irregular, also the exponential rate $\beta_0$ (\textit{cf.} $\mathcal{K}_1$ and $\mathcal{K}_2$ in \ceqn{Ks}).
Since $\beta_0$ is set at leading order in $1/r$, it depends only on the $n_\gamma$ gauge mode numbers.
There are therefore
\begin{align}
    \label{D4}
    n_c \; = \; n_m \, n_b^{(F)} \, + \, n_b^{(\infty)} \left( n_m + n_i^{(\infty)} \, n_\gamma \right)
\end{align}
possible independent coefficients $C_{pj}$, with $j$ ranging over the boundary points, whose vanishing imposes $n_c$ nontrivial algebraic constraints on the gauge and tetrad parameters.
\begin{definition}[Parameter count: $n_p$]
    \label{d:params}
    Let $n_p$ be the number of independent gauge and tetrad parameters available to \pfr{},
    \begin{align}
        \label{D5}        n_p \; = \; n_\gamma \, \left( n_r^{(F)} + n_i^{(\infty)} \right) \, + \, n_\kappa \, n_r^{(F)} \; .
    \end{align}
\end{definition}
\Eqn{D5} follows because each of the $n_\gamma$ height-function derivatives~(\ceqn{p15b}) contributes the residues $\alpha^{(z)}_k$, $k=1,\dots,N-1$, one for each of the $n_r^{(F)}$ finite regular singular points, together with the constant term $\alpha^{(z)}_0$ when $r_0$ is irregular.
If $r_0$ is regular, the term $\alpha^{(z)}_0\,r$ in \eqn{F3} would make it irregular, so $\alpha^{(z)}_0$ is absent (\textit{cf.} \sec{s4c}).
The tetrad transformation contributes one parameter, $\kappa_k$ of \eqn{F14}, per tetrad-related mode number and finite regular singular point.
For the Kerr application of \sec{s3}, $n_r^{(F)}=2$, $n_i^{(\infty)}=1$, $n_b^{(F)}=1$ (the event horizon, but not the inner horizon), $n_b^{(\infty)}=1$ and $n_m=3$, so that $n_p=8$ (namely $\alpha^{(t)}_0$, $\alpha^{(t)}_\pm$, $\alpha^{(\phi)}_0$, $\alpha^{(\phi)}_\pm$, $\kappa_+$ and $\kappa_-$) and $n_c=3+5=8$.
These eight constraints have rank eight (\ceqn{kerr-constraints}), and the tetrad block is solved below.
With a single tetrad parameter, $\kappa_+=\kappa_-=\kappa$, the two $s$-constraints would coincide, and the eight constraints would have rank seven for seven unknowns.
\smallskip
\par Whether these $n_c$ constraints can be solved therefore depends on the structure of the system, not on comparing $n_c$ with $n_p$ alone.
\textit{Constraints may be redundant}, as for Kerr with a single tetrad parameter, or inconsistent. 
\par Each mode number couples to a single class of parameters.
A \textit{gauge mode number} $\nu_z$, conjugate to $z$, enters only through the height-function derivative, $h_z$, and so only through the $\alpha^{(z)}_k$ of $h_z$, while a \textit{tetrad mode number} enters only through the tetrad parameters, $\kappa_k$. 
The constraints therefore decouple into $n_\gamma$ \textit{gauge blocks} and one \textit{tetrad block}, which may be solved separately.
\ipar{Gauge blocks:} For each $z$, three statements hold.
($i$) Each finite boundary point $r_j$ fixes $\alpha^{(z)}_j$ alone.
($ii$) If $n_b^{(\infty)}=n_i^{(\infty)}=1$, the rate $\beta_0$ fixes $\alpha^{(z)}_0$.
($iii$) If $n_b^{(\infty)}=1$, the power at $r_0$ fixes the sum $\sum_{k=1}^{N-1}\alpha^{(z)}_k$, which is met by the parameters of finite points without boundary conditions, provided $n_r^{(F)}>n_b^{(F)}$ (for Kerr, by $r_-$).
When the block is consistent, its number of free parameters is
\begin{align}
    \label{D6}
    n^{\mathrm{(free)}}_{\gamma}  =  n_r^{(F)}  +  n_i^{(\infty)}  -  n_b^{(F)}  -  n_b^{(\infty)} \left( 1 + n_i^{(\infty)} \right) \; .
\end{align}
\ipar{Tetrad block:} With the per-point tetrad parameters of \eqn{F14}, the tetrad block has the structure of a gauge block without $\alpha_0$, with $\kappa_k$ in place of $\alpha^{(z)}_k$.
Let $e_j$ be the coefficient of the spin weight, $s$, in the \BL{} exponent at boundary point $j$.
Then ($i$) each finite boundary point $r_j$ fixes $\kappa_j$ alone, and ($ii$) if $n_b^{(\infty)}=1$, the power at $r_0$ fixes the sum of the $\kappa_k$ over all finite regular singular points:
\begin{align}
    \label{D7}
    \begin{aligned}
    e_j \, + \, \tfrac{1}{2}\left(1-\kappa_j\right) \; &= \; 0 \quad (r_j \text{ finite}) \; ,
    \\
    e_0 \, + \, \tfrac{1}{2}\sum_{k=1}^{N-1}\left(1-\kappa_k\right) \; &= \; 0 \quad (r_0) \; .
    \end{aligned}
\end{align}
The tetrad block is consistent if and only if every exponent kept at $r_0$ has the same $e_0$ (as for the two exponents at an AdS boundary, $-2(s+1)$ and $-(2s+1)$), and the condition at $r_0$ can be met: either $n_r^{(F)}>n_b^{(F)}$, or it holds automatically, $e_0=\sum_j e_j$.
For Kerr, $(e_+,e_0)=(-1,-2)$ gives $\kappa_+=-1$ and $\kappa_++\kappa_-=-2$, hence $\kappa_+=\kappa_-=-1$, and the boost function is $\lambda=\Delta$, as in \sec{s3}.
The uniform choice $\kappa_k=\kappa$ for all $k$, $\lambda(r)=\big[\prod_{k=1}^{N-1}(r-r_k)\big]^{(1-\kappa)/2}$, is consistent only if $(e_j)$ is proportional to the number of factors $(r-r_k)$ acting at each boundary point.
This fails for spin-$s$ fields with a cosmological horizon, where $e_c=0$ although $(r-r_c)$ is a factor of the horizon function, and with an AdS boundary, where $e_0=-2$ although the horizon function has four factors.
When consistent, the tetrad block has
\begin{align}
    \label{D8}
    n^{\mathrm{(free)}}_\kappa \; = \; n_\kappa\left(n_r^{(F)} - n_b^{(F)} - n_b^{(\infty)}\right)
\end{align}
free parameters.
A simple choice for any that remain is to boost only along the black hole factor of the horizon function.
This sets $\kappa_k=\kappa_+$ at the black hole horizons (the inner and outer horizons, as for Kerr's $\Delta$) and $\kappa_k=1$ at the remaining points, so that the boost function is $(r-r_+)(r-r_-)$, or $r(r-r_+)$ when $r_-$ is absent, rather than the full horizon function.
The total number of free parameters is
\begin{align}
    \label{D9}
    n^{\mathrm{(free)}} \; = \; n_\gamma \, n^{\mathrm{(free)}}_{\gamma} \, + \, n^{\mathrm{(free)}}_\kappa \; .
\end{align}
\begin{definition}[Strong geometric regularity]
    \label{d2}
    A field satisfying the assumptions of \cdefn{d1}, \textit{i.e.}, a solution, $\psi=\eta f$, of a linear differential equation in one variable, is said to be \textbf{strongly geometrically regular} if and only if every block is consistent and
    \begin{align}
        \label{D10}
        n^{\mathrm{(free)}} \; = \; 0 \; ,
    \end{align}
    \textit{i.e.}, using \eqn{D6}, for a field with $n^{\mathrm{(free)}}_\kappa=0$,
    \begin{align}
        \label{D11}
        n_r^{(F)} \, + \, n_i^{(\infty)} \; = \; n_b^{(F)} \, + \, n_b^{(\infty)} \left( 1 + n_i^{(\infty)} \right) \; .
    \end{align}
\end{definition}
Here, as elsewhere, the solution is unique within the \pfr{} class (\sec{s2}), but regularizing gauges outside the class, such as radial fixing for Kerr, are not excluded.
\begin{definition}[Weak geometric regularity]
    \label{d3}
    A field is said to be \textbf{weakly geometrically regular} if every block is consistent but $n^{\mathrm{(free)}}>0$, so that some gauge or tetrad parameters remain free.
\end{definition}
\Eqn{D10} (equivalently \ceqn{D11}) is the promised degree-of-freedom criterion.
Whenever it holds, the constraints derived from \ceqn{D3} determine the $n_p$ gauge and tetrad parameters uniquely, and \eqn{p1} is geometrically regular without further work.
For Kerr, $n_r+n_i=3=n_b^{(F)}+2$.
The single finite point without a boundary condition, $r_-$, absorbs the condition on the power at infinity, and \eqn{Ks} is solved uniquely, as in \eqn{reg_alphas}.
If a block is inconsistent (the exponents at $r_0$ have different $s$-coefficients, or $n_r^{(F)}=n_b^{(F)}$ with condition ($iii$), or the condition at $r_0$ in \eqn{D7} is violated), the field is not geometrically regular with \pfr{}-type gauge and tetrad choices.
\par For reference, the counting quantities introduced in this appendix are collected in \ctbl{T:counting}.
\begin{table}[!htb]
    \centering
    \small
    \renewcommand{\arraystretch}{1.2}
    \begin{tabularx}{\columnwidth}{@{}l X l@{}}
        \hline\hline
        Symbol & Meaning & Definition \\
        \hline
        $N$ & singular points of \eqn{p1}, $N=n_r+n_i$ & \ceqn{p2} \\
        $n_r^{(F)}$, $n_r^{(\infty)}$ & regular singular points at finite and non-finite locations & \cdefn{d:sing} \\
        $n_i^{(F)}$, $n_i^{(\infty)}$ & irregular singular points at finite and non-finite locations & \cdefn{d:sing} \\
        $n_\gamma$, $n_\kappa$, $n_m$ & symmetry-adapted coordinates, tetrad-related mode numbers, and all mode numbers & \ceqn{D2} \\
        $n_b^{(F)}$, $n_b^{(\infty)}$ & boundary conditions at finite points and at $r_0$ & \cdefn{d:bcs} \\
        $n_c$ & constraints on the gauge and tetrad parameters & \ceqn{D4} \\
        $n_p$ & gauge and tetrad parameters & \ceqn{D5} \\
        $n^{(\mathrm{free})}_\gamma$, $n^{(\mathrm{free})}_\kappa$ & free parameters per gauge block and in the tetrad block & \eqnsa{D6}{D8} \\
        $n^{(\mathrm{free})}$ & total number of free parameters & \ceqn{D9} \\
        \hline\hline
    \end{tabularx}
    \caption{Counting quantities used to determine whether \eqn{p1} is geometrically regular.}
    \label{T:counting}
\end{table}
\FloatBarrier

\section{Survey of black hole spacetimes}
\label{app:Survey}
\par This appendix collects the results of the survey summarized in \sec{s4c}.
We performed Steps~1--6 of \pfr{} symbolically for each spacetime, keeping the horizon radii as independent parameters, and checked the resulting gauge and tetrad on the transformed radial equation and, in the \tk{}-type cases, also against the complete master equation.
The slices were tested for spacelike character in a separate check (\ctbl{T:summary}).
The metrics and field equations are taken from Refs.~\cite{Kerr:1963ud,Teukolsky:1973ha} (Kerr), \cite{Bini:2003sy,Frolov:2017kze} (Kerr--Taub--NUT), \cite{Sen:1992ua,Bernard:2016wqo} (Kerr--Sen), \cite{Reissner:1916cle,DudleyFinley:1979} (Reissner--Nordstr\"om), \cite{Carter:1968ks,Suzuki:1998vy} (Kerr--de~Sitter), \cite{Kottler:1918cxc,Cardoso:2003sw,Cardoso:2017soq} (Schwarzschild-- and Reissner--Nordstr\"om--de~Sitter), \cite{Hawking:1998kw,Dias:2013sdc,Horowitz:1999jd} (Kerr-- and Schwarzschild--anti-de~Sitter), \cite{Banados:1992wn,Cardoso:2001hn,Birmingham:2001pj} (BTZ), and \cite{Myers:1986un,Frolov:2002xf,Emparan:2008eg} (Myers--Perry and Tangherlini).
For their \qnm{s}, see also Refs.~\cite{Berti:2009kk,Lin:2017oag,Xavier:2026era,Hatsuda:2020sbn,Hintz:KN,Cardoso:2004hs,Warnick:2013hba,Holzegel:2013kna,Konoplya:2003ii,Kodama:2003jz,Li:2023wog,Huang:2025wom}.
The charged cases use the Dudley--Finley approximation of \sec{s4a}.
\par Table~\ref{T:survey-sing} lists the singular structure of each radial equation.
Table~\ref{T:survey-count} gives the counting of \apx{app:GeometricRegularity} together with the rank of the explicit system of constraints, and \ctbl{T:survey-gauge} the regularizing gauge and tetrad.
In the weakly regular cases, we fix the free parameters with the \textit{zero-residue choice}, which retains in the height-function derivatives only the residues imposed by the boundary conditions.
Residues at points that carry no boundary condition vanish, the one exception being a compensating residue needed to correct the power law at infinity.
We place it at $r_-$, or at $r=0$ if there is no $r_-$.
For the tetrad, $\kappa_k=-1$ on the black hole factor of the horizon function, and $\kappa_k=1$ on every other factor.
Figures~\ref{F:survey-all} and \ref{F:survey-70} show the resulting slices for all twelve spacetimes, near and away from extremality.
\begin{table*}[t]
    \centering
    \small
    \renewcommand{\arraystretch}{1.2}
    \begin{tabular}{@{}l l l l l@{}}
        \hline\hline
        Spacetime & Field & Horizon function & Finite regular singular points & $r\rightarrow\infty$ \\
        \hline
        Kerr & $s$ & $\Delta=r^2-2Mr+a^2$ & $r_+$ (in), $r_-$ & irregular (out) \\
        Kerr--Taub--NUT & $s$ & $\Delta=r^2-2Mr+a^2-n_{\mathrm{NUT}}^2$ & $r_+$ (in), $r_-$ & irregular (out) \\
        Kerr--Sen & $0$ & $\Delta=r^2+2(b-M)r+a^2$ & $r_+$ (in), $r_-$ & irregular (out) \\
        Reissner--Nordstr\"om & $s$ & $\Delta=r^2-2Mr+Q^2$ & $r_+$ (in), $r_-$ & irregular (out) \\
        Kerr--de~Sitter & $s$ & $\Delta_r=(r^2+a^2)(1-\Lambda r^2/3)-2Mr$ & $r_+$ (in), $r_c$ (out), $r_-$, $r_n$ & regular \\
        Schwarzschild--de~Sitter & $s$ & $\Delta_r=r^2-2Mr-\Lambda r^4/3$ & $r_+$ (in), $r_c$ (out), $0$, $r_n$ & regular \\
        Reissner--Nordstr\"om--de~Sitter & $s$ & $\Delta_r=r^2-2Mr+Q^2-\Lambda r^4/3$ & $r_+$ (in), $r_c$ (out), $r_-$, $r_n$ & regular \\
        Kerr--anti-de~Sitter & $s$ & $\Delta_r=(r^2+a^2)(1+r^2/\ell_{\mathrm{AdS}}^2)-2Mr$ & $r_+$ (in), $r_-$, $r_3$, $r_4$ & regular (AdS) \\
        Schwarzschild--anti-de~Sitter & $s$ & $\Delta_r=r^2-2Mr+r^4/\ell_{\mathrm{AdS}}^2$ & $r_+$ (in), $0$, $r_3$, $r_4$ & regular (AdS) \\
        BTZ & $0$ (mass $m_{\mathrm{f}}$) & $N^2=(r^2-r_+^2)(r^2-r_-^2)/(\ell_{\mathrm{AdS}}^2r^2)$ & $r_+$ (in), $r_-$, $-r_+$, $-r_-$, $0$ & regular (AdS) \\
        Myers--Perry (5D) & $0$ & $\Pi-\mu_{\mathrm{MP}} r^2=(r^2-r_+^2)(r^2-r_-^2)$ & $r_+$ (in), $r_-$, $-r_+$, $-r_-$, $0$ & irregular (out) \\
        Tangherlini (5D) & $0$ & $r^2-r_+^2$ & $r_+$ (in), $-r_+$, $0$ & irregular (out) \\
        \hline\hline
    \end{tabular}
    \caption{Singular points of the radial equations in the survey.
    The horizon function is the metric function that vanishes at each horizon radius.
    Fields are of \tk{} type, with symbolic spin weight $s$, or scalar ($s=0$).
    All finite singular points are regular singular points.
    The \qnm{} boundary conditions are imposed where ``(in)'' or ``(out)'' appears: ingoing at the event horizon $r_+$, and outgoing at the cosmological horizon $r_c$ and at a rank-one irregular point at infinity; unlabeled points have no boundary condition.
    At an anti-de~Sitter boundary, Dirichlet or Robin conditions allow either exponent, and $n_b^{(\infty)}=1$.
    Here $\Lambda$ is the cosmological constant, $b$ the Kerr--Sen dilaton charge parameter in the Einstein frame (for Myers--Perry, $b$ is the second spin), $n_{\mathrm{NUT}}$ the NUT charge, $\ell_{\mathrm{AdS}}$ the anti-de~Sitter radius, $m_{\mathrm{f}}$ the BTZ scalar-field mass, $\mu_{\mathrm{MP}}$ the Myers--Perry mass parameter, $N^2$ the BTZ lapse function, $r_-$ the inner horizon, $r_n$ and $r_{3,4}$ the negative root and the complex-conjugate pair of roots of $\Delta_r$, $\Pi=(r^2+a^2)(r^2+b^2)$, and $-r_\pm$ the mirrored horizon-function roots in three and five dimensions.}
    \label{T:survey-sing}
\end{table*}
\begin{table*}[t]
    \centering
    \small
    \renewcommand{\arraystretch}{1.2}
    \begin{tabular}{@{}l c c c c c c c c c l@{}}
        \hline\hline
        Spacetime & $n_\gamma$ & $n_\kappa$ & $n_r^{(F)}$ & $n_i^{(\infty)}$ & $n_b^{(F)}$ & $n_b^{(\infty)}$ & $n_p$ & rank & $n^{(\mathrm{free})}$ & Geometric regularity \\
        \hline
        Kerr & 2 & 1 & 2 & 1 & 1 & 1 & 8 & 8 & 0 & strong \\
        Kerr--Taub--NUT & 2 & 1 & 2 & 1 & 1 & 1 & 8 & 8 & 0 & strong \\
        Kerr--Sen & 2 & 0 & 2 & 1 & 1 & 1 & 6 & 6 & 0 & strong \\
        Reissner--Nordstr\"om & 1 & 1 & 2 & 1 & 1 & 1 & 5 & 5 & 0 & strong \\
        Kerr--de~Sitter & 2 & 1 & 4 & 0 & 2 & 0 & 12 & 6 & $6=2\times2+2$ & weak \\
        Schwarzschild--de~Sitter & 1 & 1 & 4 & 0 & 2 & 0 & 8 & 4 & $4=2+2$ & weak \\
        Reissner--Nordstr\"om--de~Sitter & 1 & 1 & 4 & 0 & 2 & 0 & 8 & 4 & $4=2+2$ & weak \\
        Kerr--anti-de~Sitter & 2 & 1 & 4 & 0 & 1 & 1 & 12 & 6 & $6=2\times2+2$ & weak \\
        Schwarzschild--anti-de~Sitter & 1 & 1 & 4 & 0 & 1 & 1 & 8 & 4 & $4=2+2$ & weak \\
        BTZ & 2 & 0 & 5 & 0 & 1 & 1 & 10 & 4 & $6=2\times3$ & weak \\
        Myers--Perry (5D) & 3 & 0 & 5 & 1 & 1 & 1 & 18 & 9 & $9=3\times3$ & weak \\
        Tangherlini (5D) & 1 & 0 & 3 & 1 & 1 & 1 & 4 & 3 & $1$ & weak \\
        \hline\hline
    \end{tabular}
    \caption{The counting of \apx{app:GeometricRegularity} applied to each spacetime of the survey.
    Here $n_p$ is the parameter count of \eqn{D5}, and $n^{(\mathrm{free})}=n_\gamma n^{(\mathrm{free})}_\gamma+n^{(\mathrm{free})}_\kappa$ is \eqn{D9}, split into its gauge and tetrad contributions.
    For every spacetime, each block is consistent, and $n_p-n^{(\mathrm{free})}$ coincides with the rank of the explicit constraint system.}
    \label{T:survey-count}
\end{table*}
\begin{table*}[t]
    \centering
    \small
    \renewcommand{\arraystretch}{1.25}
    \begin{tabular}{@{}l c l l l@{}}
        \hline\hline
        Spacetime & $\alpha^{(t)}_0$ & Further residues of $h_t$ & Further residues of $h_\phi$ & $\kappa_k=-1$ at ($\lambda$) \\
        \hline
        Kerr & $-1$ & $r_-$: $-2M-1/(2\varkappa_{r_+})$ & $r_-$: $-\Omega_{r_+}/(2\varkappa_{r_+})$ & $r_+$, $r_-$ \;\; ($\Delta$) \\
        Kerr--Taub--NUT & $-1$ & $r_-$: $-2M-1/(2\varkappa_{r_+})$ & $r_-$: $-\Omega_{r_+}/(2\varkappa_{r_+})$ & $r_+$, $r_-$ \;\; ($\Delta$) \\
        Kerr--Sen & $-1$ & $r_-$: $-2M-1/(2\varkappa_{r_+})$ & $r_-$: $-\Omega_{r_+}/(2\varkappa_{r_+})$ & --- \\
        Reissner--Nordstr\"om & $-1$ & $r_-$: $-2M-1/(2\varkappa_{r_+})$ & --- & $r_+$, $r_-$ \;\; ($\Delta$) \\
        Kerr--de~Sitter & --- & $r_c$: $1/(2\varkappa_{r_c})$ & $r_c$: $\Omega_{r_c}/(2\varkappa_{r_c})$ & $r_+$, $r_-$ \;\; ($(r-r_+)(r-r_-)$) \\
        Schwarzschild--de~Sitter & --- & $r_c$: $1/(2\varkappa_{r_c})$ & --- & $r_+$, $0$ \;\; ($r(r-r_+)$) \\
        Reissner--Nordstr\"om--de~Sitter & --- & $r_c$: $1/(2\varkappa_{r_c})$ & --- & $r_+$, $r_-$ \;\; ($(r-r_+)(r-r_-)$) \\
        Kerr--anti-de~Sitter & --- & $r_-$: $-1/(2\varkappa_{r_+})$ & $r_-$: $-\Omega_{r_+}/(2\varkappa_{r_+})$ & $r_+$, $r_-$ \;\; ($(r-r_+)(r-r_-)$) \\
        Schwarzschild--anti-de~Sitter & --- & $0$: $-1/(2\varkappa_{r_+})$ & --- & $r_+$, $0$ \;\; ($r(r-r_+)$) \\
        BTZ & --- & $r_-$: $-1/(2\varkappa_{r_+})$ & $r_-$: $-\Omega_{r_+}/(2\varkappa_{r_+})$ & --- \\
        Myers--Perry (5D) & $-1$ & $r_-$: $-1/(2\varkappa_{r_+})$ & $r_-$: $-\Omega^{(i)}_{r_+}/(2\varkappa_{r_+})$ & --- \\
        Tangherlini (5D) & $-1$ & $0$: $-1/(2\varkappa_{r_+})$ & --- & --- \\
        \hline\hline
    \end{tabular}
    \caption{Regularizing gauge and tetrad for each spacetime of the survey, in the zero-residue choice defined in the text.
    For all spacetimes, $h_t$ has residue $1/(2\varkappa_{r_+})$ at the event horizon and each azimuthal height-function derivative has residue $\Omega_{r_+}/(2\varkappa_{r_+})$, with $\varkappa_{r_+}$ and $\Omega_{r_+}$ the surface gravity and angular velocity of the event horizon; listed are the constant term $\alpha^{(t)}_0$ (``---'' if infinity is a regular point, so that there is no $\alpha_0$) and any other non-zero residues.
    Here $\varkappa_{r_c}>0$ is the magnitude of the surface gravity of the cosmological horizon.
    Myers--Perry has two azimuthal height-function derivatives, $h_{\phi_1}$ and $h_{\phi_2}$, whose angular velocities are $\Omega^{(i)}_{r_+}$, $i\in\{\phi_1,\phi_2\}$.
    The final column gives the points where $\kappa_k=-1$ (elsewhere $\kappa_k=1$), together with the boost function $\lambda$ that follows; scalar fields, which need no tetrad, are marked ``---''.}
    \label{T:survey-gauge}
\end{table*}
\subsection{Regularizing height-function derivatives}
\label{app:Survey-heights}
\par For reference, the closed-form height-function derivatives of the zero-residue choice in \ctbl{T:survey-gauge} are collected below.
Here $1/(2\varkappa_{r_+})$ and $\Omega_{r_+}/(2\varkappa_{r_+})$ are the event-horizon residues of $dr_*/dr$ and $d\phi_*/dr$, the radial and azimuthal functions that define the principal null directions of each spacetime, and $\varkappa_{r_c}>0$ and $\Omega_{r_c}$ are defined in the same way at the cosmological horizon, with $1/(2\varkappa_{r_c})=-\mathrm{Res}_{r_c}(dr_*/dr)$.
For Kerr--Taub--NUT and Kerr--Sen, as for Kerr (\eqn{heights}) and Kerr--Newman (\eqn{eq:heights_KN}),
\begin{subequations}
\label{eq:H-flat}
\begin{align}
    h_t(r) \; &= \; -1 \, + \, \frac{1}{2\varkappa_{r_+}(r-r_+)} \, - \, \frac{2M+1/(2\varkappa_{r_+})}{r-r_-} \; ,
    \\
    h_\phi(r) \; &= \; \frac{\Omega_{r_+}}{2\varkappa_{r_+}}\left(\frac{1}{r-r_+}-\frac{1}{r-r_-}\right) ,
\end{align}
\end{subequations}
with $M$ the mass and $r_\pm$ the roots of the horizon function of each spacetime (\ctbl{T:survey-sing}).
For Kerr--Taub--NUT and Kerr--Sen, these are new height-function derivatives, since we know of no earlier regularizing gauge for either spacetime.
For Kerr--, Schwarzschild-- and Reissner--Nordstr\"om--de~Sitter,
\begin{subequations}
\label{eq:H-dS}
\begin{align}
    h_t(r) \; &= \; \frac{1}{2\varkappa_{r_+}(r-r_+)} \, + \, \frac{1}{2\varkappa_{r_c}(r-r_c)} \; ,
    \\
    h_\phi(r) \; &= \; \frac{\Omega_{r_+}}{2\varkappa_{r_+}(r-r_+)} \, + \, \frac{\Omega_{r_c}}{2\varkappa_{r_c}(r-r_c)} \; ,
\end{align}
\end{subequations}
where $h_\phi$ applies only to Kerr--de~Sitter.
In the Kerr--de~Sitter case, they constitute the first closed-form regularizing gauge.
For Schwarzschild-- and Reissner--Nordstr\"om--de~Sitter, where closed-form regularizing gauges already existed, they provide new slicings.
Earlier regularizing gauges for Kerr--de~Sitter~\cite{Dyatlov:2010hq,Vasy:2010kma,Hintz:2016gwb} track the tortoise function close to each horizon and interpolate between the horizons with cut-off functions.
They differ from \eqn{eq:H-dS}.
The minimal gauges of Refs.~\cite{Sarkar:2023rhp,Destounis:2023nmb} for Schwarzschild-- and Reissner--Nordstr\"om--de~Sitter carry nonvanishing residues at $r_n$, at $r_-$ when it exists, and, in Ref.~\cite{Destounis:2023nmb}, at $r=0$, all of which vanish in the zero-residue choice.
Our gauges also differ from the minimal gauges of Ref.~\cite{Zhou:2025xta} (Schwarzschild--de~Sitter, their Eq.~(21)) and of Ref.~\cite{PanossoMacedo:2023qzp} (Reissner--Nordstr\"om--de~Sitter, their Eqs.~(164) and (165)), which, for any compactification, carry nonvanishing residues at $r_n$ and $r=0$, and also at $\rm$ in the Reissner--Nordstr\"om--de~Sitter case.
The $r_-$-residue gauge of Kerr--de~Sitter (\sec{s4c} and \fig{F:kds}) instead gives $r_-$ and $r_n$ the residues of the principal null directions, so that
\begin{subequations}
\label{eq:H-KdS-rm}
\begin{align}
    h_t(r) \; &= \; \frac{dr_*}{dr} \, - \, \frac{2\,\mathrm{Res}_{r_c}(dr_*/dr)}{r-r_c} \; ,
    \\
    h_\phi(r) \; &= \; \frac{d\phi_*}{dr} \, - \, \frac{2\,\mathrm{Res}_{r_c}(d\phi_*/dr)}{r-r_c} \; ,
\end{align}
\end{subequations}
with $dr_*/dr=\Xi\,(r^2+a^2)/\Delta_r$ and $d\phi_*/dr=\Xi\,a/\Delta_r$, where $\Xi=1+\Lambda a^2/3$ as in \sec{s4c}.
Together with \eqn{eq:H-dS} and the corner-$L$ gauge, these height-function derivatives are the first closed-form regularizing gauges for Kerr--de~Sitter.
Near each horizon, they behave as Refs.~\cite{Dyatlov:2010hq,Vasy:2010kma,Hintz:2016gwb} require, yet no cut-off functions are needed.
In the limit $a\rightarrow0$, however, they reduce to a known gauge, the Schwarzschild--de~Sitter minimal gauge of Ref.~\cite{Sarkar:2023rhp} (Eq.~(2.62) there), which also keeps the residue of $dr_*/dr$ at $r_n$ and flips its sign at $r_c$.
The corner-$L$ gauge of \sec{s4c} adds a residue at $r_-$, so that the ratio $\varsigma$ of the residues of $h_t$ and $dr_*/dr$ there, discussed below, takes Kerr's value, $2r_+/r_--1$:
\begin{align}
\label{eq:H-KdS-L}
    h_t(r) \; = \; \frac{dr_*}{dr} \, + \, \frac{1}{\varkappa_{r_c}(r-r_c)} \, - \, \frac{r_+-r_-}{\varkappa_{r_-}r_-\,(r-r_-)} \; ,
\end{align}
with $\varkappa_{r_-}>0$ the magnitude of the surface gravity of the inner horizon and $h_\phi$ as in \eqn{eq:H-KdS-rm}, which does not affect the causal character of the slices.
Its residue at $r_n$ is that of $dr_*/dr$, as in the $r_-$-residue gauge, and as $\Lambda\rightarrow0$ its residue at $r_-$ tends to that of the Kerr gauge.
For $a/M=0.995$ and $\Lambda M^2=0.03$, $\varsigma=1.86$.
The ring gauge of \sec{s4c} instead keeps $\varsigma=1$ and adds a residue at $r_n$ chosen so that $h_t(0)=0$,
\begin{align}
\label{eq:H-KdS-ring}
    h_t(r) \; = \; \frac{dr_*}{dr} \, + \, \frac{1}{\varkappa_{r_c}(r-r_c)} \, + \, \frac{r_n\bigl(\Xi-1/(\varkappa_{r_c}r_c)\bigr)}{r-r_n} \; ,
\end{align}
whose slices are spacelike down to the ring singularity and cross the Cauchy horizon.
For Kerr--anti-de~Sitter and BTZ,
\begin{subequations}
\label{eq:H-AdS}
\begin{align}
    h_t(r) \; &= \; \frac{1}{2\varkappa_{r_+}}\left(\frac{1}{r-r_+}-\frac{1}{r-r_-}\right) ,
    \\
    h_\phi(r) \; &= \; \frac{\Omega_{r_+}}{2\varkappa_{r_+}}\left(\frac{1}{r-r_+}-\frac{1}{r-r_-}\right) .
\end{align}
\end{subequations}
They define new, spacelike slicings (\ctbl{T:summary}).
In Kerr--anti-de~Sitter, Ref.~\cite{Cardoso:2013pza} builds ingoing Eddington--Finkelstein coordinates from the complete tortoise function, with poles at each of the four roots of $\Delta_r$, while Refs.~\cite{Holzegel:2013kna,Gannot:2014boa} rely on cut-off functions.
The ingoing coordinates of Ref.~\cite{Natsuume:2020snz} for rotating BTZ are likewise based on the complete tortoise function, which has poles at $\pm r_\pm$.
Setting $r_-=0$ in \eqn{eq:H-AdS} recovers the non-rotating BTZ gauge of Ref.~\cite{Carballo:2024kbk} (whose units have $r_+=\ell_{\mathrm{AdS}}=1$).
For Schwarzschild--anti-de~Sitter,
\begin{align}
    \label{eq:H-SAdS}
    h_t(r) \; = \; \frac{1}{2\varkappa_{r_+}}\left(\frac{1}{r-r_+}-\frac{1}{r}\right) .
\end{align}
This height-function derivative is already known.
In the units of Ref.~\cite{Boyanov:2023qqf}, $r_+=1$, it reproduces their Eq.~(16), $h(\chi)=\ln(1-\chi)/(1+3r_+^2/\ell_{\mathrm{AdS}}^2)$, where $\chi=r_+/r$, because $1/(2\varkappa_{r_+})=r_+/(1+3r_+^2/\ell_{\mathrm{AdS}}^2)$.
It is distinct from the ingoing Eddington--Finkelstein coordinates of Ref.~\cite{Horowitz:1999jd}.
For the Myers--Perry black hole in five dimensions, where $r_-=ab/r_+$, and with $i\in\{\phi_1,\phi_2\}$,
\begin{subequations}
\label{eq:H-MP}
\begin{align}
    h_t(r) \; &= \; -1 \, + \, \frac{1}{2\varkappa_{r_+}}\left(\frac{1}{r-r_+}-\frac{1}{r-r_-}\right) ,
    \\
    h_i(r) \; &= \; \frac{\Omega^{(i)}_{r_+}}{2\varkappa_{r_+}}\left(\frac{1}{r-r_+}-\frac{1}{r-r_-}\right) .
\end{align}
\end{subequations}
No closed-form regularizing gauge for Myers--Perry existed before these height-function derivatives.
The single earlier construction, in Ref.~\cite{Peters:2026ofa}, is built from cut-off functions and is not available in closed form.
For the Schwarzschild--Tangherlini black hole in five dimensions,
\begin{align}
    \label{eq:H-Tang}
    h_t(r) \; = \; -1 \, + \, \frac{1}{2\varkappa_{r_+}}\left(\frac{1}{r-r_+}-\frac{1}{r}\right) .
\end{align}
The resulting slicing is new.
It equals the mean of the in-out and out-in minimal gauges of Ref.~\cite{PanossoMacedo:2023qzp} (Eq.~(136) there), each of which differs from it by $\pm r_+^2/[2r(r+r_+)]$, that is, by residues at $r=-r_+$ and $r=0$.
For every spacetime, all other singular points of \ctbl{T:survey-sing} carry zero residue.
\par
\begin{figure*}[tp]
    \centering
    \includegraphics[width=\textwidth]{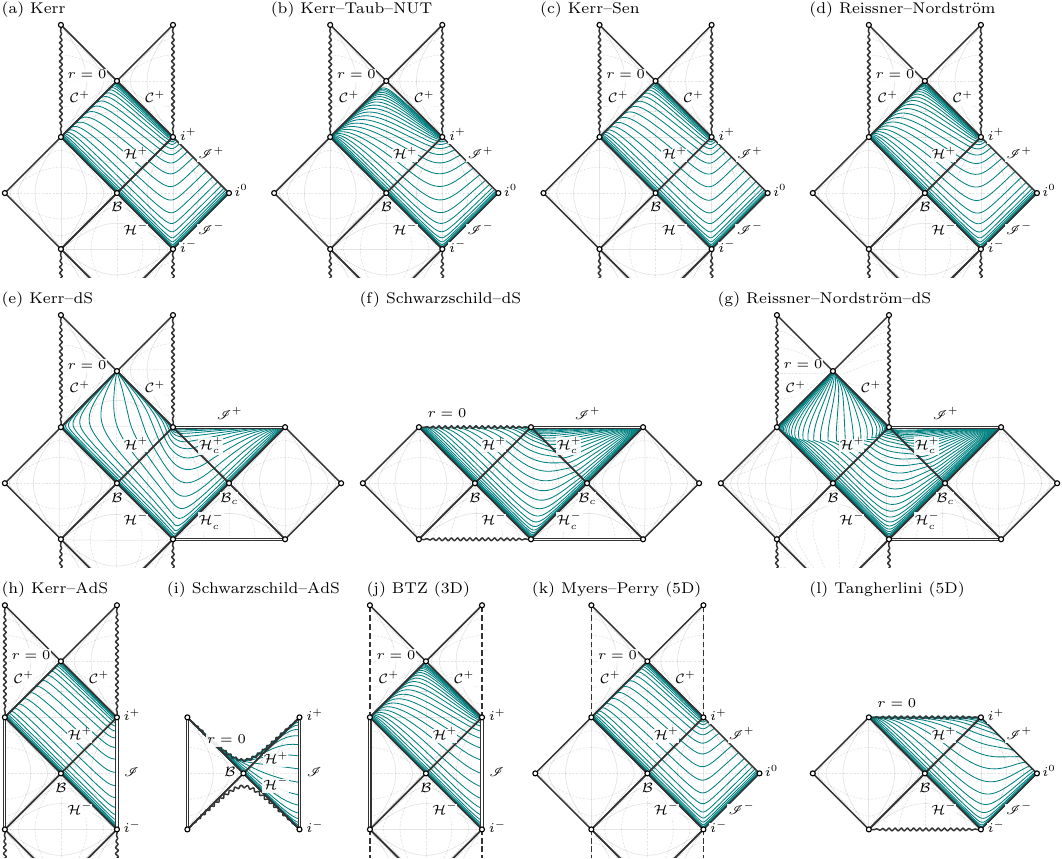}
    \caption{Carter--Penrose diagrams for the twelve spacetimes of the survey, in the order of \ctbl{T:survey-sing} and drawn to a common scale, with the \pfr{} slices $\tilde t=$ const of the zero-residue choice (teal).
    Rotating and charged cases are near extremality, and rotating cases are shown as the $(t,r)$ quotient along the symmetry axis.
    (a) Kerr, $a/M=0.995$.
    (b) Kerr--Taub--NUT, $a/M=0.995$, $n_{\mathrm{NUT}}/M=0.3$.
    (c) Kerr--Sen, $b/M=0.25$ and $a/(M-b)=0.995$ ($a/M=0.746$, charge $Q=\sqrt{2bM}=0.707\,M$).
    (d) Reissner--Nordstr\"om, $Q/M=0.995$.
    (e) Kerr--de~Sitter, $a/M=0.995$, $\Lambda M^2=0.03$.
    (f) Schwarzschild--de~Sitter, $\Lambda M^2=0.06$.
    (g) Reissner--Nordstr\"om--de~Sitter, $Q/M=0.6$, $\Lambda M^2=0.03$.
    (h) Kerr--anti-de~Sitter, $\ell_{\mathrm{AdS}}/M=3$ and $a=0.995\,a_{\mathrm{ext}}$, where $a_{\mathrm{ext}}$ is the extremal spin at this $\ell_{\mathrm{AdS}}$ ($a/M=0.919$).
    (i) Schwarzschild--anti-de~Sitter, $\ell_{\mathrm{AdS}}/M=3$.
    (j) BTZ, $r_+/\ell_{\mathrm{AdS}}=1$, $r_-/\ell_{\mathrm{AdS}}=0.5$.
    (k) Five-dimensional Myers--Perry, $b/a=1/2$ and $(a+b)/\sqrt{\mu_{\mathrm{MP}}}=0.995$ ($a/r_+=1.27$, $b/r_+=0.636$), where $a+b=\sqrt{\mu_{\mathrm{MP}}}$ is extremal.
    (l) Five-dimensional Schwarzschild--Tangherlini.
    The notation is that of \fig{F:kerr} and \fig{F:kds}.
    Double lines are the anti-de~Sitter boundary $\mathscr{I}$ in (h)--(j), with its copy in the mirror exterior, and the spacelike infinities $\mathscr{I}^{\pm}$ of de~Sitter in (e)--(g); wavy lines are curvature singularities at $r=0$, which in (i) cannot be drawn straight; dashed lines in (j) and (k) mark $r=0$ where it is not a curvature singularity.
    Faint solid and dashed lines are $r=$ const and $t=$ const.
    Inside the black hole, where no boundary condition is imposed, the slices end at a corner of the region between the horizons fixed by the ratio of the residues of $h_t$ and $dr_*/dr$ at $r_-$ (see text): at the future timelike infinity of the other exterior in (a)--(d), (h), (j) and (k), and at the bifurcation sphere of the inner horizon in (e) and (g).}
    \label{F:survey-all}
\end{figure*}

\begin{figure*}[tp]
    \centering
    \includegraphics[width=\textwidth]{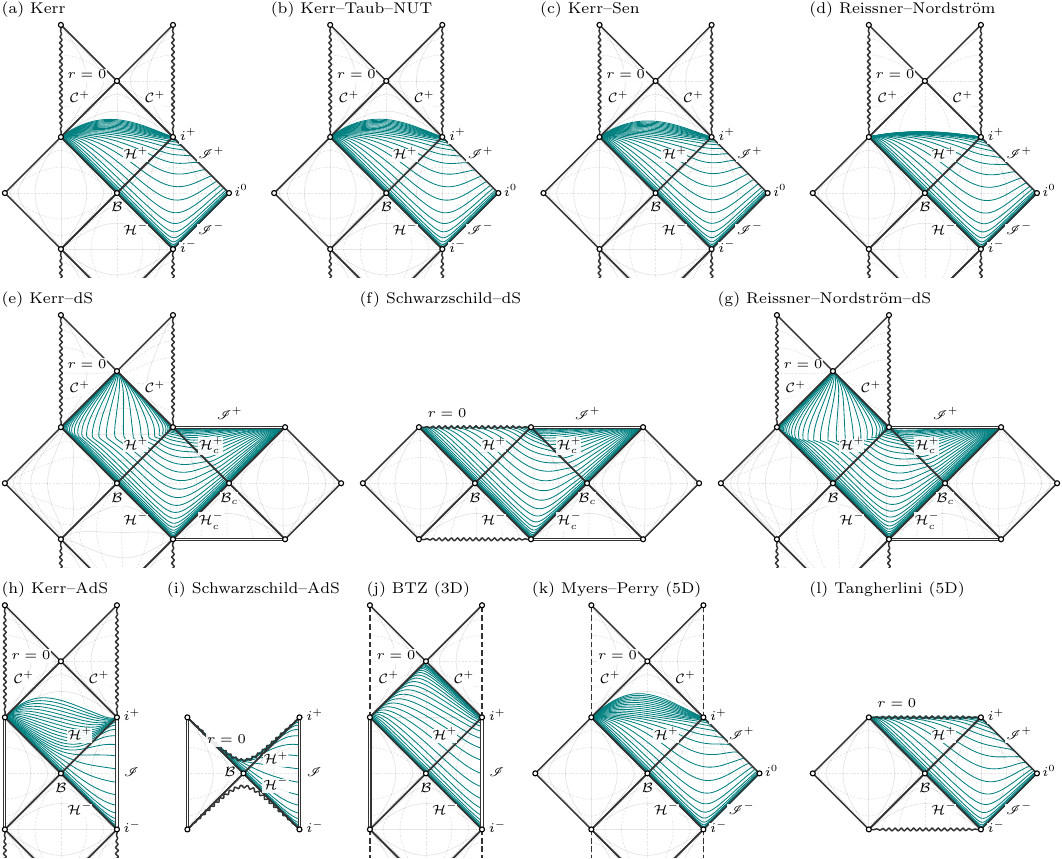}
    \caption{As \fig{F:survey-all}, for the rotating and charged cases at $70\%$ of extremality: (a) Kerr, $a/M=0.7$; (b) Kerr--Taub--NUT, $a/M=0.7$, $n_{\mathrm{NUT}}/M=0.3$; (c) Kerr--Sen, $a/(M-b)=0.7$ ($a/M=0.525$); (d) Reissner--Nordstr\"om, $Q/M=0.7$; (e) Kerr--de~Sitter, $a/M=0.7$, $\Lambda M^2=0.03$; (h) Kerr--anti-de~Sitter, $a=0.7\,a_{\mathrm{ext}}$ ($a/M=0.647$), $\ell_{\mathrm{AdS}}/M=3$; (k) Myers--Perry, $(a+b)/\sqrt{\mu_{\mathrm{MP}}}=0.7$ ($a/r_+=0.553$, $b/r_+=0.277$).
    Panels (f), (g), (i), (j) and (l) are unchanged.}
    \label{F:survey-70}
\end{figure*}

 Although \pfr{} imposes no condition inside the black hole, a single number fixes where the slices of \fig{F:survey-all} end there.
This number is the ratio $\mathrm{Res}_{r_-}(h_t)/\mathrm{Res}_{r_-}(dr_*/dr)$ of the residues of the height-function derivative and of the tortoise function at the inner horizon.
Near $r_-$, $\tilde t\simeq t+(\text{ratio})\,r_*$ up to a finite term.
Unless the ratio is $\pm1$, the null coordinates $t\pm r_*$ therefore blow up along every slice, so that all slices, whatever their value of $\tilde t$, converge on one corner of the region between the horizons.
The slices end at the future timelike infinity of the other exterior if the ratio exceeds one, at that of our exterior if it is below $-1$, and at the bifurcation sphere of the inner horizon if its modulus is less than one, as for \BL{} slices (ratio zero).
The Cauchy horizon is crossed only when the ratio is $\pm1$, \textit{i.e.}, when $\tilde t$ is an advanced or a retarded time at $r_-$.
For Kerr, the condition at $\mathscr{I}^+$ fixes the residue at $r_-$ and gives a ratio of $2r_+/r_--1>1$ ($1.44$ for $a/M=0.995$), so the slices end at the future timelike infinity of the other exterior, as do those of the other asymptotically flat and anti-de~Sitter spacetimes with an inner horizon (\cfig{F:survey-all}a--d, h, j, k).
In de~Sitter, the outer boundary is the cosmological horizon and nothing constrains the residue at $r_-$, so the zero-residue choice gives a ratio of zero and the slices end at the inner bifurcation sphere (\cfig{F:survey-all}e, g).
In the $r_-$-residue gauge of \fig{F:kds}b, by contrast, the ratio is one and the slices cross the Cauchy horizon.
In the corner-$L$ gauge of \eqn{eq:H-KdS-L}, it takes Kerr's value, $2r_+/r_--1$, and the slices end at the future timelike infinity of the other exterior, as for Kerr.
\FloatBarrier

\section{Equivalence transformations as geometry}
\label{app:Geometry}
The coordinates subject to gauge transformation are fixed by the spacetime's continuous symmetries, while tetrad transformations are those that preserve the normalization $\ell^a n_a=-m^a m^*_a=-1$.
For the \tk{} formalism in Petrov type~D, we further keep $\ell$ and $n$ aligned with the principal null directions, \textit{i.e.}, type~III transformations.
Among these, \pfr{} uses the $r$-dependent boosts, which act on the separated equations as similarity transformations.
We detail each of these features below.
\bpar{Spacetime symmetries:} Suppose there exist coordinates, $x^\alpha$, in which the spacetime's continuous symmetries are manifest.
That is, the metric components are independent of the coordinates along the spacetime's Killing vectors.
This is the case for stationary spherically symmetric and axisymmetric spacetimes in \BL{} coordinates, $x^\alpha \in \{t,r,\theta,\phi\}$~\cite{BoyerLindquist:1967}.
In stationary spherical symmetry, $\partial_t$ is a Killing vector and the line element is explicitly independent of $t$.
In stationary axisymmetry, $\partial_t$ and $\partial_\phi$ are Killing vectors, and the line element is explicitly independent of both $t$ and $\phi$.
\par The metric, and hence the field equation, is independent of these coordinates.
Its coordinate representation is, however, not unique.
The mode decomposition $e^{-i\omega t+im\phi}$ refers to a particular choice of $(t,\phi)$, and a change $z\rightarrow z+\int h_z\,dr$ multiplies the radial function by an $r$-dependent factor that couples to the physical length scales~\cite{Minucci:2024qrn,London:2023aeo,PanossoMacedo:2019npm}.
In particular, for each $r_k\in\mathcal{S}_N$, terms proportional to integer powers of $r-r_k$ may appear in $p(\bm{\mu},r)$ and/or $q(\bm{\nu},r)$.
\pfr{} exploits this gauge freedom, noted in, \textit{e.g.}, Ref.~\cite{PanossoMacedo:2019npm}, for field regularization.
\par To define symmetry-based gauge transformations, we adopt the language of the hyperboloidal formalism~\cite{Zenginoglu:2007jw,Zenginoglu:2011jz}.
If $z$ is a coordinate associated with a continuous symmetry, \pfr{} uses the coordinate transformations $d\tilde z=dz+h_z\,dr$ of \eqn{p15a}, with the height-function derivative $h_z$ of \eqn{p15b}.
The parameters of $h_t$ and $h_\phi$ are independent.
\par The form of $h_z(r)$ is chosen so that the constant term $\alpha^{(z)}_0$ couples to the field equation's irregular singular point, and each residue $\alpha^{(z)}_k$ couples to the regular singular point $r_k$.
Integrating \eqn{p15a} makes this explicit.
Up to an additive constant, it gives
\begin{align}
    \label{F3}
    \tilde z \; = \; z \, + \, \alpha^{(z)}_0\, r \, + \, \sum_{k=1}^{N-1} \alpha^{(z)}_k \ln(r-r_k) \; .
\end{align}
For fields that are harmonic in $z$, the term linear in $r$ produces exponential behavior associated with the irregular singular point, while each logarithm produces power-law behavior at the corresponding $r_k$.
As explained below, this coupling connects gauge, equivalence, similarity, and tetrad transformations.
\bpar{Gauge and equivalence transformations:} Let \eqn{p1} be one of the ordinary differential equations obtained by separating a partial differential equation (PDE), such as \tk{}'s master equation.
Since the coefficients of this PDE are rational functions of $r$, so are those of \eqn{p1}.
By the chain rule, transforming the master equation with \eqn{p15a} introduces terms involving $h_z(r)$ and $\partial_r h_z(r)$.
\par Because $h_z$ is rational in $r$, the transformed coefficient functions remain rational, and only the constants weighting each rational term change.
Further, one can show that the transformed \eqn{p1} acquires terms linear in $h_z$ in $p$, and terms at most quadratic in $h_z$ (together with terms involving $\partial_r h_z$) in $q$.
Since $h_z$ has at most simple poles at each $r_k$, $p$ gains at most simple poles and $q$ at most double poles there, so the type of each singular point is unchanged.
\par Consequently, \eqn{p1} and its gauge-transformed counterpart are formally equivalent.
That is, \eqn{p15a} defines a class of equivalence transformations for the problem~\cite{Ovsinnikov:1982a}.
\bpar{Equivalence and similarity transformations:} Equivalence transformations play a central role in Frobenius' method for solving ordinary differential equations~\cite{ARFKEN2013401,Kristensson:2010,whittaker_watson_1996}.
There, the equivalence transformations, while likewise constrained by the equation's singular structure, take the form of similarity transformations~\cite{Ovsinnikov:1982a,Minucci:2024qrn,London:2023aeo}: one writes $\psi(r)$ as the product of a scaling function and a new dependent variable, substitutes this into \eqn{p1}, and divides the result by the scaling function.
\par For \eqn{p1}, this amounts to defining a scaling function, $\eta(r)$, and a new dependent variable, $f(r)$, such that
\begin{align}
    \label{F4}
    \psi(r) \; = \; \eta(r) \, f(r) \; .
\end{align}
For confluent equations, the method of Frobenius gives $\eta(r)$ of the form
\begin{align}
    \label{F5}
    \eta(r) \; \propto \; e^{ \beta_0 (r-r_0) } \, \prod_{k=1}^{N-1} \,(r-r_k)^{\beta_k} \; .
\end{align}
\Eqn{F5} uses our convention that $r_0$ denotes the irregular singular point and the remaining $r_k$ the regular singular points.
When $r_0$ is the point at infinity, as for \tk{}'s radial equation, the factor $e^{-\beta_0 r_0}$ is to be read as a normalization constant, \textit{i.e.}, $e^{\beta_0(r-r_0)}\rightarrow e^{\beta_0 r}$.
After the gauge transformation of \eqn{p15a}, the possible values of the $\beta_k$ are the roots of the indicial equation at each singular point (the allowed local behaviors), shifted by the \pfr{} gauge parameters of \eqn{p15b}~\cite{Teukolsky:1973ha,leaver85,London:2023aeo}.
The \qnm{} boundary conditions then select one root at each boundary point (see \apx{App:2}).
\par Similarity transformations generated by \eqn{F5} are known to be equivalent to the gauge transformations of \eqn{p15a}~\cite{Minucci:2024qrn,London:2023aeo,Ovsinnikov:1982a}.
\Eqn{F3} shows this directly.
For a field with time dependence $e^{-i\omega t}$, the transformation with $z=t$ rescales the field by the inverse of the gauge factor, $\Gamma_\alpha(r)$,
\begin{align}
    \label{F6}
    \Gamma_\alpha(r)^{-1} \; = \; e^{i\omega\int h_t\,dr} \; = \; e^{i\omega\alpha^{(t)}_0 r}\,\prod_{k=1}^{N-1}\,(r-r_k)^{i\omega\alpha^{(t)}_k} \; ,
\end{align}
which has exactly the form of \eqn{F5}, with $\beta_0 = i\omega\alpha^{(t)}_0$ and $\beta_k = i\omega\alpha^{(t)}_k$.
The case $z=\phi$, with dependence $e^{im\phi}$, follows analogously with $i\omega \rightarrow -im$ and $\alpha^{(t)}_k\rightarrow\alpha^{(\phi)}_k$.
Correspondingly, \eqnsa{p15b}{F5} possess the same number of free parameters, one per singular point.
\bpar{Tetrad transformations:} Tetrad freedom is independent of coordinate freedom.
It arises because tensorial quantities may be projected onto any local null basis, chosen independently at each point~\cite{Chandrasekhar:1983mt,NP62,GHP:1973a}.
Like coordinate freedom, the choice of tetrad is often informed, but not fully fixed, by spacetime symmetries~\cite{TeuPre74_3,GHP:1973a}.
In particular, while the \tk{} formalism requires a Petrov type~D spacetime, with $\bm{\ell}$ and $\bm{n}$ aligned with its principal null directions, there remains freedom to rescale and rotate the tetrad vectors while preserving these directions.
Most relevant here, tetrad freedom is another source of equivalence transformations~\cite{TeuPre74_3,Chandrasekhar:1983mt,Minucci:2024qrn,London:2023aeo}.
\par This applies to what Chandrasekhar~\cite{Chandrasekhar:1983mt} calls type~III tetrad transformations (boosts in the $\bm{\ell}$--$\bm{n}$ plane and rotations in the $\bm{m}$--$\bm{m}^*$ plane), as well as to the star (\textit{e.g.}, \cite{Chandrasekhar:1983mt,TeuPre74_3,StephaniKramer:2003a}) and prime (\textit{e.g.}, \cite{StephaniKramer:2003a}) operations, which map a tetrad to one of its duals.
In each case, the effect on field variables can take the form of \eqn{F4}, with a tetrad factor, $\Gamma_\kappa(r)$, in place of $\eta(r)$,
\begin{align}
    \label{F7}
    \psi(r) \; = \; \Gamma_\kappa(r) \, g(r) \; .
\end{align}
In \eqn{F7}, $g(r)$ is the new field variable and $\Gamma_\kappa(r)$ is the tetrad factor.
\par In \eqnsa{F6}{F7}, the subscripts $\alpha$ and $\kappa$ refer to the \textit{gauge} and \textit{tetrad} parameters, respectively.
Unlike $\Gamma_\alpha(r)$, which contains only parameters associated with the coordinate gauge, $\Gamma_\kappa(r)$ necessarily depends on the field's boost weight, $c$, and spin weight, $s$~\cite{GHP:1973a,StephaniKramer:2003a}.
\par For example, consider a null tetrad $\{\bm{\ell},\bm{n},\bm{m},{\bm{m}^*}\}$, where $\bm{m}^*$ is the complex conjugate of $\bm{m}$, normalized such that
\begin{align}
    \label{F8}
    \bm{\ell}\cdot\bm{n}=-\bm{m}\cdot\bm{m}^*=-1 \; .
\end{align}
An $r$-dependent type~III transformation yields a new tetrad, $\{\tilde{\bm{\ell}},\tilde{\bm{n}},\tilde{\bm{m}},\tilde{{\bm{m}}}^*\}$, with
\begin{align}
    \label{F9}
    \tilde{\bm{\ell}} \; = \; \lambda(r) \, \bm{\ell}
    \text{,  }\;\;\,
    \tilde{\bm{n}} \; = \; \lambda(r)^{-1} \, \bm{n}
    \text{,  }\;\;\,
    \tilde{\bm{m}} \; = \; e^{i \Theta(r)} \, \bm{m} \; .
\end{align}
Following the theory of ordinary differential equations, the boost functions of \pfr{} are built from powers of the factors $(r-r_k)$ of the problem's regular singular points, as in \eqn{eq:lambda},
\begin{align}
    \label{F10}
    \lambda(r) \; = \; \prod_{k=1}^{N-1} \,(r-r_k)^{(1-\kappa_k)/2} \; ,
\end{align}
with $\Theta(r)$ real valued.
The associated tetrad factor (\textit{cf.}~\cite{Bardeen:1973xb}) is
\begin{align}
    \label{F11}
    \Gamma_\kappa(r) \; = \; \lambda(r)^{-c} \, e^{-i \Theta(r) s} \; .
\end{align}
For real $r_k$, $\lambda(r)$ is real, and for a complex-conjugate pair of roots, as in anti-de~Sitter, the product of the pair is real when the pair carries equal $\kappa_k$.
A complex boost function would combine a boost with a spin rotation, which is why $\Theta(r)$ may be set to zero without loss of generality.
\par A less trivial example is that of \tk{} and Press~\cite{TeuPre74_3}, who use an $r$- and $\theta$-dependent transformation to define the ingoing Kinnersley tetrad, $\{\adj{\bm{\ell}},\adj{\bm{n}},\adj{\bm{m}},\adj{\bm{m}}{^*}\}$.
For Kerr, its boost factor is $-2\Sigma/\Delta$ and its phase is $e^{i\Theta}=\rho^*/\rho$, with $\rho=-(r-ia\cos\theta)^{-1}$ (\eqn{C2}), and both depend on $\theta$.
The master functions, however, are defined with factors of $\rho$, and the $\theta$-dependent parts of the transformation, the factor $-\Sigma=-(\rho\rho^*)^{-1}$ and the phase, cancel against them (\eqnsa{C3}{C4}).
The net effect on solutions to \tk{}'s equation is therefore that of the simpler, $r$-dependent transformation
\begin{align}
    \label{F12}
    \adj{\bm{\ell}} = \Lambda_{\mathrm{eff}}(r)\, \, \bm{n}
    \text{,  }\;\,
    \adj{\bm{n}} = \Lambda_{\mathrm{eff}}(r)^{-1} \, \bm{\ell}
    \text{,  }\;\,
    \adj{\bm{m}} = \bm{m}^* \; ,
\end{align}
with the effective boost factor $\Lambda_{\mathrm{eff}}(r)=2/\Delta(r)$, which is proportional to $\lambda(r)^{-1}$ for $\lambda=\Delta$ (\apx{app:Dagger}).
In \eqn{F12}, interchanging the roles of $\bm{\ell}$ and $\bm{n}$, together with $\bm{m}$ and $\bm{m}^*$, negates the boost and spin weights.
Therefore, if $\psi_s$ is the original field variable, the new field variable, $\varPsi_{s}$, is
\begin{align}
    \label{F13}
    \varPsi_{s} \; = \; \Lambda_{\mathrm{eff}}(r)^{-c}\, \psi_{-s} \; = \; \Lambda_{\mathrm{eff}}(r)^{s}\, \psi_{-s} \; .
\end{align}
Here $c$ denotes the boost weight of $\psi_{-s}$.
The second equality of \eqn{F13} uses $c=-s$, since the boost weight of \tk{}'s field variables equals their spin weight~\cite{GHP:1973a,Teukolsky:1973ha}.
Hence $\psi_{-s}$ is multiplied by $\Lambda_{\mathrm{eff}}^{-c}=\Lambda_{\mathrm{eff}}^{s}$ when $\bm{n}$ is rescaled by $\Lambda_{\mathrm{eff}}$.
\Eqn{F13} is equivalent to Eq.~($2.5$) of Ref.~\cite{TeuPre74_3}.
\par \Eqnsa{F11}{F13} provide a wide range of equivalence transformations based on tetrad boosts.
\par The free parameters of $\Gamma_\kappa(r)$ are the $\kappa_k$ of \eqn{F10}, introduced in the same way as the $\alpha^{(z)}_k$ of $h_z(r)$ in \eqn{p15b}.
There is one parameter for each factor $(r-r_k)$, \textit{i.e.}, one per finite regular singular point.
With $\Theta=0$, the tetrad factor of \eqn{F11} is
\begin{align}
    \label{F14}
    \Gamma_\kappa(r) \; = \; \prod_{k=1}^{N-1} \, (r-r_k)^{-c(1-\kappa_k)/2} \; .
\end{align}
In \eqn{F14}, the $\kappa_k$ are real tetrad parameters which, like the $\alpha^{(z)}_k$, are fixed by the regularization conditions (\apx{app:GeometricRegularity}).
When all $\kappa_k=1$, the tetrad transformation is disabled ($\Gamma_\kappa=1$).
Here $c$ is the boost weight of the regularized field, and the sign of the exponent follows from $\psi=\Gamma_\kappa\,g$ together with \eqn{tilde}.
When all $\kappa_k=-1$, \eqn{F10} gives $\lambda(r)=\prod_{k=1}^{N-1}(r-r_k)$, and \eqn{F14} gives $\Gamma_\kappa=\lambda(r)^{-c}$.
For the spin-$s$ field, with $c=s$, this gives $\Gamma_\kappa=\lambda(r)^{-s}$, so that the new field, $g=\lambda^{s}\psi_{s}$, coincides for Kerr with $\varPsi_{-s}$ of \eqn{F13} up to a constant, since $\Lambda_{\mathrm{eff}}\propto\lambda^{-1}$.
This is the reduction of \eqn{kappa-step} to the transformation of \tk{} and Press (\sec{s3}).
The exponents $\beta_k$ generally depend on the $\kappa_k$.
A single, common tetrad parameter is not sufficient in general.
For spin-$s$ fields with a cosmological horizon or an AdS boundary, the conditions on the $\kappa_k$ at different boundary points cannot be met by one $\kappa$ (\apx{app:GeometricRegularity}).

\section{Relationship between boundary conditions and similarity transformations}
\label{App:2}
Here we outline how the \qnm{} boundary conditions fix the singular exponents $\mathcal{K}_0$, $\mathcal{K}_1$ and $\mathcal{K}_2$ of the scaling function~\eqref{scale-fac}.
The argument is classical.
It underlies \tk{} and Press's treatment of the horizon and asymptotic behavior~\cite{Teukolsky:1973ha,TeuPre74_3}, Leaver's series solutions~\cite{leaver85,Leaver:1986JMP}, the confluent-Heun treatment of Cook and Zalutskiy~\cite{Cook:2014cta}, and the radial scalar product of Ref.~\cite{London:2023aeo}.
For clarity, we work in \BL{} coordinates with the Kinnersley tetrad (all $\alpha^{(z)}_0=\alpha^{(z)}_\pm=0$, $\kappa_\pm=1$), and write the horizons as $r_\pm=M\pm\delta$ with $\delta=\sqrt{M^2-a^2}$.

\bpar{Local behavior at the singular points:}
Near a regular singular point, solutions of a linear ordinary differential equation behave as powers (Frobenius' method), and near an irregular one they behave as exponentials times powers.
Substituting $R\propto(r-r_+)^\epsilon$ into \eqn{eq:RadialTeuk_BL}, using $\Delta\simeq2\delta\,(r-r_+)$, and keeping only the most singular terms gives the indicial equation
\begin{align}
    \label{appG1}
    (2\delta)^2\epsilon(\epsilon+s) + K_+^2 - 2is\delta K_+ &= 0\,, \nonumber \\
    K_+ \equiv 2Mr_+\omega - am &\,,
\end{align}
whose roots are $\epsilon=i\varpi$ and $\epsilon=-s-i\varpi$, with
\begin{align}
    \label{appG2}
    \varpi \equiv \frac{2M(M+\delta)\,\omega - am}{2\delta} = \frac{\omega-m\Omega_{r_+}}{2\varkappa_{r_+}}\,.
\end{align}
Similarly, as $r\rightarrow\infty$, one finds $R\sim r^{-1-2iM\omega}e^{-i\omega r}$ or $R\sim r^{-1-2s+2iM\omega}e^{+i\omega r}$.

\bpar{Selecting the physical branch:}
At large $r$, \eqn{eq:tort_r} gives $r_*\simeq r+2M\ln r$, so the two branches at infinity are
\begin{align}
    \label{appGinf}
    R \sim \frac{e^{-i\omega r_*}}{r}
    \quad \text{or} \quad
    R \sim \frac{e^{+i\omega r_*}}{r^{1+2s}}\,.
\end{align}
With the time dependence $e^{-i\omega t}$, the second branch carries the phase $e^{-i\omega(t-r_*)}$, which is constant along outgoing null rays.
It describes radiation leaving the system.
Near the horizon, \eqnsa{eq:tort_r}{eq:tort_chi} give $r_*\simeq\ln(r-r_+)/(2\varkappa_{r_+})$, so that
\begin{align}
    \label{appGhor}
    (r-r_+)^{\pm i\varpi} = e^{\pm i(\omega-m\Omega_{r_+})\,r_*}\,.
\end{align}
Waves near the horizon therefore oscillate at the frequency $\omega-m\Omega_{r_+}$ seen by an observer co-rotating with the horizon.
The root $\epsilon=-s-i\varpi$ corresponds to
\begin{align}
    \label{appGin}
    R \sim \Delta^{-s}\,e^{-i(\omega-m\Omega_{r_+})\,r_*}\,,
\end{align}
which travels into the hole.
The factor $\Delta^{-s}$ appears because the Kinnersley tetrad~\eqref{eq:Kin_null_tetrad} is regular on the past horizon but not on the future one~\cite{TeuPre74_3}.
\qnm{s} are defined as solutions with nothing emerging from the future horizon and nothing incoming from infinity.
Hence
\begin{align}
    \label{appG3}
    R \sim
    \begin{cases}
        (r-r_+)^{-s-i\varpi}\,, & r\rightarrow r_+\,, \\
        r^{-1-2s+2iM\omega}\,e^{i\omega r}\,, & r\rightarrow\infty\,.
    \end{cases}
\end{align}
The other three branch combinations are discussed in \sec{s3}.

\bpar{From boundary conditions to singular exponents:}
With $\xi=(r-r_+)/(r-r_-)$, one has $\xi\simeq(r-r_+)/(2\delta)$ near the horizon and $r=r_-+2\delta/(1-\xi)$ everywhere.
\Eqn{appG3} then becomes
\begin{align}
    \label{appG4}
    R \propto
    \begin{cases}
        \xi^{-s-i\varpi}\,, & \xi\rightarrow0\,, \\
        (1-\xi)^{1+2s-2iM\omega}\,e^{2i\delta\omega/(1-\xi)}\,, & \xi\rightarrow1\,,
    \end{cases}
\end{align}
and comparison with $\eta(\xi)$ in \eqn{scale-fac} gives
\begin{align}
    \label{appG5}
    \mathcal{K}_0 = -s-i\varpi\,, \quad
    \mathcal{K}_1 = 1+2s-2iM\omega\,, \quad
    \mathcal{K}_2 = 2i\delta\omega\,,
\end{align}
which is \eqn{Ks} evaluated at $\alpha^{(z)}_0=\alpha^{(z)}_\pm=0$ and $\kappa_\pm=1$.
No factor is needed for $r_-$.
The M\"obius map sends it to $\xi=\infty$, outside the interval $0\le\xi<1$ that covers $r_+\le r<\infty$, so a series about the horizon can converge all the way to infinity~\cite{leaver85}.

\bpar{Boundary conditions as similarity transformations:}
Imposing the \qnm{} boundary conditions therefore amounts to the solution ansatz
\begin{align}
    \label{appG6}
    R(\xi) = \eta(\xi)\,f_s(\xi)\,,
\end{align}
in which $\eta$, with the exponents~\eqref{appG5}, carries all of the singular behavior required at the boundaries, and $f$ is required to be analytic at $\xi=0$ and, at the irregular point $\xi=1$, is defined by Leaver's series, which converges there only at the \qnm{} frequencies~\cite{Gajic:2019qdd,Gajic:2024xrn}.
Substituting \eqn{appG6} into the radial equation and dividing by $\eta$ is the similarity transformation $\tilde{\mcL}_\xi=\eta^{-1}\,\mcL_\xi\,\eta$ of \sec{s3}.
The similarity transformation leaves the spectrum of the radial operator unchanged, but moves the singular behavior out of the unknown function and into the operator, which acquires low-degree polynomial coefficients.
In this form, the physical boundary conditions become a regularity requirement on $f$, which can only be met at the discrete \qnm{} frequencies, the roots of Leaver's continued fraction~\cite{Leaver:1986JMP,Cook:2014cta}.
The same reasoning in the coordinates of \eqnsa{ptime15a}{pazimuthal15b}, with $R_s$ replaced by the function $P$ of \eqn{kappa-step}, yields \eqn{Ks}, where the gauge parameters $\alpha^{(z)}_0$, $\alpha^{(z)}_\pm$ and the tetrad parameters $\kappa_\pm$ shift the $\mathcal{K}_j$ without changing the physical boundary conditions.

\section{Additional details for the Kerr example}
\label{App:2a}
Here we list the line element and the separated \tk{} equations in the regular coordinates of \sec{s3}, $(\tau,r,\theta,\varphi)\equiv(\tilde t,r,\theta,\tilde\phi)$, defined by \eqnsa{ptime15a}{pazimuthal15b} with the parameters of \eqn{reg_alphas}.
Throughout, $a=\sqrt{r_+r_-}$ and $2M=r_++r_-$.
\bpar{Line element:} In these coordinates, \eqn{eq:Kerr_BL} becomes
\begin{align}
\label{H1}
ds^2 \; = \; & -\left(1-\frac{2Mr}{\Sigma}\right)d\tau^2 \; - \; \frac{4Mar\sin^2\theta}{\Sigma}\,d\tau\,d\varphi \nonumber \\
& + \Sigma\,d\theta^2 \; + \sin^2\theta\left(\Sigma_0+\frac{2Ma^2r\sin^2\theta}{\Sigma}\right)d\varphi^2 \nonumber \\
& + 2g_{\tau r}\,d\tau\,dr \; + \; 2g_{r\varphi}\,dr\,d\varphi \; + \; g_{rr}\,dr^2 \; ,
\end{align}
with
\begin{subequations}
\label{H2}
\begin{align}
g_{\tau r} \; = \; & -\frac{1}{(r-r_-)\,\Sigma}\Big[\,r^2(r-r_-)-4Mr_+\,r \nonumber \\
& \qquad\qquad +\,a^2\cos^2\theta\,(r+r_-+2r_+)\Big] \; , \\
g_{r\varphi} \; = \; & -\frac{a\sin^2\theta}{(r-r_-)\,\Sigma}\Big[\,r^3+(2M+r_+)\,r^2+4Mr_+\,r \nonumber \\
& \qquad\qquad +\,a^2\cos^2\theta\,(r-r_-)\Big] \; , \\
g_{rr} \; = \; & \frac{8Mr_+\,(r+r_+)\,(r-r_-\cos^2\theta)}{(r-r_-)^2\,\Sigma} \; .
\end{align}
\end{subequations}
All components are regular at the event horizon, $r=r_+$.
\bpar{Separated equations:} With $\Psi=e^{-i\omega\tau+im\varphi}\,S(u)\,P(r)$ and $u=\cos\theta$, the \tk{} equation separates into
\begin{align}
\label{H3}
\mathcal{L}_u\,S \; = \; \left[A_\omega+s(1+s)\right]S \; , \qquad \mathcal{L}_r\,P \; = \; A_\omega\,P \; ,
\end{align}
where $A_\omega$ is the eigenvalue of \eqn{eq:RadialTeuk_BL} and $s$ is the spin label of \sec{s3}.
Here $P$ is the radial function of \eqn{kappa-step} with $\kappa_+=\kappa_-=-1$, \textit{i.e.}, the boosted \tk{} function $\Delta^{s}R_s$ of spin weight $s$, multiplied by the gauge factor (\ceqn{kappa-step-reg}), and $S$ is the spin-weighted spheroidal harmonic of spin weight $s$ (\ceqn{eq:SpinWeightSphHarm}).
The angular operator is
\begin{align}
\label{H4}
\mathcal{L}_u \; = \; & \left(u^2-1\right)\partial_u^2 \; + \; 2u\,\partial_u \; - \; \frac{(m+s)^2}{2(u-1)} \nonumber \\
& + \; \frac{(m-s)^2}{2(u+1)} \; + \; 2a\omega s\,u \; - \; a^2\omega^2u^2 \; ,
\end{align}
and the radial operator is
\begin{align}
\label{H5}
\mathcal{L}_r \; = \; \Delta\,\partial_r^2 \; + \; Q_1\,\partial_r \; + \; Q_0 \; ,
\end{align}
with
\begin{subequations}
\label{H6}
\begin{align}
Q_0 \; = \; & 2i\omega r - 2s\left(1+2iM\omega\right) - 2am\omega \nonumber \\
& + \omega^2 r_+\left(3r_-+4r_+\right) \nonumber \\
& + \frac{4M\omega}{r-r_-}\Big[\,4M\omega r_+ - 2am + is\,(r_+-r_-)\Big] \; , \\
Q_1 \; = \; & 2(1-s)(r-M) + 2i\omega\left(r^2-a^2-2r_+^2\right) + 2iam \; .
\end{align}
\end{subequations}
\Eqn{H5} is \eqn{TkEqn2} evaluated at the regularizing parameters of \eqn{reg_alphas}, with $\kappa_+=\kappa_-=-1$.
\bpar{Coefficients for general parameters:} For general gauge parameters and independent tetrad parameters $\kappa_+$ and $\kappa_-$, the coefficients of \eqn{TkEqn2} are obtained from \eqn{LrSim}, \textit{i.e.}, by substituting \eqn{kappa-step} into \eqn{eq:RadialTeuk_BL}, with spin weight $s$ and eigenvalue $A_\omega$.
With $c_\infty=\omega\alpha^{(t)}_0-m\alpha^{(\phi)}_0$, $c_\pm=\omega\alpha^{(t)}_\pm-m\alpha^{(\phi)}_\pm$ and $K_\pm=2M\omega r_\pm-am$, they read
\begin{subequations}
\label{H7}
\begin{align}
\text{D}_0 \; = \; & 4M^2\omega^2-a^2c_\infty^2 \nonumber \\
& -(c_-+c_+)(c_-+c_++i) \nonumber \\
& +2c_\infty(r_+c_-+r_-c_++iM)-2iMs\omega \nonumber \\
& +is\left[c_\infty(r_+\kappa_-+r_-\kappa_+)-(c_-+c_+)(\kappa_++\kappa_-)\right] \nonumber \\
& +\tfrac{1}{2}s(\kappa_++\kappa_--2)+\tfrac{1}{4}s^2\left[(\kappa_++\kappa_-)^2-4\right] , \\
\text{D}_1 \; = \; & 2M(\omega^2+c_\infty^2)-2c_\infty(c_-+c_++i) \nonumber \\
& +is\left[2\omega-c_\infty(\kappa_++\kappa_-)\right] , \\
\text{D}_2 \; = \; & \omega^2-c_\infty^2 \; , \\
\text{D}_3 \; = \; & -\frac{K_-^2}{r_+-r_-}+(r_+-r_-)\,c_-(c_-+is\kappa_-) \nonumber \\
& -isK_- +\tfrac{1}{4}(r_+-r_-)\,s^2(1-\kappa_-^2) \; , \\
\text{D}_4 \; = \; & \frac{K_+^2}{r_+-r_-}-(r_+-r_-)\,c_+(c_++is\kappa_+) \nonumber \\
& -isK_+ -\tfrac{1}{4}(r_+-r_-)\,s^2(1-\kappa_+^2) \; , \\
\text{D}_5 \; = \; & -2M-s(r_+\kappa_-+r_-\kappa_+) \nonumber \\
& +2i(r_+c_-+r_-c_+-a^2c_\infty) \; , \\
\text{D}_6 \; = \; & 2+s(\kappa_++\kappa_-)+4iMc_\infty-2i(c_-+c_+) \; , \\
\text{D}_7 \; = \; & -2ic_\infty \; .
\end{align}
\end{subequations}
For vanishing gauge parameters and $\kappa_+=\kappa_-=1$, these reproduce the \BL{} radial equation, and for the parameters of \eqn{reg_alphas} with $\kappa_+=\kappa_-=-1$, they reproduce \eqn{H5}.
\bpar{Compactified operator:} Under the M\"obius map, \eqn{mobius}, and the similarity transformation of \eqn{scale-fac} with $\eta=1-\xi$, $\mathcal{L}_r$ becomes the operator $\tilde{\mcL}_\xi$ of \sec{s3}, with $\tilde{\mcL}_\xi f=A_\omega f$ and
\begin{subequations}
\label{H8}
\begin{align}
\text{C}_0 \; = \; & \omega^2r_+(3r_-+4r_+)-2am\omega \nonumber \\
& -2i\omega r_--4iM\omega s \; , \\
\text{C}_1 \; = \; & \frac{4M\omega+i}{r_+-r_-}\left[4M\omega r_+-2am \right. \nonumber \\
& \left. +i(s+1)(r_+-r_-)\right] , \\
\text{C}_2 \; = \; & 2i\omega(r_+-r_-) \; , \\
\text{C}_3 \; = \; & -2(s+1)+4i\omega r_- \; , \\
\text{C}_4 \; = \; & 3+s+\frac{2i\left[am-2M\omega(2r_+-r_-)\right]}{r_+-r_-} \; .
\end{align}
\end{subequations}

\bibliography{references.bib}
\end{document}